%% file: main.tex
\documentclass[journal]{IEEEtran}
\usepackage[T1]{fontenc}
\usepackage{newtxtext,newtxmath}
\usepackage{amsmath,booktabs,graphicx,array,microtype}
\usepackage[hidelinks]{hyperref}
\hypersetup{pdfauthor={Hao Xu, Anmin Gong},pdftitle={Covariance weighting and the low cross-run linkability of motor EEG decoder scores, with cross-day tests}}
\newcommand{\tr}{\operatorname{tr}}
\input{values}
\makeatletter
\newcommand{\val}[1]{\ifcsname v@#1\endcsname\csname v@#1\endcsname\else\PackageError{values}{Missing value key: #1}{Every value key must be defined in values.tex}\fi}

\makeatother
\begin{document}
\bstctlcite{IEEEexample:BSTcontrol}
\title{Covariance Weighting and the Low Cross-Run Linkability of Motor EEG Decoder Scores, with Cross-Day Tests}
\input{authors}
\markboth{Linkability of motor EEG decoder scores}{Covariance weighting and the linkability of decoder scores}
\maketitle
\input{abstract}
\begin{IEEEkeywords}Electroencephalography, brain--computer interfaces, record linkage, biometric unlinkability, linear discriminant analysis, Riemannian geometry, privacy measurement.\end{IEEEkeywords}
\input{intro}
\input{related}
\input{methods}
\input{results}
\input{discussion}
\bibliographystyle{IEEEtran}\bibliography{refs}
\clearpage
\input{supplement}
\end{document}

%% file: values.tex
\expandafter\def\csname v@CEX/R1/short\endcsname{inside S range}
\expandafter\def\csname v@CEX/R2/short\endcsname{met}
\expandafter\def\csname v@CEX/R3/short\endcsname{supported}
\expandafter\def\csname v@CEX/R4/short\endcsname{met}
\expandafter\def\csname v@CEX/agg/k1/feat\endcsname{0.875}
\expandafter\def\csname v@CEX/agg/k1/rand\endcsname{0.812}
\expandafter\def\csname v@CEX/agg/k1/task\endcsname{0.642}
\expandafter\def\csname v@CEX/agg/k3/feat\endcsname{0.936}
\expandafter\def\csname v@CEX/agg/k3/rand\endcsname{0.885}
\expandafter\def\csname v@CEX/agg/k3/task\endcsname{0.719}
\expandafter\def\csname v@CEX/agg/k5/feat\endcsname{0.953}
\expandafter\def\csname v@CEX/agg/k5/rand\endcsname{0.911}
\expandafter\def\csname v@CEX/agg/k5/task\endcsname{0.753}
\expandafter\def\csname v@CEX/ba/S\endcsname{25.0}
\expandafter\def\csname v@CEX/ba/task\endcsname{31.5}
\expandafter\def\csname v@CEX/ba/tslr\endcsname{36.4}
\expandafter\def\csname v@CEX/ba/tslr/bs\endcsname{34.7--38.1}
\expandafter\def\csname v@CEX/d/feat-task/clf\endcsname{0.263}
\expandafter\def\csname v@CEX/d/feat-task/clf/bs\endcsname{0.243--0.283}
\expandafter\def\csname v@CEX/d/feat-task/clf/jk\endcsname{0.236--0.290}
\expandafter\def\csname v@CEX/d/feat-task/euclid\endcsname{0.233}
\expandafter\def\csname v@CEX/d/feat-task/euclid/jk\endcsname{0.207--0.260}
\expandafter\def\csname v@CEX/d/tsf-tslr/clf\endcsname{0.402}
\expandafter\def\csname v@CEX/d/tsf-tslr/clf/bs\endcsname{0.387--0.416}
\expandafter\def\csname v@CEX/d/tsf-tslr/clf/jk\endcsname{0.381--0.422}
\expandafter\def\csname v@CEX/d/tsf-tslr/euclid\endcsname{0.299}
\expandafter\def\csname v@CEX/d/tsf-tslr/euclid/jk\endcsname{0.272--0.326}
\expandafter\def\csname v@CEX/fam/G/clf/minus\endcsname{0.175}
\expandafter\def\csname v@CEX/fam/G/clf/minus/jk\endcsname{0.144--0.205}
\expandafter\def\csname v@CEX/fam/G/clf/pct\endcsname{0}
\expandafter\def\csname v@CEX/fam/G/clf/q025\endcsname{0.788}
\expandafter\def\csname v@CEX/fam/G/clf/q975\endcsname{0.832}
\expandafter\def\csname v@CEX/fam/G/euclid/pct\endcsname{0}
\expandafter\def\csname v@CEX/fam/G/euclid/q025\endcsname{0.787}
\expandafter\def\csname v@CEX/fam/G/euclid/q975\endcsname{0.833}
\expandafter\def\csname v@CEX/fam/G/icc\endcsname{0.70}
\expandafter\def\csname v@CEX/fam/S/clf/minus\endcsname{$-$0.013}
\expandafter\def\csname v@CEX/fam/S/clf/minus/jk\endcsname{$-$0.028--0.002}
\expandafter\def\csname v@CEX/fam/S/clf/pct\endcsname{94}
\expandafter\def\csname v@CEX/fam/S/clf/q025\endcsname{0.611}
\expandafter\def\csname v@CEX/fam/S/clf/q975\endcsname{0.640}
\expandafter\def\csname v@CEX/fam/S/euclid/pct\endcsname{87}
\expandafter\def\csname v@CEX/fam/S/euclid/q025\endcsname{0.614}
\expandafter\def\csname v@CEX/fam/S/euclid/q975\endcsname{0.643}
\expandafter\def\csname v@CEX/fam/S/icc\endcsname{0.12}
\expandafter\def\csname v@CEX/fam/Sts/clf/minus\endcsname{$-$0.075}
\expandafter\def\csname v@CEX/fam/Sts/clf/minus/jk\endcsname{$-$0.096--$-$0.055}
\expandafter\def\csname v@CEX/fam/Sts/clf/pct\endcsname{100}
\expandafter\def\csname v@CEX/fam/Sts/clf/q025\endcsname{0.487}
\expandafter\def\csname v@CEX/fam/Sts/clf/q975\endcsname{0.553}
\expandafter\def\csname v@CEX/fam/Sts/clf/refminus\endcsname{0.075}
\expandafter\def\csname v@CEX/fam/Sts/clf/refminus/jk\endcsname{0.055--0.096}
\expandafter\def\csname v@CEX/fam/Sts/euclid/pct\endcsname{81}
\expandafter\def\csname v@CEX/fam/Sts/euclid/q025\endcsname{0.590}
\expandafter\def\csname v@CEX/fam/Sts/euclid/q975\endcsname{0.621}
\expandafter\def\csname v@CEX/fam/Sts/euclid/refminus\endcsname{0.010}
\expandafter\def\csname v@CEX/fam/Sts/euclid/refminus/jk\endcsname{$-$0.009--0.029}
\expandafter\def\csname v@CEX/fam/W/clf/minus\endcsname{$-$0.010}
\expandafter\def\csname v@CEX/fam/W/clf/minus/jk\endcsname{$-$0.026--0.006}
\expandafter\def\csname v@CEX/fam/W/clf/pct\endcsname{93}
\expandafter\def\csname v@CEX/fam/W/clf/q025\endcsname{0.615}
\expandafter\def\csname v@CEX/fam/W/clf/q975\endcsname{0.642}
\expandafter\def\csname v@CEX/fam/W/euclid/pct\endcsname{79}
\expandafter\def\csname v@CEX/fam/W/euclid/q025\endcsname{0.621}
\expandafter\def\csname v@CEX/fam/W/euclid/q975\endcsname{0.647}
\expandafter\def\csname v@CEX/fam/W/icc\endcsname{0.09}
\expandafter\def\csname v@CEX/feat/clf\endcsname{0.902}
\expandafter\def\csname v@CEX/feat/clf/bs\endcsname{0.889--0.914}
\expandafter\def\csname v@CEX/feat/clf/jk\endcsname{0.882--0.921}
\expandafter\def\csname v@CEX/feat/euclid\endcsname{0.872}
\expandafter\def\csname v@CEX/feat/euclid/jk\endcsname{0.851--0.893}
\expandafter\def\csname v@CEX/icc/feat\endcsname{0.79}
\expandafter\def\csname v@CEX/icc/idref\endcsname{0.90}
\expandafter\def\csname v@CEX/icc/rand\endcsname{0.72}
\expandafter\def\csname v@CEX/icc/task\endcsname{0.13}
\expandafter\def\csname v@CEX/icc/tsf\endcsname{0.28}
\expandafter\def\csname v@CEX/icc/tslr\endcsname{0.01}
\expandafter\def\csname v@CEX/idref/clf\endcsname{0.884}
\expandafter\def\csname v@CEX/idref/clf/bs\endcsname{0.870--0.898}
\expandafter\def\csname v@CEX/idref/clf/jk\endcsname{0.862--0.906}
\expandafter\def\csname v@CEX/idref/euclid\endcsname{0.888}
\expandafter\def\csname v@CEX/idref/euclid/jk\endcsname{0.867--0.909}
\expandafter\def\csname v@CEX/open/feat/far1/dir\endcsname{16.8}
\expandafter\def\csname v@CEX/open/feat/far1/dir/bs\endcsname{13.3--20.6}
\expandafter\def\csname v@CEX/open/feat/far1/far_observed\endcsname{1.2}
\expandafter\def\csname v@CEX/open/feat/far1/fpir\endcsname{4.7}
\expandafter\def\csname v@CEX/open/feat/far1/ppvA\endcsname{3.5}
\expandafter\def\csname v@CEX/open/feat/far1/ppvB\endcsname{28.3}
\expandafter\def\csname v@CEX/open/feat/far1/tar\endcsname{17.3}
\expandafter\def\csname v@CEX/open/feat/far5/dir\endcsname{44.6}
\expandafter\def\csname v@CEX/open/feat/far5/dir/bs\endcsname{40.4--48.9}
\expandafter\def\csname v@CEX/open/feat/far5/far_observed\endcsname{6.1}
\expandafter\def\csname v@CEX/open/feat/far5/fpir\endcsname{21.2}
\expandafter\def\csname v@CEX/open/feat/far5/ppvA\endcsname{2.1}
\expandafter\def\csname v@CEX/open/feat/far5/ppvB\endcsname{19.0}
\expandafter\def\csname v@CEX/open/feat/far5/tar\endcsname{48.0}
\expandafter\def\csname v@CEX/open/feat/rank\endcsname{76.9}
\expandafter\def\csname v@CEX/open/feat/rank/bs\endcsname{74.6--79.1}
\expandafter\def\csname v@CEX/open/rand/far1/dir\endcsname{10.0}
\expandafter\def\csname v@CEX/open/rand/far1/dir/bs\endcsname{7.9--12.3}
\expandafter\def\csname v@CEX/open/rand/far1/far_observed\endcsname{1.1}
\expandafter\def\csname v@CEX/open/rand/far1/fpir\endcsname{4.8}
\expandafter\def\csname v@CEX/open/rand/far1/ppvA\endcsname{2.0}
\expandafter\def\csname v@CEX/open/rand/far1/ppvB\endcsname{18.7}
\expandafter\def\csname v@CEX/open/rand/far1/tar\endcsname{10.2}
\expandafter\def\csname v@CEX/open/rand/far5/dir\endcsname{28.4}
\expandafter\def\csname v@CEX/open/rand/far5/dir/bs\endcsname{25.2--31.8}
\expandafter\def\csname v@CEX/open/rand/far5/far_observed\endcsname{5.8}
\expandafter\def\csname v@CEX/open/rand/far5/fpir\endcsname{20.2}
\expandafter\def\csname v@CEX/open/rand/far5/ppvA\endcsname{1.4}
\expandafter\def\csname v@CEX/open/rand/far5/ppvB\endcsname{13.5}
\expandafter\def\csname v@CEX/open/rand/far5/tar\endcsname{30.6}
\expandafter\def\csname v@CEX/open/rand/rank\endcsname{63.0}
\expandafter\def\csname v@CEX/open/rand/rank/bs\endcsname{60.2--65.9}
\expandafter\def\csname v@CEX/open/task/far1/dir\endcsname{3.5}
\expandafter\def\csname v@CEX/open/task/far1/dir/bs\endcsname{2.6--4.7}
\expandafter\def\csname v@CEX/open/task/far1/far_observed\endcsname{1.3}
\expandafter\def\csname v@CEX/open/task/far1/fpir\endcsname{5.1}
\expandafter\def\csname v@CEX/open/task/far1/ppvA\endcsname{0.7}
\expandafter\def\csname v@CEX/open/task/far1/ppvB\endcsname{7.2}
\expandafter\def\csname v@CEX/open/task/far1/tar\endcsname{3.7}
\expandafter\def\csname v@CEX/open/task/far5/dir\endcsname{11.5}
\expandafter\def\csname v@CEX/open/task/far5/dir/bs\endcsname{9.4--13.9}
\expandafter\def\csname v@CEX/open/task/far5/far_observed\endcsname{6.1}
\expandafter\def\csname v@CEX/open/task/far5/fpir\endcsname{19.9}
\expandafter\def\csname v@CEX/open/task/far5/ppvA\endcsname{0.6}
\expandafter\def\csname v@CEX/open/task/far5/ppvB\endcsname{6.0}
\expandafter\def\csname v@CEX/open/task/far5/tar\endcsname{13.3}
\expandafter\def\csname v@CEX/open/task/rank\endcsname{40.9}
\expandafter\def\csname v@CEX/open/task/rank/bs\endcsname{38.6--43.5}
\expandafter\def\csname v@CEX/rand/clf\endcsname{0.807}
\expandafter\def\csname v@CEX/rand/clf/bs\endcsname{0.790--0.824}
\expandafter\def\csname v@CEX/rand/clf/jk\endcsname{0.782--0.832}
\expandafter\def\csname v@CEX/rand/euclid\endcsname{0.808}
\expandafter\def\csname v@CEX/rand/euclid/jk\endcsname{0.784--0.833}
\expandafter\def\csname v@CEX/rho/G/max\endcsname{0.65}
\expandafter\def\csname v@CEX/rho/G/min\endcsname{0.46}
\expandafter\def\csname v@CEX/rho/max\endcsname{0.83}
\expandafter\def\csname v@CEX/rho/min\endcsname{0.81}
\expandafter\def\csname v@CEX/sh/a0.01/auc\endcsname{0.641}
\expandafter\def\csname v@CEX/sh/a0.01/auc/jk\endcsname{0.619--0.664}
\expandafter\def\csname v@CEX/sh/a0.01/ba/all\endcsname{31.7}
\expandafter\def\csname v@CEX/sh/a0.01/icc\endcsname{0.17}
\expandafter\def\csname v@CEX/sh/a0.01/minus\endcsname{0.003}
\expandafter\def\csname v@CEX/sh/a0.01/minus/jk\endcsname{$-$0.005--0.010}
\expandafter\def\csname v@CEX/sh/a0.03/auc\endcsname{0.643}
\expandafter\def\csname v@CEX/sh/a0.03/auc/jk\endcsname{0.620--0.665}
\expandafter\def\csname v@CEX/sh/a0.03/ba/all\endcsname{31.4}
\expandafter\def\csname v@CEX/sh/a0.03/icc\endcsname{0.20}
\expandafter\def\csname v@CEX/sh/a0.03/minus\endcsname{0.004}
\expandafter\def\csname v@CEX/sh/a0.03/minus/jk\endcsname{$-$0.009--0.017}
\expandafter\def\csname v@CEX/sh/a0.1/auc\endcsname{0.649}
\expandafter\def\csname v@CEX/sh/a0.1/auc/jk\endcsname{0.626--0.672}
\expandafter\def\csname v@CEX/sh/a0.1/ba/all\endcsname{31.3}
\expandafter\def\csname v@CEX/sh/a0.1/icc\endcsname{0.26}
\expandafter\def\csname v@CEX/sh/a0.1/minus\endcsname{0.011}
\expandafter\def\csname v@CEX/sh/a0.1/minus/jk\endcsname{$-$0.007--0.028}
\expandafter\def\csname v@CEX/sh/a0.3/auc\endcsname{0.672}
\expandafter\def\csname v@CEX/sh/a0.3/auc/jk\endcsname{0.649--0.694}
\expandafter\def\csname v@CEX/sh/a0.3/ba/all\endcsname{30.2}
\expandafter\def\csname v@CEX/sh/a0.3/icc\endcsname{0.35}
\expandafter\def\csname v@CEX/sh/a0.3/minus\endcsname{0.033}
\expandafter\def\csname v@CEX/sh/a0.3/minus/jk\endcsname{0.012--0.054}
\expandafter\def\csname v@CEX/sh/a0.6/auc\endcsname{0.721}
\expandafter\def\csname v@CEX/sh/a0.6/auc/jk\endcsname{0.697--0.745}
\expandafter\def\csname v@CEX/sh/a0.6/ba/all\endcsname{28.5}
\expandafter\def\csname v@CEX/sh/a0.6/icc\endcsname{0.48}
\expandafter\def\csname v@CEX/sh/a0.6/minus\endcsname{0.082}
\expandafter\def\csname v@CEX/sh/a0.6/minus/jk\endcsname{0.056--0.108}
\expandafter\def\csname v@CEX/sh/a0.9/auc\endcsname{0.814}
\expandafter\def\csname v@CEX/sh/a0.9/auc/jk\endcsname{0.789--0.839}
\expandafter\def\csname v@CEX/sh/a0.9/ba/all\endcsname{27.6}
\expandafter\def\csname v@CEX/sh/a0.9/icc\endcsname{0.73}
\expandafter\def\csname v@CEX/sh/a0.9/minus\endcsname{0.175}
\expandafter\def\csname v@CEX/sh/a0.9/minus/jk\endcsname{0.145--0.206}
\expandafter\def\csname v@CEX/sh/a1/auc\endcsname{0.826}
\expandafter\def\csname v@CEX/sh/a1/auc/jk\endcsname{0.798--0.854}
\expandafter\def\csname v@CEX/sh/a1/ba/all\endcsname{25.8}
\expandafter\def\csname v@CEX/sh/a1/icc\endcsname{0.88}
\expandafter\def\csname v@CEX/sh/a1/minus\endcsname{0.187}
\expandafter\def\csname v@CEX/sh/a1/minus/jk\endcsname{0.153--0.222}
\expandafter\def\csname v@CEX/sh/ref/auc\endcsname{0.639}
\expandafter\def\csname v@CEX/sh/ref/auc/jk\endcsname{0.617--0.660}
\expandafter\def\csname v@CEX/sh/ref/ba/all\endcsname{31.5}
\expandafter\def\csname v@CEX/sh/ref/icc\endcsname{0.14}
\expandafter\def\csname v@CEX/std/feat/dsys\endcsname{0.55}
\expandafter\def\csname v@CEX/std/feat/eer\endcsname{18.0}
\expandafter\def\csname v@CEX/std/feat/tar\endcsname{17.6}
\expandafter\def\csname v@CEX/std/gmed/dsys\endcsname{0.38}
\expandafter\def\csname v@CEX/std/gmed/eer\endcsname{25.9}
\expandafter\def\csname v@CEX/std/gmed/tar\endcsname{9.5}
\expandafter\def\csname v@CEX/std/rand/dsys\endcsname{0.37}
\expandafter\def\csname v@CEX/std/rand/eer\endcsname{26.5}
\expandafter\def\csname v@CEX/std/rand/tar\endcsname{8.9}
\expandafter\def\csname v@CEX/std/task/dsys\endcsname{0.12}
\expandafter\def\csname v@CEX/std/task/eer\endcsname{41.1}
\expandafter\def\csname v@CEX/std/task/tar\endcsname{3.3}
\expandafter\def\csname v@CEX/task/clf\endcsname{0.639}
\expandafter\def\csname v@CEX/task/clf/bs\endcsname{0.617--0.659}
\expandafter\def\csname v@CEX/task/clf/jk\endcsname{0.617--0.660}
\expandafter\def\csname v@CEX/task/euclid\endcsname{0.639}
\expandafter\def\csname v@CEX/task/euclid/jk\endcsname{0.617--0.660}
\expandafter\def\csname v@CEX/tr/G\endcsname{0.79}
\expandafter\def\csname v@CEX/tr/W\endcsname{0.10}
\expandafter\def\csname v@CEX/tr/task\endcsname{0.14}
\expandafter\def\csname v@CEX/tsf/clf\endcsname{0.996}
\expandafter\def\csname v@CEX/tsf/clf/bs\endcsname{0.994--0.998}
\expandafter\def\csname v@CEX/tsf/clf/jk\endcsname{0.994--0.998}
\expandafter\def\csname v@CEX/tsf/euclid\endcsname{0.912}
\expandafter\def\csname v@CEX/tsf/euclid/jk\endcsname{0.885--0.939}
\expandafter\def\csname v@CEX/tslr/clf\endcsname{0.594}
\expandafter\def\csname v@CEX/tslr/clf/bs\endcsname{0.580--0.609}
\expandafter\def\csname v@CEX/tslr/clf/jk\endcsname{0.573--0.615}
\expandafter\def\csname v@CEX/tslr/euclid\endcsname{0.613}
\expandafter\def\csname v@CEX/tslr/euclid/jk\endcsname{0.593--0.634}
\expandafter\def\csname v@CIM/R4/short\endcsname{conditions not met}
\expandafter\def\csname v@CIM/ba/task\endcsname{29.4}
\expandafter\def\csname v@CIM/ba/tslr/bs\endcsname{29.2--32.1}
\expandafter\def\csname v@CIM/d/feat-task/clf\endcsname{0.282}
\expandafter\def\csname v@CIM/d/feat-task/clf/bs\endcsname{0.261--0.301}
\expandafter\def\csname v@CIM/d/feat-task/clf/jk\endcsname{0.252--0.311}
\expandafter\def\csname v@CIM/d/feat-task/euclid\endcsname{0.252}
\expandafter\def\csname v@CIM/d/feat-task/euclid/jk\endcsname{0.226--0.279}
\expandafter\def\csname v@CIM/d/tsf-tslr/clf\endcsname{0.432}
\expandafter\def\csname v@CIM/d/tsf-tslr/clf/bs\endcsname{0.415--0.450}
\expandafter\def\csname v@CIM/d/tsf-tslr/clf/jk\endcsname{0.407--0.458}
\expandafter\def\csname v@CIM/d/tsf-tslr/euclid\endcsname{0.264}
\expandafter\def\csname v@CIM/d/tsf-tslr/euclid/jk\endcsname{0.234--0.295}
\expandafter\def\csname v@CIM/fam/G/clf/minus\endcsname{0.194}
\expandafter\def\csname v@CIM/fam/G/clf/minus/jk\endcsname{0.163--0.224}
\expandafter\def\csname v@CIM/fam/G/clf/pct\endcsname{0}
\expandafter\def\csname v@CIM/fam/G/clf/q025\endcsname{0.800}
\expandafter\def\csname v@CIM/fam/G/clf/q975\endcsname{0.844}
\expandafter\def\csname v@CIM/fam/G/euclid/pct\endcsname{0}
\expandafter\def\csname v@CIM/fam/G/euclid/q025\endcsname{0.799}
\expandafter\def\csname v@CIM/fam/G/euclid/q975\endcsname{0.844}
\expandafter\def\csname v@CIM/fam/G/icc\endcsname{0.71}
\expandafter\def\csname v@CIM/fam/S/clf/minus\endcsname{$-$0.002}
\expandafter\def\csname v@CIM/fam/S/clf/minus/jk\endcsname{$-$0.020--0.016}
\expandafter\def\csname v@CIM/fam/S/clf/pct\endcsname{56}
\expandafter\def\csname v@CIM/fam/S/clf/q025\endcsname{0.612}
\expandafter\def\csname v@CIM/fam/S/clf/q975\endcsname{0.642}
\expandafter\def\csname v@CIM/fam/S/euclid/pct\endcsname{41}
\expandafter\def\csname v@CIM/fam/S/euclid/q025\endcsname{0.618}
\expandafter\def\csname v@CIM/fam/S/euclid/q975\endcsname{0.645}
\expandafter\def\csname v@CIM/fam/S/icc\endcsname{0.12}
\expandafter\def\csname v@CIM/fam/Sts/clf/minus\endcsname{$-$0.054}
\expandafter\def\csname v@CIM/fam/Sts/clf/minus/jk\endcsname{$-$0.080--$-$0.028}
\expandafter\def\csname v@CIM/fam/Sts/clf/pct\endcsname{100}
\expandafter\def\csname v@CIM/fam/Sts/clf/q025\endcsname{0.470}
\expandafter\def\csname v@CIM/fam/Sts/clf/q975\endcsname{0.551}
\expandafter\def\csname v@CIM/fam/Sts/euclid/pct\endcsname{100}
\expandafter\def\csname v@CIM/fam/Sts/euclid/q025\endcsname{0.589}
\expandafter\def\csname v@CIM/fam/Sts/euclid/q975\endcsname{0.624}
\expandafter\def\csname v@CIM/fam/Sts/euclid/refminus\endcsname{0.047}
\expandafter\def\csname v@CIM/fam/Sts/euclid/refminus/jk\endcsname{0.025--0.070}
\expandafter\def\csname v@CIM/fam/W/clf/minus\endcsname{0.001}
\expandafter\def\csname v@CIM/fam/W/clf/minus/jk\endcsname{$-$0.018--0.020}
\expandafter\def\csname v@CIM/fam/W/clf/pct\endcsname{43}
\expandafter\def\csname v@CIM/fam/W/clf/q025\endcsname{0.619}
\expandafter\def\csname v@CIM/fam/W/clf/q975\endcsname{0.646}
\expandafter\def\csname v@CIM/fam/W/euclid/pct\endcsname{18}
\expandafter\def\csname v@CIM/fam/W/euclid/q025\endcsname{0.624}
\expandafter\def\csname v@CIM/fam/W/euclid/q975\endcsname{0.651}
\expandafter\def\csname v@CIM/fam/W/icc\endcsname{0.10}
\expandafter\def\csname v@CIM/feat/clf\endcsname{0.913}
\expandafter\def\csname v@CIM/feat/clf/bs\endcsname{0.901--0.925}
\expandafter\def\csname v@CIM/feat/clf/jk\endcsname{0.895--0.931}
\expandafter\def\csname v@CIM/feat/euclid\endcsname{0.884}
\expandafter\def\csname v@CIM/feat/euclid/jk\endcsname{0.863--0.905}
\expandafter\def\csname v@CIM/icc/feat\endcsname{0.80}
\expandafter\def\csname v@CIM/icc/idref\endcsname{0.92}
\expandafter\def\csname v@CIM/icc/rand\endcsname{0.72}
\expandafter\def\csname v@CIM/icc/task\endcsname{0.13}
\expandafter\def\csname v@CIM/icc/tsf\endcsname{0.29}
\expandafter\def\csname v@CIM/icc/tslr\endcsname{0.00}
\expandafter\def\csname v@CIM/idref/clf\endcsname{0.898}
\expandafter\def\csname v@CIM/idref/clf/bs\endcsname{0.885--0.910}
\expandafter\def\csname v@CIM/idref/clf/jk\endcsname{0.878--0.917}
\expandafter\def\csname v@CIM/idref/euclid\endcsname{0.901}
\expandafter\def\csname v@CIM/idref/euclid/jk\endcsname{0.882--0.920}
\expandafter\def\csname v@CIM/rand/clf\endcsname{0.813}
\expandafter\def\csname v@CIM/rand/clf/bs\endcsname{0.795--0.831}
\expandafter\def\csname v@CIM/rand/clf/jk\endcsname{0.786--0.840}
\expandafter\def\csname v@CIM/rand/euclid\endcsname{0.815}
\expandafter\def\csname v@CIM/rand/euclid/jk\endcsname{0.788--0.841}
\expandafter\def\csname v@CIM/rho/max\endcsname{0.83}
\expandafter\def\csname v@CIM/rho/min\endcsname{0.81}
\expandafter\def\csname v@CIM/std/feat/dsys\endcsname{0.58}
\expandafter\def\csname v@CIM/std/feat/eer\endcsname{17.0}
\expandafter\def\csname v@CIM/std/feat/tar\endcsname{22.1}
\expandafter\def\csname v@CIM/std/gmed/dsys\endcsname{0.40}
\expandafter\def\csname v@CIM/std/gmed/eer\endcsname{25.2}
\expandafter\def\csname v@CIM/std/gmed/tar\endcsname{9.6}
\expandafter\def\csname v@CIM/std/rand/dsys\endcsname{0.38}
\expandafter\def\csname v@CIM/std/rand/eer\endcsname{26.1}
\expandafter\def\csname v@CIM/std/rand/tar\endcsname{10.0}
\expandafter\def\csname v@CIM/std/task/dsys\endcsname{0.11}
\expandafter\def\csname v@CIM/std/task/eer\endcsname{41.7}
\expandafter\def\csname v@CIM/std/task/tar\endcsname{2.9}
\expandafter\def\csname v@CIM/task/clf\endcsname{0.632}
\expandafter\def\csname v@CIM/task/clf/bs\endcsname{0.612--0.652}
\expandafter\def\csname v@CIM/task/clf/jk\endcsname{0.607--0.656}
\expandafter\def\csname v@CIM/task/euclid\endcsname{0.632}
\expandafter\def\csname v@CIM/task/euclid/jk\endcsname{0.608--0.655}
\expandafter\def\csname v@CIM/tr/G\endcsname{0.81}
\expandafter\def\csname v@CIM/tr/W\endcsname{0.11}
\expandafter\def\csname v@CIM/tr/task\endcsname{0.14}
\expandafter\def\csname v@CIM/tsf/clf\endcsname{0.998}
\expandafter\def\csname v@CIM/tsf/clf/bs\endcsname{0.997--0.999}
\expandafter\def\csname v@CIM/tsf/clf/jk\endcsname{0.997--0.999}
\expandafter\def\csname v@CIM/tsf/euclid\endcsname{0.920}
\expandafter\def\csname v@CIM/tsf/euclid/jk\endcsname{0.893--0.946}
\expandafter\def\csname v@CIM/tslr/clf\endcsname{0.566}
\expandafter\def\csname v@CIM/tslr/clf/bs\endcsname{0.548--0.584}
\expandafter\def\csname v@CIM/tslr/clf/jk\endcsname{0.540--0.592}
\expandafter\def\csname v@CIM/tslr/euclid\endcsname{0.656}
\expandafter\def\csname v@CIM/tslr/euclid/jk\endcsname{0.629--0.682}
\expandafter\def\csname v@ELR/R1/short\endcsname{inside S range}
\expandafter\def\csname v@ELR/R2/short\endcsname{met}
\expandafter\def\csname v@ELR/R3/short\endcsname{supported}
\expandafter\def\csname v@ELR/R4/short\endcsname{met}
\expandafter\def\csname v@ELR/agg/k1/feat\endcsname{0.879}
\expandafter\def\csname v@ELR/agg/k1/rand\endcsname{0.757}
\expandafter\def\csname v@ELR/agg/k1/task\endcsname{0.563}
\expandafter\def\csname v@ELR/agg/k3/feat\endcsname{0.945}
\expandafter\def\csname v@ELR/agg/k3/rand\endcsname{0.818}
\expandafter\def\csname v@ELR/agg/k3/task\endcsname{0.603}
\expandafter\def\csname v@ELR/agg/k5/feat\endcsname{0.961}
\expandafter\def\csname v@ELR/agg/k5/rand\endcsname{0.846}
\expandafter\def\csname v@ELR/agg/k5/task\endcsname{0.621}
\expandafter\def\csname v@ELR/ba/S\endcsname{49.9}
\expandafter\def\csname v@ELR/ba/Scsp\endcsname{50.4}
\expandafter\def\csname v@ELR/ba/Sts\endcsname{50.1}
\expandafter\def\csname v@ELR/ba/csplda\endcsname{59.4}
\expandafter\def\csname v@ELR/ba/csplda/bs\endcsname{57.5--61.3}
\expandafter\def\csname v@ELR/ba/task\endcsname{54.0}
\expandafter\def\csname v@ELR/ba/task/bs\endcsname{52.6--55.4}
\expandafter\def\csname v@ELR/ba/tslr\endcsname{59.2}
\expandafter\def\csname v@ELR/ba/tslr/bs\endcsname{57.4--61.0}
\expandafter\def\csname v@ELR/cspf/clf\endcsname{0.899}
\expandafter\def\csname v@ELR/cspf/clf/bs\endcsname{0.884--0.913}
\expandafter\def\csname v@ELR/cspf/clf/jk\endcsname{0.879--0.919}
\expandafter\def\csname v@ELR/cspf/euclid\endcsname{0.899}
\expandafter\def\csname v@ELR/cspf/euclid/jk\endcsname{0.879--0.918}
\expandafter\def\csname v@ELR/csplda/clf\endcsname{0.620}
\expandafter\def\csname v@ELR/csplda/clf/bs\endcsname{0.600--0.639}
\expandafter\def\csname v@ELR/csplda/clf/jk\endcsname{0.590--0.649}
\expandafter\def\csname v@ELR/csplda/euclid\endcsname{0.620}
\expandafter\def\csname v@ELR/csplda/euclid/jk\endcsname{0.590--0.649}
\expandafter\def\csname v@ELR/d/cspf-csplda/clf\endcsname{0.279}
\expandafter\def\csname v@ELR/d/cspf-csplda/clf/bs\endcsname{0.261--0.297}
\expandafter\def\csname v@ELR/d/cspf-csplda/clf/jk\endcsname{0.250--0.309}
\expandafter\def\csname v@ELR/d/cspf-csplda/euclid\endcsname{0.279}
\expandafter\def\csname v@ELR/d/cspf-csplda/euclid/jk\endcsname{0.250--0.308}
\expandafter\def\csname v@ELR/d/feat-task/clf\endcsname{0.343}
\expandafter\def\csname v@ELR/d/feat-task/clf/bs\endcsname{0.326--0.360}
\expandafter\def\csname v@ELR/d/feat-task/clf/jk\endcsname{0.317--0.369}
\expandafter\def\csname v@ELR/d/feat-task/euclid\endcsname{0.315}
\expandafter\def\csname v@ELR/d/feat-task/euclid/jk\endcsname{0.291--0.339}
\expandafter\def\csname v@ELR/d/tsf-tslr/clf\endcsname{0.439}
\expandafter\def\csname v@ELR/d/tsf-tslr/clf/bs\endcsname{0.424--0.452}
\expandafter\def\csname v@ELR/d/tsf-tslr/clf/jk\endcsname{0.419--0.459}
\expandafter\def\csname v@ELR/d/tsf-tslr/euclid\endcsname{0.356}
\expandafter\def\csname v@ELR/d/tsf-tslr/euclid/jk\endcsname{0.326--0.387}
\expandafter\def\csname v@ELR/fam/G/clf/minus\endcsname{0.143}
\expandafter\def\csname v@ELR/fam/G/clf/minus/jk\endcsname{0.117--0.169}
\expandafter\def\csname v@ELR/fam/G/clf/pct\endcsname{0}
\expandafter\def\csname v@ELR/fam/G/clf/q025\endcsname{0.642}
\expandafter\def\csname v@ELR/fam/G/clf/q50\endcsname{0.706}
\expandafter\def\csname v@ELR/fam/G/clf/q975\endcsname{0.765}
\expandafter\def\csname v@ELR/fam/G/euclid/pct\endcsname{0}
\expandafter\def\csname v@ELR/fam/G/euclid/q025\endcsname{0.642}
\expandafter\def\csname v@ELR/fam/G/euclid/q975\endcsname{0.765}
\expandafter\def\csname v@ELR/fam/G/icc\endcsname{0.74}
\expandafter\def\csname v@ELR/fam/S/clf/minus\endcsname{0.011}
\expandafter\def\csname v@ELR/fam/S/clf/minus/jk\endcsname{$-$0.006--0.028}
\expandafter\def\csname v@ELR/fam/S/clf/pct\endcsname{14}
\expandafter\def\csname v@ELR/fam/S/clf/q025\endcsname{0.558}
\expandafter\def\csname v@ELR/fam/S/clf/q975\endcsname{0.591}
\expandafter\def\csname v@ELR/fam/S/euclid/pct\endcsname{14}
\expandafter\def\csname v@ELR/fam/S/euclid/q025\endcsname{0.558}
\expandafter\def\csname v@ELR/fam/S/euclid/q975\endcsname{0.591}
\expandafter\def\csname v@ELR/fam/S/icc\endcsname{0.12}
\expandafter\def\csname v@ELR/fam/Scsp/clf/minus\endcsname{0.049}
\expandafter\def\csname v@ELR/fam/Scsp/clf/minus/jk\endcsname{0.023--0.076}
\expandafter\def\csname v@ELR/fam/Scsp/clf/pct\endcsname{5}
\expandafter\def\csname v@ELR/fam/Scsp/clf/q025\endcsname{0.638}
\expandafter\def\csname v@ELR/fam/Scsp/clf/q975\endcsname{0.704}
\expandafter\def\csname v@ELR/fam/Scsp/clf/refminus\endcsname{$-$0.049}
\expandafter\def\csname v@ELR/fam/Scsp/clf/refminus/jk\endcsname{$-$0.076--$-$0.023}
\expandafter\def\csname v@ELR/fam/Scsp/euclid/pct\endcsname{5}
\expandafter\def\csname v@ELR/fam/Scsp/euclid/q025\endcsname{0.638}
\expandafter\def\csname v@ELR/fam/Scsp/euclid/q975\endcsname{0.704}
\expandafter\def\csname v@ELR/fam/Sts/clf/mean\endcsname{0.481}
\expandafter\def\csname v@ELR/fam/Sts/clf/minus\endcsname{$-$0.076}
\expandafter\def\csname v@ELR/fam/Sts/clf/minus/jk\endcsname{$-$0.097--$-$0.055}
\expandafter\def\csname v@ELR/fam/Sts/clf/pct\endcsname{100}
\expandafter\def\csname v@ELR/fam/Sts/clf/q025\endcsname{0.452}
\expandafter\def\csname v@ELR/fam/Sts/clf/q975\endcsname{0.513}
\expandafter\def\csname v@ELR/fam/Sts/clf/refminus\endcsname{0.076}
\expandafter\def\csname v@ELR/fam/Sts/clf/refminus/jk\endcsname{0.055--0.097}
\expandafter\def\csname v@ELR/fam/Sts/euclid/mean\endcsname{0.546}
\expandafter\def\csname v@ELR/fam/Sts/euclid/pct\endcsname{95}
\expandafter\def\csname v@ELR/fam/Sts/euclid/q025\endcsname{0.537}
\expandafter\def\csname v@ELR/fam/Sts/euclid/q975\endcsname{0.557}
\expandafter\def\csname v@ELR/fam/Sts/euclid/refminus\endcsname{0.012}
\expandafter\def\csname v@ELR/fam/Sts/euclid/refminus/jk\endcsname{$-$0.007--0.030}
\expandafter\def\csname v@ELR/fam/W/clf/minus\endcsname{0.009}
\expandafter\def\csname v@ELR/fam/W/clf/minus/jk\endcsname{$-$0.007--0.025}
\expandafter\def\csname v@ELR/fam/W/clf/pct\endcsname{13}
\expandafter\def\csname v@ELR/fam/W/clf/q025\endcsname{0.557}
\expandafter\def\csname v@ELR/fam/W/clf/q975\endcsname{0.589}
\expandafter\def\csname v@ELR/fam/W/euclid/pct\endcsname{13}
\expandafter\def\csname v@ELR/fam/W/euclid/q025\endcsname{0.557}
\expandafter\def\csname v@ELR/fam/W/euclid/q975\endcsname{0.589}
\expandafter\def\csname v@ELR/fam/W/icc\endcsname{0.09}
\expandafter\def\csname v@ELR/feat/clf\endcsname{0.906}
\expandafter\def\csname v@ELR/feat/clf/bs\endcsname{0.893--0.918}
\expandafter\def\csname v@ELR/feat/clf/jk\endcsname{0.887--0.925}
\expandafter\def\csname v@ELR/feat/euclid\endcsname{0.878}
\expandafter\def\csname v@ELR/feat/euclid/jk\endcsname{0.858--0.897}
\expandafter\def\csname v@ELR/icc/csplda\endcsname{0.50}
\expandafter\def\csname v@ELR/icc/feat\endcsname{0.81}
\expandafter\def\csname v@ELR/icc/idref\endcsname{0.94}
\expandafter\def\csname v@ELR/icc/rand\endcsname{0.81}
\expandafter\def\csname v@ELR/icc/task\endcsname{0.10}
\expandafter\def\csname v@ELR/icc/tsf\endcsname{0.28}
\expandafter\def\csname v@ELR/icc/tslr\endcsname{$-$0.01}
\expandafter\def\csname v@ELR/idref/clf\endcsname{0.839}
\expandafter\def\csname v@ELR/idref/clf/bs\endcsname{0.824--0.853}
\expandafter\def\csname v@ELR/idref/clf/jk\endcsname{0.812--0.865}
\expandafter\def\csname v@ELR/idref/euclid\endcsname{0.839}
\expandafter\def\csname v@ELR/idref/euclid/jk\endcsname{0.812--0.865}
\expandafter\def\csname v@ELR/n\endcsname{109}
\expandafter\def\csname v@ELR/open/feat/far1/dir\endcsname{19.4}
\expandafter\def\csname v@ELR/open/feat/far1/dir/bs\endcsname{15.5--23.4}
\expandafter\def\csname v@ELR/open/feat/far1/far_observed\endcsname{1.2}
\expandafter\def\csname v@ELR/open/feat/far1/fpir\endcsname{5.0}
\expandafter\def\csname v@ELR/open/feat/far1/ppvA\endcsname{3.8}
\expandafter\def\csname v@ELR/open/feat/far1/ppvB\endcsname{30.0}
\expandafter\def\csname v@ELR/open/feat/far1/tar\endcsname{19.9}
\expandafter\def\csname v@ELR/open/feat/far5/dir\endcsname{46.0}
\expandafter\def\csname v@ELR/open/feat/far5/dir/bs\endcsname{41.4--50.6}
\expandafter\def\csname v@ELR/open/feat/far5/far_observed\endcsname{5.8}
\expandafter\def\csname v@ELR/open/feat/far5/fpir\endcsname{21.2}
\expandafter\def\csname v@ELR/open/feat/far5/ppvA\endcsname{2.1}
\expandafter\def\csname v@ELR/open/feat/far5/ppvB\endcsname{19.4}
\expandafter\def\csname v@ELR/open/feat/far5/tar\endcsname{49.4}
\expandafter\def\csname v@ELR/open/feat/rank\endcsname{78.0}
\expandafter\def\csname v@ELR/open/feat/rank/bs\endcsname{75.6--80.4}
\expandafter\def\csname v@ELR/open/rand/far1/dir\endcsname{2.4}
\expandafter\def\csname v@ELR/open/rand/far1/dir/bs\endcsname{2.1--2.6}
\expandafter\def\csname v@ELR/open/rand/far1/far_observed\endcsname{1.0}
\expandafter\def\csname v@ELR/open/rand/far1/fpir\endcsname{4.3}
\expandafter\def\csname v@ELR/open/rand/far1/ppvA\endcsname{0.6}
\expandafter\def\csname v@ELR/open/rand/far1/ppvB\endcsname{5.8}
\expandafter\def\csname v@ELR/open/rand/far1/tar\endcsname{2.4}
\expandafter\def\csname v@ELR/open/rand/far5/dir\endcsname{10.8}
\expandafter\def\csname v@ELR/open/rand/far5/dir/bs\endcsname{9.7--11.9}
\expandafter\def\csname v@ELR/open/rand/far5/far_observed\endcsname{5.3}
\expandafter\def\csname v@ELR/open/rand/far5/fpir\endcsname{18.9}
\expandafter\def\csname v@ELR/open/rand/far5/ppvA\endcsname{0.6}
\expandafter\def\csname v@ELR/open/rand/far5/ppvB\endcsname{6.0}
\expandafter\def\csname v@ELR/open/rand/far5/tar\endcsname{11.6}
\expandafter\def\csname v@ELR/open/rand/rank\endcsname{45.8}
\expandafter\def\csname v@ELR/open/rand/rank/bs\endcsname{42.7--49.2}
\expandafter\def\csname v@ELR/open/task/far1/dir\endcsname{1.4}
\expandafter\def\csname v@ELR/open/task/far1/dir/bs\endcsname{1.2--1.6}
\expandafter\def\csname v@ELR/open/task/far1/far_observed\endcsname{1.1}
\expandafter\def\csname v@ELR/open/task/far1/fpir\endcsname{4.4}
\expandafter\def\csname v@ELR/open/task/far1/ppvA\endcsname{0.3}
\expandafter\def\csname v@ELR/open/task/far1/ppvB\endcsname{3.4}
\expandafter\def\csname v@ELR/open/task/far1/tar\endcsname{1.4}
\expandafter\def\csname v@ELR/open/task/far5/dir\endcsname{6.7}
\expandafter\def\csname v@ELR/open/task/far5/dir/bs\endcsname{6.1--7.3}
\expandafter\def\csname v@ELR/open/task/far5/far_observed\endcsname{5.7}
\expandafter\def\csname v@ELR/open/task/far5/fpir\endcsname{20.8}
\expandafter\def\csname v@ELR/open/task/far5/ppvA\endcsname{0.3}
\expandafter\def\csname v@ELR/open/task/far5/ppvB\endcsname{3.4}
\expandafter\def\csname v@ELR/open/task/far5/tar\endcsname{7.4}
\expandafter\def\csname v@ELR/open/task/rank\endcsname{31.9}
\expandafter\def\csname v@ELR/open/task/rank/bs\endcsname{30.1--33.8}
\expandafter\def\csname v@ELR/rand/clf\endcsname{0.754}
\expandafter\def\csname v@ELR/rand/clf/bs\endcsname{0.735--0.774}
\expandafter\def\csname v@ELR/rand/clf/jk\endcsname{0.726--0.782}
\expandafter\def\csname v@ELR/rand/euclid\endcsname{0.754}
\expandafter\def\csname v@ELR/rand/euclid/jk\endcsname{0.726--0.782}
\expandafter\def\csname v@ELR/rho/G/max\endcsname{0.97}
\expandafter\def\csname v@ELR/rho/G/min\endcsname{0.95}
\expandafter\def\csname v@ELR/rho/max\endcsname{0.86}
\expandafter\def\csname v@ELR/rho/min\endcsname{0.81}
\expandafter\def\csname v@ELR/sh/a0.01/auc\endcsname{0.561}
\expandafter\def\csname v@ELR/sh/a0.01/auc/jk\endcsname{0.540--0.582}
\expandafter\def\csname v@ELR/sh/a0.01/ba/all\endcsname{54.7}
\expandafter\def\csname v@ELR/sh/a0.01/icc\endcsname{0.12}
\expandafter\def\csname v@ELR/sh/a0.01/minus\endcsname{$-$0.002}
\expandafter\def\csname v@ELR/sh/a0.01/minus/jk\endcsname{$-$0.007--0.004}
\expandafter\def\csname v@ELR/sh/a0.03/auc\endcsname{0.561}
\expandafter\def\csname v@ELR/sh/a0.03/auc/jk\endcsname{0.539--0.583}
\expandafter\def\csname v@ELR/sh/a0.03/ba/all\endcsname{55.1}
\expandafter\def\csname v@ELR/sh/a0.03/icc\endcsname{0.14}
\expandafter\def\csname v@ELR/sh/a0.03/minus\endcsname{$-$0.002}
\expandafter\def\csname v@ELR/sh/a0.03/minus/jk\endcsname{$-$0.010--0.007}
\expandafter\def\csname v@ELR/sh/a0.1/auc\endcsname{0.566}
\expandafter\def\csname v@ELR/sh/a0.1/auc/jk\endcsname{0.545--0.586}
\expandafter\def\csname v@ELR/sh/a0.1/ba/all\endcsname{54.6}
\expandafter\def\csname v@ELR/sh/a0.1/icc\endcsname{0.19}
\expandafter\def\csname v@ELR/sh/a0.1/minus\endcsname{0.003}
\expandafter\def\csname v@ELR/sh/a0.1/minus/jk\endcsname{$-$0.009--0.014}
\expandafter\def\csname v@ELR/sh/a0.3/auc\endcsname{0.575}
\expandafter\def\csname v@ELR/sh/a0.3/auc/jk\endcsname{0.557--0.593}
\expandafter\def\csname v@ELR/sh/a0.3/ba/all\endcsname{54.2}
\expandafter\def\csname v@ELR/sh/a0.3/icc\endcsname{0.27}
\expandafter\def\csname v@ELR/sh/a0.3/minus\endcsname{0.013}
\expandafter\def\csname v@ELR/sh/a0.3/minus/jk\endcsname{$-$0.001--0.026}
\expandafter\def\csname v@ELR/sh/a0.6/auc\endcsname{0.585}
\expandafter\def\csname v@ELR/sh/a0.6/auc/jk\endcsname{0.568--0.602}
\expandafter\def\csname v@ELR/sh/a0.6/ba/all\endcsname{53.4}
\expandafter\def\csname v@ELR/sh/a0.6/icc\endcsname{0.32}
\expandafter\def\csname v@ELR/sh/a0.6/minus\endcsname{0.023}
\expandafter\def\csname v@ELR/sh/a0.6/minus/jk\endcsname{0.007--0.039}
\expandafter\def\csname v@ELR/sh/a0.9/auc\endcsname{0.622}
\expandafter\def\csname v@ELR/sh/a0.9/auc/jk\endcsname{0.599--0.644}
\expandafter\def\csname v@ELR/sh/a0.9/ba/all\endcsname{52.7}
\expandafter\def\csname v@ELR/sh/a0.9/icc\endcsname{0.51}
\expandafter\def\csname v@ELR/sh/a0.9/minus\endcsname{0.059}
\expandafter\def\csname v@ELR/sh/a0.9/minus/jk\endcsname{0.036--0.082}
\expandafter\def\csname v@ELR/sh/a1/auc\endcsname{0.774}
\expandafter\def\csname v@ELR/sh/a1/auc/jk\endcsname{0.743--0.805}
\expandafter\def\csname v@ELR/sh/a1/ba/all\endcsname{50.3}
\expandafter\def\csname v@ELR/sh/a1/icc\endcsname{0.86}
\expandafter\def\csname v@ELR/sh/a1/minus\endcsname{0.211}
\expandafter\def\csname v@ELR/sh/a1/minus/jk\endcsname{0.176--0.247}
\expandafter\def\csname v@ELR/sh/ref/auc\endcsname{0.563}
\expandafter\def\csname v@ELR/sh/ref/auc/jk\endcsname{0.543--0.582}
\expandafter\def\csname v@ELR/sh/ref/ba/all\endcsname{54.0}
\expandafter\def\csname v@ELR/sh/ref/icc\endcsname{0.10}
\expandafter\def\csname v@ELR/std/feat/dsys\endcsname{0.55}
\expandafter\def\csname v@ELR/std/feat/eer\endcsname{18.1}
\expandafter\def\csname v@ELR/std/feat/tar\endcsname{19.0}
\expandafter\def\csname v@ELR/std/gmed/dsys\endcsname{0.22}
\expandafter\def\csname v@ELR/std/gmed/eer\endcsname{34.6}
\expandafter\def\csname v@ELR/std/gmed/tar\endcsname{2.6}
\expandafter\def\csname v@ELR/std/rand/dsys\endcsname{0.29}
\expandafter\def\csname v@ELR/std/rand/eer\endcsname{30.8}
\expandafter\def\csname v@ELR/std/rand/tar\endcsname{3.0}
\expandafter\def\csname v@ELR/std/task/dsys\endcsname{0.06}
\expandafter\def\csname v@ELR/std/task/eer\endcsname{45.5}
\expandafter\def\csname v@ELR/std/task/tar\endcsname{1.3}
\expandafter\def\csname v@ELR/task/clf\endcsname{0.563}
\expandafter\def\csname v@ELR/task/clf/bs\endcsname{0.546--0.580}
\expandafter\def\csname v@ELR/task/clf/jk\endcsname{0.543--0.582}
\expandafter\def\csname v@ELR/task/euclid\endcsname{0.563}
\expandafter\def\csname v@ELR/task/euclid/jk\endcsname{0.543--0.582}
\expandafter\def\csname v@ELR/tr/G\endcsname{0.81}
\expandafter\def\csname v@ELR/tr/W\endcsname{0.11}
\expandafter\def\csname v@ELR/tr/task\endcsname{0.12}
\expandafter\def\csname v@ELR/tsf/clf\endcsname{0.996}
\expandafter\def\csname v@ELR/tsf/clf/bs\endcsname{0.994--0.998}
\expandafter\def\csname v@ELR/tsf/clf/jk\endcsname{0.994--0.999}
\expandafter\def\csname v@ELR/tsf/euclid\endcsname{0.914}
\expandafter\def\csname v@ELR/tsf/euclid/jk\endcsname{0.887--0.942}
\expandafter\def\csname v@ELR/tslr/clf\endcsname{0.558}
\expandafter\def\csname v@ELR/tslr/clf/bs\endcsname{0.544--0.572}
\expandafter\def\csname v@ELR/tslr/clf/jk\endcsname{0.538--0.578}
\expandafter\def\csname v@ELR/tslr/euclid\endcsname{0.558}
\expandafter\def\csname v@ELR/tslr/euclid/jk\endcsname{0.538--0.578}
\expandafter\def\csname v@ILR/R4/short\endcsname{conditions not met}
\expandafter\def\csname v@ILR/ba/csplda\endcsname{60.1}
\expandafter\def\csname v@ILR/ba/csplda/bs\endcsname{57.8--62.3}
\expandafter\def\csname v@ILR/ba/task\endcsname{54.0}
\expandafter\def\csname v@ILR/ba/tslr/bs\endcsname{53.1--56.7}
\expandafter\def\csname v@ILR/cspf/clf\endcsname{0.899}
\expandafter\def\csname v@ILR/cspf/clf/bs\endcsname{0.884--0.913}
\expandafter\def\csname v@ILR/cspf/clf/jk\endcsname{0.878--0.919}
\expandafter\def\csname v@ILR/cspf/euclid\endcsname{0.900}
\expandafter\def\csname v@ILR/cspf/euclid/jk\endcsname{0.879--0.921}
\expandafter\def\csname v@ILR/csplda/clf\endcsname{0.619}
\expandafter\def\csname v@ILR/csplda/clf/bs\endcsname{0.598--0.641}
\expandafter\def\csname v@ILR/csplda/clf/jk\endcsname{0.585--0.653}
\expandafter\def\csname v@ILR/csplda/euclid\endcsname{0.619}
\expandafter\def\csname v@ILR/csplda/euclid/jk\endcsname{0.585--0.653}
\expandafter\def\csname v@ILR/d/cspf-csplda/clf\endcsname{0.280}
\expandafter\def\csname v@ILR/d/cspf-csplda/clf/bs\endcsname{0.257--0.302}
\expandafter\def\csname v@ILR/d/cspf-csplda/clf/jk\endcsname{0.245--0.315}
\expandafter\def\csname v@ILR/d/cspf-csplda/euclid\endcsname{0.281}
\expandafter\def\csname v@ILR/d/cspf-csplda/euclid/jk\endcsname{0.246--0.316}
\expandafter\def\csname v@ILR/d/feat-task/clf\endcsname{0.338}
\expandafter\def\csname v@ILR/d/feat-task/clf/bs\endcsname{0.318--0.358}
\expandafter\def\csname v@ILR/d/feat-task/clf/jk\endcsname{0.310--0.365}
\expandafter\def\csname v@ILR/d/feat-task/euclid\endcsname{0.309}
\expandafter\def\csname v@ILR/d/feat-task/euclid/jk\endcsname{0.281--0.337}
\expandafter\def\csname v@ILR/d/tsf-tslr/clf\endcsname{0.443}
\expandafter\def\csname v@ILR/d/tsf-tslr/clf/bs\endcsname{0.430--0.455}
\expandafter\def\csname v@ILR/d/tsf-tslr/clf/jk\endcsname{0.424--0.461}
\expandafter\def\csname v@ILR/d/tsf-tslr/euclid\endcsname{0.364}
\expandafter\def\csname v@ILR/d/tsf-tslr/euclid/jk\endcsname{0.334--0.393}
\expandafter\def\csname v@ILR/fam/G/clf/minus\endcsname{0.135}
\expandafter\def\csname v@ILR/fam/G/clf/minus/jk\endcsname{0.106--0.164}
\expandafter\def\csname v@ILR/fam/G/clf/pct\endcsname{0}
\expandafter\def\csname v@ILR/fam/G/clf/q025\endcsname{0.643}
\expandafter\def\csname v@ILR/fam/G/clf/q975\endcsname{0.768}
\expandafter\def\csname v@ILR/fam/G/euclid/pct\endcsname{0}
\expandafter\def\csname v@ILR/fam/G/euclid/q025\endcsname{0.643}
\expandafter\def\csname v@ILR/fam/G/euclid/q975\endcsname{0.768}
\expandafter\def\csname v@ILR/fam/G/icc\endcsname{0.75}
\expandafter\def\csname v@ILR/fam/S/clf/minus\endcsname{0.003}
\expandafter\def\csname v@ILR/fam/S/clf/minus/jk\endcsname{$-$0.017--0.023}
\expandafter\def\csname v@ILR/fam/S/clf/pct\endcsname{36}
\expandafter\def\csname v@ILR/fam/S/clf/q025\endcsname{0.557}
\expandafter\def\csname v@ILR/fam/S/clf/q975\endcsname{0.593}
\expandafter\def\csname v@ILR/fam/S/euclid/pct\endcsname{36}
\expandafter\def\csname v@ILR/fam/S/euclid/q025\endcsname{0.557}
\expandafter\def\csname v@ILR/fam/S/euclid/q975\endcsname{0.593}
\expandafter\def\csname v@ILR/fam/S/icc\endcsname{0.12}
\expandafter\def\csname v@ILR/fam/Scsp/clf/minus\endcsname{0.061}
\expandafter\def\csname v@ILR/fam/Scsp/clf/minus/jk\endcsname{0.031--0.091}
\expandafter\def\csname v@ILR/fam/Scsp/clf/pct\endcsname{5}
\expandafter\def\csname v@ILR/fam/Scsp/clf/q025\endcsname{0.647}
\expandafter\def\csname v@ILR/fam/Scsp/clf/q975\endcsname{0.716}
\expandafter\def\csname v@ILR/fam/Scsp/clf/refminus\endcsname{$-$0.061}
\expandafter\def\csname v@ILR/fam/Scsp/clf/refminus/jk\endcsname{$-$0.091--$-$0.031}
\expandafter\def\csname v@ILR/fam/Scsp/euclid/pct\endcsname{5}
\expandafter\def\csname v@ILR/fam/Scsp/euclid/q025\endcsname{0.647}
\expandafter\def\csname v@ILR/fam/Scsp/euclid/q975\endcsname{0.716}
\expandafter\def\csname v@ILR/fam/Sts/clf/minus\endcsname{$-$0.067}
\expandafter\def\csname v@ILR/fam/Sts/clf/minus/jk\endcsname{$-$0.087--$-$0.047}
\expandafter\def\csname v@ILR/fam/Sts/clf/pct\endcsname{100}
\expandafter\def\csname v@ILR/fam/Sts/clf/q025\endcsname{0.461}
\expandafter\def\csname v@ILR/fam/Sts/clf/q975\endcsname{0.514}
\expandafter\def\csname v@ILR/fam/Sts/euclid/pct\endcsname{81}
\expandafter\def\csname v@ILR/fam/Sts/euclid/q025\endcsname{0.539}
\expandafter\def\csname v@ILR/fam/Sts/euclid/q975\endcsname{0.558}
\expandafter\def\csname v@ILR/fam/Sts/euclid/refminus\endcsname{0.006}
\expandafter\def\csname v@ILR/fam/Sts/euclid/refminus/jk\endcsname{$-$0.011--0.024}
\expandafter\def\csname v@ILR/fam/W/clf/minus\endcsname{$-$0.002}
\expandafter\def\csname v@ILR/fam/W/clf/minus/jk\endcsname{$-$0.022--0.018}
\expandafter\def\csname v@ILR/fam/W/clf/pct\endcsname{58}
\expandafter\def\csname v@ILR/fam/W/clf/q025\endcsname{0.556}
\expandafter\def\csname v@ILR/fam/W/clf/q975\endcsname{0.589}
\expandafter\def\csname v@ILR/fam/W/euclid/pct\endcsname{58}
\expandafter\def\csname v@ILR/fam/W/euclid/q025\endcsname{0.556}
\expandafter\def\csname v@ILR/fam/W/euclid/q975\endcsname{0.589}
\expandafter\def\csname v@ILR/fam/W/icc\endcsname{0.10}
\expandafter\def\csname v@ILR/feat/clf\endcsname{0.912}
\expandafter\def\csname v@ILR/feat/clf/bs\endcsname{0.899--0.924}
\expandafter\def\csname v@ILR/feat/clf/jk\endcsname{0.893--0.931}
\expandafter\def\csname v@ILR/feat/euclid\endcsname{0.883}
\expandafter\def\csname v@ILR/feat/euclid/jk\endcsname{0.862--0.904}
\expandafter\def\csname v@ILR/icc/feat\endcsname{0.81}
\expandafter\def\csname v@ILR/icc/idref\endcsname{0.94}
\expandafter\def\csname v@ILR/icc/rand\endcsname{0.81}
\expandafter\def\csname v@ILR/icc/task\endcsname{0.14}
\expandafter\def\csname v@ILR/icc/tsf\endcsname{0.29}
\expandafter\def\csname v@ILR/icc/tslr\endcsname{$-$0.01}
\expandafter\def\csname v@ILR/idref/clf\endcsname{0.850}
\expandafter\def\csname v@ILR/idref/clf/bs\endcsname{0.835--0.865}
\expandafter\def\csname v@ILR/idref/clf/jk\endcsname{0.824--0.876}
\expandafter\def\csname v@ILR/idref/euclid\endcsname{0.850}
\expandafter\def\csname v@ILR/idref/euclid/jk\endcsname{0.824--0.876}
\expandafter\def\csname v@ILR/rand/clf\endcsname{0.750}
\expandafter\def\csname v@ILR/rand/clf/bs\endcsname{0.730--0.770}
\expandafter\def\csname v@ILR/rand/clf/jk\endcsname{0.722--0.779}
\expandafter\def\csname v@ILR/rand/euclid\endcsname{0.750}
\expandafter\def\csname v@ILR/rand/euclid/jk\endcsname{0.722--0.779}
\expandafter\def\csname v@ILR/rho/max\endcsname{0.87}
\expandafter\def\csname v@ILR/rho/min\endcsname{0.78}
\expandafter\def\csname v@ILR/std/feat/dsys\endcsname{0.56}
\expandafter\def\csname v@ILR/std/feat/eer\endcsname{17.6}
\expandafter\def\csname v@ILR/std/feat/tar\endcsname{19.3}
\expandafter\def\csname v@ILR/std/gmed/dsys\endcsname{0.23}
\expandafter\def\csname v@ILR/std/gmed/eer\endcsname{34.4}
\expandafter\def\csname v@ILR/std/gmed/tar\endcsname{2.7}
\expandafter\def\csname v@ILR/std/rand/dsys\endcsname{0.29}
\expandafter\def\csname v@ILR/std/rand/eer\endcsname{31.0}
\expandafter\def\csname v@ILR/std/rand/tar\endcsname{3.0}
\expandafter\def\csname v@ILR/std/task/dsys\endcsname{0.07}
\expandafter\def\csname v@ILR/std/task/eer\endcsname{44.7}
\expandafter\def\csname v@ILR/std/task/tar\endcsname{1.3}
\expandafter\def\csname v@ILR/task/clf\endcsname{0.574}
\expandafter\def\csname v@ILR/task/clf/bs\endcsname{0.557--0.592}
\expandafter\def\csname v@ILR/task/clf/jk\endcsname{0.551--0.597}
\expandafter\def\csname v@ILR/task/euclid\endcsname{0.574}
\expandafter\def\csname v@ILR/task/euclid/jk\endcsname{0.551--0.597}
\expandafter\def\csname v@ILR/tr/G\endcsname{0.81}
\expandafter\def\csname v@ILR/tr/W\endcsname{0.11}
\expandafter\def\csname v@ILR/tr/task\endcsname{0.15}
\expandafter\def\csname v@ILR/tsf/clf\endcsname{0.998}
\expandafter\def\csname v@ILR/tsf/clf/bs\endcsname{0.996--0.999}
\expandafter\def\csname v@ILR/tsf/clf/jk\endcsname{0.996--0.999}
\expandafter\def\csname v@ILR/tsf/euclid\endcsname{0.918}
\expandafter\def\csname v@ILR/tsf/euclid/jk\endcsname{0.890--0.947}
\expandafter\def\csname v@ILR/tslr/clf\endcsname{0.555}
\expandafter\def\csname v@ILR/tslr/clf/bs\endcsname{0.543--0.568}
\expandafter\def\csname v@ILR/tslr/clf/jk\endcsname{0.536--0.574}
\expandafter\def\csname v@ILR/tslr/euclid\endcsname{0.555}
\expandafter\def\csname v@ILR/tslr/euclid/jk\endcsname{0.536--0.574}
\expandafter\def\csname v@MLR/R5/short\endcsname{direction replicated, attenuated}
\expandafter\def\csname v@MLR/R6/short\endcsname{triggered}
\expandafter\def\csname v@MLR/R7/short\endcsname{score has utility}
\expandafter\def\csname v@MLR/R8/feat\endcsname{yes}
\expandafter\def\csname v@MLR/R8/task\endcsname{no}
\expandafter\def\csname v@MLR/R8/tslr\endcsname{no}
\expandafter\def\csname v@MLR/agg/k1/feat\endcsname{0.561}
\expandafter\def\csname v@MLR/agg/k1/task\endcsname{0.504}
\expandafter\def\csname v@MLR/agg/k1/tslr\endcsname{0.502}
\expandafter\def\csname v@MLR/agg/k3/feat\endcsname{0.601}
\expandafter\def\csname v@MLR/agg/k3/task\endcsname{0.505}
\expandafter\def\csname v@MLR/agg/k3/tslr\endcsname{0.500}
\expandafter\def\csname v@MLR/agg/k5/feat\endcsname{0.619}
\expandafter\def\csname v@MLR/agg/k5/task\endcsname{0.510}
\expandafter\def\csname v@MLR/agg/k5/tslr\endcsname{0.505}
\expandafter\def\csname v@MLR/ba/S/all\endcsname{50.0}
\expandafter\def\csname v@MLR/ba/S/day2\endcsname{49.9}
\expandafter\def\csname v@MLR/ba/Sts/all\endcsname{50.0}
\expandafter\def\csname v@MLR/ba/Sts/day2\endcsname{50.1}
\expandafter\def\csname v@MLR/ba/task/all\endcsname{55.1}
\expandafter\def\csname v@MLR/ba/task/day2\endcsname{54.6}
\expandafter\def\csname v@MLR/ba/task/day2/bs\endcsname{53.5--55.8}
\expandafter\def\csname v@MLR/ba/tslr/all\endcsname{57.4}
\expandafter\def\csname v@MLR/ba/tslr/day2\endcsname{58.4}
\expandafter\def\csname v@MLR/ba/tslr/day2/bs\endcsname{57.1--59.8}
\expandafter\def\csname v@MLR/ch/feat/auc\endcsname{0.562}
\expandafter\def\csname v@MLR/ch/feat/auc/jk\endcsname{0.546--0.578}
\expandafter\def\csname v@MLR/ch/feat/four\endcsname{0.334}
\expandafter\def\csname v@MLR/ch/feat/four/jk\endcsname{0.314--0.355}
\expandafter\def\csname v@MLR/ch/feat/four/pct\endcsname{33.4}
\expandafter\def\csname v@MLR/ch/feat/four/pct/jk\endcsname{31.4--35.5}
\expandafter\def\csname v@MLR/ch/feat/two\endcsname{0.573}
\expandafter\def\csname v@MLR/ch/feat/two/jk\endcsname{0.555--0.591}
\expandafter\def\csname v@MLR/ch/task/auc\endcsname{0.505}
\expandafter\def\csname v@MLR/ch/task/auc/jk\endcsname{0.500--0.509}
\expandafter\def\csname v@MLR/ch/task/four\endcsname{0.254}
\expandafter\def\csname v@MLR/ch/task/four/jk\endcsname{0.249--0.259}
\expandafter\def\csname v@MLR/ch/task/four/pct\endcsname{25.4}
\expandafter\def\csname v@MLR/ch/task/four/pct/jk\endcsname{24.9--25.9}
\expandafter\def\csname v@MLR/ch/task/two\endcsname{0.504}
\expandafter\def\csname v@MLR/ch/task/two/jk\endcsname{0.498--0.509}
\expandafter\def\csname v@MLR/ch/tslr/auc\endcsname{0.502}
\expandafter\def\csname v@MLR/ch/tslr/auc/jk\endcsname{0.495--0.508}
\expandafter\def\csname v@MLR/ch/tslr/four\endcsname{0.252}
\expandafter\def\csname v@MLR/ch/tslr/four/jk\endcsname{0.245--0.259}
\expandafter\def\csname v@MLR/ch/tslr/four/pct\endcsname{25.2}
\expandafter\def\csname v@MLR/ch/tslr/four/pct/jk\endcsname{24.5--25.9}
\expandafter\def\csname v@MLR/ch/tslr/two\endcsname{0.502}
\expandafter\def\csname v@MLR/ch/tslr/two/jk\endcsname{0.494--0.510}
\expandafter\def\csname v@MLR/cnt/day1/max\endcsname{90}
\expandafter\def\csname v@MLR/cnt/day1/min\endcsname{79}
\expandafter\def\csname v@MLR/cnt/day2/max\endcsname{99}
\expandafter\def\csname v@MLR/cnt/day2/median\endcsname{42}
\expandafter\def\csname v@MLR/cnt/day2/min\endcsname{11}
\expandafter\def\csname v@MLR/d/feat-task/clf\endcsname{0.039}
\expandafter\def\csname v@MLR/d/feat-task/clf/jk\endcsname{0.025--0.053}
\expandafter\def\csname v@MLR/d/tsf-tslr/clf\endcsname{0.035}
\expandafter\def\csname v@MLR/d/tsf-tslr/clf/jk\endcsname{0.013--0.056}
\expandafter\def\csname v@MLR/fam/G/clf/minus\endcsname{0.027}
\expandafter\def\csname v@MLR/fam/G/clf/minus/jk\endcsname{0.019--0.036}
\expandafter\def\csname v@MLR/fam/G/clf/pct\endcsname{0}
\expandafter\def\csname v@MLR/fam/G/clf/q025\endcsname{0.514}
\expandafter\def\csname v@MLR/fam/G/clf/q975\endcsname{0.544}
\expandafter\def\csname v@MLR/fam/G/euclid/pct\endcsname{0}
\expandafter\def\csname v@MLR/fam/G/euclid/q025\endcsname{0.515}
\expandafter\def\csname v@MLR/fam/G/euclid/q975\endcsname{0.544}
\expandafter\def\csname v@MLR/fam/G/icc\endcsname{0.28}
\expandafter\def\csname v@MLR/fam/S/clf/minus\endcsname{0.000}
\expandafter\def\csname v@MLR/fam/S/clf/minus/jk\endcsname{$-$0.006--0.006}
\expandafter\def\csname v@MLR/fam/S/clf/pct\endcsname{48}
\expandafter\def\csname v@MLR/fam/S/clf/q025\endcsname{0.492}
\expandafter\def\csname v@MLR/fam/S/clf/q975\endcsname{0.515}
\expandafter\def\csname v@MLR/fam/S/euclid/pct\endcsname{35}
\expandafter\def\csname v@MLR/fam/S/euclid/q025\endcsname{0.501}
\expandafter\def\csname v@MLR/fam/S/euclid/q975\endcsname{0.516}
\expandafter\def\csname v@MLR/fam/S/icc\endcsname{0.09}
\expandafter\def\csname v@MLR/fam/Sts/clf/minus\endcsname{0.000}
\expandafter\def\csname v@MLR/fam/Sts/clf/minus/jk\endcsname{$-$0.009--0.009}
\expandafter\def\csname v@MLR/fam/Sts/clf/pct\endcsname{52}
\expandafter\def\csname v@MLR/fam/Sts/clf/q025\endcsname{0.492}
\expandafter\def\csname v@MLR/fam/Sts/clf/q975\endcsname{0.505}
\expandafter\def\csname v@MLR/fam/Sts/euclid/pct\endcsname{24}
\expandafter\def\csname v@MLR/fam/Sts/euclid/q025\endcsname{0.494}
\expandafter\def\csname v@MLR/fam/Sts/euclid/q975\endcsname{0.506}
\expandafter\def\csname v@MLR/fam/W/clf/minus\endcsname{$-$0.001}
\expandafter\def\csname v@MLR/fam/W/clf/minus/jk\endcsname{$-$0.007--0.005}
\expandafter\def\csname v@MLR/fam/W/clf/pct\endcsname{64}
\expandafter\def\csname v@MLR/fam/W/clf/q025\endcsname{0.493}
\expandafter\def\csname v@MLR/fam/W/clf/q975\endcsname{0.508}
\expandafter\def\csname v@MLR/fam/W/euclid/pct\endcsname{73}
\expandafter\def\csname v@MLR/fam/W/euclid/q025\endcsname{0.497}
\expandafter\def\csname v@MLR/fam/W/euclid/q975\endcsname{0.510}
\expandafter\def\csname v@MLR/fam/W/icc\endcsname{0.06}
\expandafter\def\csname v@MLR/feat/clf\endcsname{0.541}
\expandafter\def\csname v@MLR/feat/clf/jk\endcsname{0.527--0.554}
\expandafter\def\csname v@MLR/icc/feat\endcsname{0.30}
\expandafter\def\csname v@MLR/icc/idref\endcsname{0.62}
\expandafter\def\csname v@MLR/icc/task\endcsname{0.04}
\expandafter\def\csname v@MLR/icc/tsf\endcsname{0.24}
\expandafter\def\csname v@MLR/icc/tslr\endcsname{0.00}
\expandafter\def\csname v@MLR/idref/clf\endcsname{0.521}
\expandafter\def\csname v@MLR/n\endcsname{92}
\expandafter\def\csname v@MLR/nexcl\endcsname{3}
\expandafter\def\csname v@MLR/rho/max\endcsname{0.80}
\expandafter\def\csname v@MLR/rho/min\endcsname{0.65}
\expandafter\def\csname v@MLR/sh/a0.01/auc\endcsname{0.502}
\expandafter\def\csname v@MLR/sh/a0.01/auc/jk\endcsname{0.496--0.508}
\expandafter\def\csname v@MLR/sh/a0.01/ba/day2\endcsname{54.8}
\expandafter\def\csname v@MLR/sh/a0.01/icc\endcsname{0.05}
\expandafter\def\csname v@MLR/sh/a0.01/minus\endcsname{0.000}
\expandafter\def\csname v@MLR/sh/a0.01/minus/jk\endcsname{$-$0.003--0.002}
\expandafter\def\csname v@MLR/sh/a0.03/auc\endcsname{0.506}
\expandafter\def\csname v@MLR/sh/a0.03/auc/jk\endcsname{0.499--0.512}
\expandafter\def\csname v@MLR/sh/a0.03/ba/day2\endcsname{54.7}
\expandafter\def\csname v@MLR/sh/a0.03/icc\endcsname{0.05}
\expandafter\def\csname v@MLR/sh/a0.03/minus\endcsname{0.004}
\expandafter\def\csname v@MLR/sh/a0.03/minus/jk\endcsname{$-$0.003--0.011}
\expandafter\def\csname v@MLR/sh/a0.1/auc\endcsname{0.506}
\expandafter\def\csname v@MLR/sh/a0.1/auc/jk\endcsname{0.499--0.513}
\expandafter\def\csname v@MLR/sh/a0.1/ba/day2\endcsname{55.5}
\expandafter\def\csname v@MLR/sh/a0.1/icc\endcsname{0.06}
\expandafter\def\csname v@MLR/sh/a0.1/minus\endcsname{0.004}
\expandafter\def\csname v@MLR/sh/a0.1/minus/jk\endcsname{$-$0.004--0.013}
\expandafter\def\csname v@MLR/sh/a0.3/auc\endcsname{0.508}
\expandafter\def\csname v@MLR/sh/a0.3/auc/jk\endcsname{0.500--0.516}
\expandafter\def\csname v@MLR/sh/a0.3/ba/day2\endcsname{55.5}
\expandafter\def\csname v@MLR/sh/a0.3/icc\endcsname{0.07}
\expandafter\def\csname v@MLR/sh/a0.3/minus\endcsname{0.006}
\expandafter\def\csname v@MLR/sh/a0.3/minus/jk\endcsname{$-$0.003--0.015}
\expandafter\def\csname v@MLR/sh/a0.6/auc\endcsname{0.511}
\expandafter\def\csname v@MLR/sh/a0.6/auc/jk\endcsname{0.502--0.519}
\expandafter\def\csname v@MLR/sh/a0.6/ba/day2\endcsname{54.9}
\expandafter\def\csname v@MLR/sh/a0.6/icc\endcsname{0.09}
\expandafter\def\csname v@MLR/sh/a0.6/minus\endcsname{0.009}
\expandafter\def\csname v@MLR/sh/a0.6/minus/jk\endcsname{$-$0.001--0.018}
\expandafter\def\csname v@MLR/sh/a0.9/auc\endcsname{0.520}
\expandafter\def\csname v@MLR/sh/a0.9/auc/jk\endcsname{0.510--0.530}
\expandafter\def\csname v@MLR/sh/a0.9/ba/day2\endcsname{53.1}
\expandafter\def\csname v@MLR/sh/a0.9/icc\endcsname{0.15}
\expandafter\def\csname v@MLR/sh/a0.9/minus\endcsname{0.019}
\expandafter\def\csname v@MLR/sh/a0.9/minus/jk\endcsname{0.008--0.029}
\expandafter\def\csname v@MLR/sh/a1/auc\endcsname{0.547}
\expandafter\def\csname v@MLR/sh/a1/auc/jk\endcsname{0.531--0.563}
\expandafter\def\csname v@MLR/sh/a1/ba/day2\endcsname{50.7}
\expandafter\def\csname v@MLR/sh/a1/icc\endcsname{0.32}
\expandafter\def\csname v@MLR/sh/a1/minus\endcsname{0.045}
\expandafter\def\csname v@MLR/sh/a1/minus/jk\endcsname{0.029--0.061}
\expandafter\def\csname v@MLR/sh/ref/auc\endcsname{0.502}
\expandafter\def\csname v@MLR/sh/ref/auc/jk\endcsname{0.496--0.508}
\expandafter\def\csname v@MLR/sh/ref/ba/day2\endcsname{54.6}
\expandafter\def\csname v@MLR/sh/ref/icc\endcsname{0.04}
\expandafter\def\csname v@MLR/std/feat/dsys\endcsname{0.05}
\expandafter\def\csname v@MLR/std/feat/eer\endcsname{47.0}
\expandafter\def\csname v@MLR/std/feat/tar\endcsname{1.1}
\expandafter\def\csname v@MLR/std/gmed/dsys\endcsname{0.04}
\expandafter\def\csname v@MLR/std/gmed/eer\endcsname{47.9}
\expandafter\def\csname v@MLR/std/gmed/tar\endcsname{1.4}
\expandafter\def\csname v@MLR/std/task/dsys\endcsname{0.03}
\expandafter\def\csname v@MLR/std/task/eer\endcsname{50.0}
\expandafter\def\csname v@MLR/std/task/tar\endcsname{0.9}
\expandafter\def\csname v@MLR/std/tslr/dsys\endcsname{0.03}
\expandafter\def\csname v@MLR/std/tslr/eer\endcsname{50.0}
\expandafter\def\csname v@MLR/std/tslr/tar\endcsname{1.1}
\expandafter\def\csname v@MLR/task/clf\endcsname{0.502}
\expandafter\def\csname v@MLR/task/clf/jk\endcsname{0.496--0.508}
\expandafter\def\csname v@MLR/tr/G\endcsname{0.30}
\expandafter\def\csname v@MLR/tr/W\endcsname{0.06}
\expandafter\def\csname v@MLR/tr/task\endcsname{0.05}
\expandafter\def\csname v@MLR/trials\endcsname{23,120}
\expandafter\def\csname v@MLR/tsf/clf\endcsname{0.534}
\expandafter\def\csname v@MLR/tslr/clf\endcsname{0.500}
\expandafter\def\csname v@MLR/w/ch/feat/four\endcsname{0.659}
\expandafter\def\csname v@MLR/w/ch/feat/four/jk\endcsname{0.627--0.690}
\expandafter\def\csname v@MLR/w/ch/feat/four/pct\endcsname{65.9}
\expandafter\def\csname v@MLR/w/ch/task/four\endcsname{0.309}
\expandafter\def\csname v@MLR/w/ch/task/four/jk\endcsname{0.289--0.330}
\expandafter\def\csname v@MLR/w/ch/task/four/pct\endcsname{30.9}
\expandafter\def\csname v@MLR/w/ch/task/four/pct/jk\endcsname{28.9--33.0}
\expandafter\def\csname v@MLR/w/cross/feat/clf\endcsname{0.541}
\expandafter\def\csname v@MLR/w/cross/task/clf\endcsname{0.502}
\expandafter\def\csname v@MLR/w/cross/tsf/clf\endcsname{0.534}
\expandafter\def\csname v@MLR/w/cross/tslr/clf\endcsname{0.500}
\expandafter\def\csname v@MLR/w/diff/features_clf\endcsname{0.267}
\expandafter\def\csname v@MLR/w/diff/features_clf/jk\endcsname{0.239--0.296}
\expandafter\def\csname v@MLR/w/diff/features_minus_task_within_clf\endcsname{0.252}
\expandafter\def\csname v@MLR/w/diff/features_minus_task_within_clf/jk\endcsname{0.225--0.280}
\expandafter\def\csname v@MLR/w/diff/task_clf\endcsname{0.054}
\expandafter\def\csname v@MLR/w/diff/task_clf/jk\endcsname{0.034--0.074}
\expandafter\def\csname v@MLR/w/diff/tsLR_clf\endcsname{0.078}
\expandafter\def\csname v@MLR/w/diff/tsLR_clf/jk\endcsname{0.050--0.107}
\expandafter\def\csname v@MLR/w/diff/ts_features_clf\endcsname{0.465}
\expandafter\def\csname v@MLR/w/diff/ts_features_clf/jk\endcsname{0.446--0.484}
\expandafter\def\csname v@MLR/w/within/feat/clf\endcsname{0.808}
\expandafter\def\csname v@MLR/w/within/feat/clf/jk\endcsname{0.781--0.835}
\expandafter\def\csname v@MLR/w/within/task/clf\endcsname{0.556}
\expandafter\def\csname v@MLR/w/within/task/clf/jk\endcsname{0.536--0.575}
\expandafter\def\csname v@MLR/w/within/tsf/clf\endcsname{0.999}
\expandafter\def\csname v@MLR/w/within/tsf/clf/jk\endcsname{0.998--1.000}
\expandafter\def\csname v@MLR/w/within/tslr/clf\endcsname{0.578}
\expandafter\def\csname v@MLR/w/within/tslr/clf/jk\endcsname{0.551--0.605}
\expandafter\def\csname v@MTC/ba/task/day2\endcsname{44.7}
\expandafter\def\csname v@MTC/ba/task/day2/bs\endcsname{43.5--45.9}
\expandafter\def\csname v@MTC/ba/tslr/day2\endcsname{53.7}
\expandafter\def\csname v@MTC/d/feat-task/clf\endcsname{0.027}
\expandafter\def\csname v@MTC/d/feat-task/clf/jk\endcsname{0.009--0.044}
\expandafter\def\csname v@MTC/fam/G/clf/minus\endcsname{0.032}
\expandafter\def\csname v@MTC/fam/G/clf/minus/jk\endcsname{0.017--0.046}
\expandafter\def\csname v@MTC/fam/G/clf/pct\endcsname{0}
\expandafter\def\csname v@MTC/fam/G/clf/q025\endcsname{0.529}
\expandafter\def\csname v@MTC/fam/G/clf/q975\endcsname{0.550}
\expandafter\def\csname v@MTC/fam/G/euclid/pct\endcsname{0}
\expandafter\def\csname v@MTC/fam/G/euclid/q025\endcsname{0.534}
\expandafter\def\csname v@MTC/fam/G/euclid/q975\endcsname{0.554}
\expandafter\def\csname v@MTC/fam/G/icc\endcsname{0.28}
\expandafter\def\csname v@MTC/fam/S/clf/minus\endcsname{$-$0.005}
\expandafter\def\csname v@MTC/fam/S/clf/minus/jk\endcsname{$-$0.013--0.003}
\expandafter\def\csname v@MTC/fam/S/clf/pct\endcsname{91}
\expandafter\def\csname v@MTC/fam/S/clf/q025\endcsname{0.496}
\expandafter\def\csname v@MTC/fam/S/clf/q975\endcsname{0.510}
\expandafter\def\csname v@MTC/fam/S/euclid/pct\endcsname{77}
\expandafter\def\csname v@MTC/fam/S/euclid/q025\endcsname{0.505}
\expandafter\def\csname v@MTC/fam/S/euclid/q975\endcsname{0.520}
\expandafter\def\csname v@MTC/fam/S/icc\endcsname{0.10}
\expandafter\def\csname v@MTC/fam/Sts/clf/minus\endcsname{$-$0.003}
\expandafter\def\csname v@MTC/fam/Sts/clf/minus/jk\endcsname{$-$0.012--0.007}
\expandafter\def\csname v@MTC/fam/Sts/clf/pct\endcsname{81}
\expandafter\def\csname v@MTC/fam/Sts/clf/q025\endcsname{0.492}
\expandafter\def\csname v@MTC/fam/Sts/clf/q975\endcsname{0.507}
\expandafter\def\csname v@MTC/fam/Sts/euclid/pct\endcsname{95}
\expandafter\def\csname v@MTC/fam/Sts/euclid/q025\endcsname{0.497}
\expandafter\def\csname v@MTC/fam/Sts/euclid/q975\endcsname{0.508}
\expandafter\def\csname v@MTC/fam/W/clf/minus\endcsname{$-$0.008}
\expandafter\def\csname v@MTC/fam/W/clf/minus/jk\endcsname{$-$0.016--0.000}
\expandafter\def\csname v@MTC/fam/W/clf/pct\endcsname{98}
\expandafter\def\csname v@MTC/fam/W/clf/q025\endcsname{0.493}
\expandafter\def\csname v@MTC/fam/W/clf/q975\endcsname{0.508}
\expandafter\def\csname v@MTC/fam/W/euclid/pct\endcsname{96}
\expandafter\def\csname v@MTC/fam/W/euclid/q025\endcsname{0.501}
\expandafter\def\csname v@MTC/fam/W/euclid/q975\endcsname{0.513}
\expandafter\def\csname v@MTC/fam/W/icc\endcsname{0.06}
\expandafter\def\csname v@MTC/feat/clf\endcsname{0.535}
\expandafter\def\csname v@MTC/feat/clf/jk\endcsname{0.518--0.552}
\expandafter\def\csname v@MTC/idref/clf\endcsname{0.524}
\expandafter\def\csname v@MTC/n\endcsname{92}
\expandafter\def\csname v@MTC/task/clf\endcsname{0.508}
\expandafter\def\csname v@MTC/task/clf/jk\endcsname{0.500--0.516}
\expandafter\def\csname v@MTC/trials\endcsname{34,686}
\expandafter\def\csname v@MTC/tsf/clf\endcsname{0.536}
\expandafter\def\csname v@MTC/tslr/clf\endcsname{0.502}
\expandafter\def\csname v@OAL/R5/short\endcsname{replicated}
\expandafter\def\csname v@OAL/agg/k1/feat\endcsname{0.719}
\expandafter\def\csname v@OAL/agg/k1/task\endcsname{0.526}
\expandafter\def\csname v@OAL/agg/k1/tslr\endcsname{0.536}
\expandafter\def\csname v@OAL/agg/k3/feat\endcsname{0.837}
\expandafter\def\csname v@OAL/agg/k3/task\endcsname{0.556}
\expandafter\def\csname v@OAL/agg/k3/tslr\endcsname{0.562}
\expandafter\def\csname v@OAL/agg/k5/feat\endcsname{0.873}
\expandafter\def\csname v@OAL/agg/k5/task\endcsname{0.563}
\expandafter\def\csname v@OAL/agg/k5/tslr\endcsname{0.572}
\expandafter\def\csname v@OAL/ba/S/all\endcsname{50.0}
\expandafter\def\csname v@OAL/ba/S/day2\endcsname{50.0}
\expandafter\def\csname v@OAL/ba/Sts/all\endcsname{50.2}
\expandafter\def\csname v@OAL/ba/Sts/day2\endcsname{50.2}
\expandafter\def\csname v@OAL/ba/task/all\endcsname{58.6}
\expandafter\def\csname v@OAL/ba/task/day2\endcsname{59.6}
\expandafter\def\csname v@OAL/ba/task/day2/bs\endcsname{57.3--62.1}
\expandafter\def\csname v@OAL/ba/tslr/all\endcsname{64.4}
\expandafter\def\csname v@OAL/ba/tslr/day2\endcsname{65.3}
\expandafter\def\csname v@OAL/ba/tslr/day2/bs\endcsname{62.1--68.7}
\expandafter\def\csname v@OAL/ch/feat/auc\endcsname{0.720}
\expandafter\def\csname v@OAL/ch/feat/auc/jk\endcsname{0.683--0.757}
\expandafter\def\csname v@OAL/ch/feat/four\endcsname{0.563}
\expandafter\def\csname v@OAL/ch/feat/four/jk\endcsname{0.513--0.613}
\expandafter\def\csname v@OAL/ch/feat/four/pct\endcsname{56.3}
\expandafter\def\csname v@OAL/ch/feat/two\endcsname{0.753}
\expandafter\def\csname v@OAL/ch/feat/two/jk\endcsname{0.716--0.789}
\expandafter\def\csname v@OAL/ch/task/auc\endcsname{0.530}
\expandafter\def\csname v@OAL/ch/task/auc/jk\endcsname{0.521--0.539}
\expandafter\def\csname v@OAL/ch/task/four\endcsname{0.280}
\expandafter\def\csname v@OAL/ch/task/four/jk\endcsname{0.271--0.289}
\expandafter\def\csname v@OAL/ch/task/four/pct\endcsname{28.0}
\expandafter\def\csname v@OAL/ch/task/two\endcsname{0.532}
\expandafter\def\csname v@OAL/ch/task/two/jk\endcsname{0.523--0.541}
\expandafter\def\csname v@OAL/ch/tslr/auc\endcsname{0.538}
\expandafter\def\csname v@OAL/ch/tslr/auc/jk\endcsname{0.518--0.558}
\expandafter\def\csname v@OAL/ch/tslr/four\endcsname{0.288}
\expandafter\def\csname v@OAL/ch/tslr/four/jk\endcsname{0.266--0.310}
\expandafter\def\csname v@OAL/ch/tslr/two\endcsname{0.541}
\expandafter\def\csname v@OAL/ch/tslr/two/jk\endcsname{0.518--0.563}
\expandafter\def\csname v@OAL/d/feat-task/clf\endcsname{0.208}
\expandafter\def\csname v@OAL/d/feat-task/clf/jk\endcsname{0.162--0.255}
\expandafter\def\csname v@OAL/fam/G/clf/minus\endcsname{0.065}
\expandafter\def\csname v@OAL/fam/G/clf/minus/jk\endcsname{0.043--0.087}
\expandafter\def\csname v@OAL/fam/G/clf/pct\endcsname{0}
\expandafter\def\csname v@OAL/fam/G/clf/q025\endcsname{0.557}
\expandafter\def\csname v@OAL/fam/G/clf/q975\endcsname{0.626}
\expandafter\def\csname v@OAL/fam/G/euclid/pct\endcsname{0}
\expandafter\def\csname v@OAL/fam/G/euclid/q025\endcsname{0.557}
\expandafter\def\csname v@OAL/fam/G/euclid/q975\endcsname{0.626}
\expandafter\def\csname v@OAL/fam/G/icc\endcsname{0.43}
\expandafter\def\csname v@OAL/fam/S/clf/minus\endcsname{$-$0.015}
\expandafter\def\csname v@OAL/fam/S/clf/minus/jk\endcsname{$-$0.029--$-$0.001}
\expandafter\def\csname v@OAL/fam/S/clf/pct\endcsname{80}
\expandafter\def\csname v@OAL/fam/S/clf/q025\endcsname{0.478}
\expandafter\def\csname v@OAL/fam/S/clf/q975\endcsname{0.545}
\expandafter\def\csname v@OAL/fam/S/euclid/pct\endcsname{27}
\expandafter\def\csname v@OAL/fam/S/euclid/q025\endcsname{0.517}
\expandafter\def\csname v@OAL/fam/S/euclid/q975\endcsname{0.551}
\expandafter\def\csname v@OAL/fam/S/icc\endcsname{0.08}
\expandafter\def\csname v@OAL/fam/Sts/clf/minus\endcsname{$-$0.043}
\expandafter\def\csname v@OAL/fam/Sts/clf/minus/jk\endcsname{$-$0.064--$-$0.023}
\expandafter\def\csname v@OAL/fam/Sts/clf/pct\endcsname{100}
\expandafter\def\csname v@OAL/fam/Sts/clf/q025\endcsname{0.478}
\expandafter\def\csname v@OAL/fam/Sts/clf/q975\endcsname{0.512}
\expandafter\def\csname v@OAL/fam/Sts/euclid/pct\endcsname{100}
\expandafter\def\csname v@OAL/fam/Sts/euclid/q025\endcsname{0.499}
\expandafter\def\csname v@OAL/fam/Sts/euclid/q975\endcsname{0.526}
\expandafter\def\csname v@OAL/fam/W/clf/minus\endcsname{$-$0.022}
\expandafter\def\csname v@OAL/fam/W/clf/minus/jk\endcsname{$-$0.035--$-$0.009}
\expandafter\def\csname v@OAL/fam/W/clf/pct\endcsname{97}
\expandafter\def\csname v@OAL/fam/W/clf/q025\endcsname{0.483}
\expandafter\def\csname v@OAL/fam/W/clf/q975\endcsname{0.527}
\expandafter\def\csname v@OAL/fam/W/euclid/pct\endcsname{82}
\expandafter\def\csname v@OAL/fam/W/euclid/q025\endcsname{0.506}
\expandafter\def\csname v@OAL/fam/W/euclid/q975\endcsname{0.537}
\expandafter\def\csname v@OAL/fam/W/icc\endcsname{0.05}
\expandafter\def\csname v@OAL/feat/clf\endcsname{0.735}
\expandafter\def\csname v@OAL/idref/clf\endcsname{0.611}
\expandafter\def\csname v@OAL/n\endcsname{54}
\expandafter\def\csname v@OAL/std/feat/dsys\endcsname{0.24}
\expandafter\def\csname v@OAL/std/feat/eer\endcsname{33.5}
\expandafter\def\csname v@OAL/std/feat/tar\endcsname{2.5}
\expandafter\def\csname v@OAL/std/gmed/dsys\endcsname{0.09}
\expandafter\def\csname v@OAL/std/gmed/eer\endcsname{43.5}
\expandafter\def\csname v@OAL/std/gmed/tar\endcsname{1.6}
\expandafter\def\csname v@OAL/std/task/dsys\endcsname{0.05}
\expandafter\def\csname v@OAL/std/task/eer\endcsname{48.0}
\expandafter\def\csname v@OAL/std/task/tar\endcsname{1.0}
\expandafter\def\csname v@OAL/std/tslr/dsys\endcsname{0.06}
\expandafter\def\csname v@OAL/std/tslr/eer\endcsname{47.1}
\expandafter\def\csname v@OAL/std/tslr/tar\endcsname{1.2}
\expandafter\def\csname v@OAL/task/clf\endcsname{0.527}
\expandafter\def\csname v@OAL/trials\endcsname{10,800}
\expandafter\def\csname v@OAL/tsf/clf\endcsname{0.869}
\expandafter\def\csname v@OAL/tslr/clf\endcsname{0.539}
\expandafter\def\csname v@OLR/R5/short\endcsname{replicated}
\expandafter\def\csname v@OLR/R6/short\endcsname{not triggered}
\expandafter\def\csname v@OLR/R7/short\endcsname{score has utility}
\expandafter\def\csname v@OLR/R8/feat\endcsname{yes}
\expandafter\def\csname v@OLR/R8/task\endcsname{yes}
\expandafter\def\csname v@OLR/R8/tslr\endcsname{yes}
\expandafter\def\csname v@OLR/agg/k1/feat\endcsname{0.718}
\expandafter\def\csname v@OLR/agg/k1/task\endcsname{0.530}
\expandafter\def\csname v@OLR/agg/k1/tslr\endcsname{0.535}
\expandafter\def\csname v@OLR/agg/k3/feat\endcsname{0.834}
\expandafter\def\csname v@OLR/agg/k3/task\endcsname{0.550}
\expandafter\def\csname v@OLR/agg/k3/tslr\endcsname{0.561}
\expandafter\def\csname v@OLR/agg/k5/feat\endcsname{0.874}
\expandafter\def\csname v@OLR/agg/k5/task\endcsname{0.572}
\expandafter\def\csname v@OLR/agg/k5/tslr\endcsname{0.578}
\expandafter\def\csname v@OLR/ba/S/all\endcsname{50.0}
\expandafter\def\csname v@OLR/ba/S/day2\endcsname{50.0}
\expandafter\def\csname v@OLR/ba/Sts/all\endcsname{49.9}
\expandafter\def\csname v@OLR/ba/Sts/day2\endcsname{49.8}
\expandafter\def\csname v@OLR/ba/task/all\endcsname{59.1}
\expandafter\def\csname v@OLR/ba/task/day2\endcsname{59.5}
\expandafter\def\csname v@OLR/ba/task/day2/bs\endcsname{56.6--62.6}
\expandafter\def\csname v@OLR/ba/tslr/all\endcsname{64.6}
\expandafter\def\csname v@OLR/ba/tslr/day2\endcsname{65.2}
\expandafter\def\csname v@OLR/ba/tslr/day2/bs\endcsname{61.0--69.5}
\expandafter\def\csname v@OLR/ch/feat/auc\endcsname{0.713}
\expandafter\def\csname v@OLR/ch/feat/auc/jk\endcsname{0.672--0.755}
\expandafter\def\csname v@OLR/ch/feat/four\endcsname{0.559}
\expandafter\def\csname v@OLR/ch/feat/four/jk\endcsname{0.501--0.618}
\expandafter\def\csname v@OLR/ch/feat/four/pct\endcsname{55.9}
\expandafter\def\csname v@OLR/ch/feat/four/pct/jk\endcsname{50.1--61.8}
\expandafter\def\csname v@OLR/ch/feat/two\endcsname{0.749}
\expandafter\def\csname v@OLR/ch/feat/two/jk\endcsname{0.705--0.792}
\expandafter\def\csname v@OLR/ch/task/auc\endcsname{0.530}
\expandafter\def\csname v@OLR/ch/task/auc/jk\endcsname{0.515--0.546}
\expandafter\def\csname v@OLR/ch/task/four\endcsname{0.280}
\expandafter\def\csname v@OLR/ch/task/four/jk\endcsname{0.265--0.295}
\expandafter\def\csname v@OLR/ch/task/four/pct\endcsname{28.0}
\expandafter\def\csname v@OLR/ch/task/four/pct/jk\endcsname{26.5--29.5}
\expandafter\def\csname v@OLR/ch/task/two\endcsname{0.531}
\expandafter\def\csname v@OLR/ch/task/two/jk\endcsname{0.516--0.547}
\expandafter\def\csname v@OLR/ch/tslr/auc\endcsname{0.537}
\expandafter\def\csname v@OLR/ch/tslr/auc/jk\endcsname{0.514--0.559}
\expandafter\def\csname v@OLR/ch/tslr/four\endcsname{0.284}
\expandafter\def\csname v@OLR/ch/tslr/four/jk\endcsname{0.262--0.306}
\expandafter\def\csname v@OLR/ch/tslr/four/pct\endcsname{28.4}
\expandafter\def\csname v@OLR/ch/tslr/four/pct/jk\endcsname{26.2--30.6}
\expandafter\def\csname v@OLR/ch/tslr/two\endcsname{0.537}
\expandafter\def\csname v@OLR/ch/tslr/two/jk\endcsname{0.512--0.561}
\expandafter\def\csname v@OLR/d/feat-task/clf\endcsname{0.181}
\expandafter\def\csname v@OLR/d/feat-task/clf/jk\endcsname{0.128--0.234}
\expandafter\def\csname v@OLR/d/tsf-tslr/clf\endcsname{0.338}
\expandafter\def\csname v@OLR/d/tsf-tslr/clf/jk\endcsname{0.299--0.377}
\expandafter\def\csname v@OLR/fam/G/clf/minus\endcsname{0.060}
\expandafter\def\csname v@OLR/fam/G/clf/minus/jk\endcsname{0.040--0.080}
\expandafter\def\csname v@OLR/fam/G/clf/pct\endcsname{0}
\expandafter\def\csname v@OLR/fam/G/clf/q025\endcsname{0.553}
\expandafter\def\csname v@OLR/fam/G/clf/q975\endcsname{0.624}
\expandafter\def\csname v@OLR/fam/G/euclid/pct\endcsname{0}
\expandafter\def\csname v@OLR/fam/G/euclid/q025\endcsname{0.553}
\expandafter\def\csname v@OLR/fam/G/euclid/q975\endcsname{0.624}
\expandafter\def\csname v@OLR/fam/G/icc\endcsname{0.42}
\expandafter\def\csname v@OLR/fam/S/clf/minus\endcsname{$-$0.028}
\expandafter\def\csname v@OLR/fam/S/clf/minus/jk\endcsname{$-$0.045--$-$0.011}
\expandafter\def\csname v@OLR/fam/S/clf/pct\endcsname{92}
\expandafter\def\csname v@OLR/fam/S/clf/q025\endcsname{0.467}
\expandafter\def\csname v@OLR/fam/S/clf/q975\endcsname{0.538}
\expandafter\def\csname v@OLR/fam/S/euclid/pct\endcsname{37}
\expandafter\def\csname v@OLR/fam/S/euclid/q025\endcsname{0.514}
\expandafter\def\csname v@OLR/fam/S/euclid/q975\endcsname{0.555}
\expandafter\def\csname v@OLR/fam/S/icc\endcsname{0.06}
\expandafter\def\csname v@OLR/fam/Sts/clf/minus\endcsname{$-$0.037}
\expandafter\def\csname v@OLR/fam/Sts/clf/minus/jk\endcsname{$-$0.064--$-$0.011}
\expandafter\def\csname v@OLR/fam/Sts/clf/pct\endcsname{100}
\expandafter\def\csname v@OLR/fam/Sts/clf/q025\endcsname{0.484}
\expandafter\def\csname v@OLR/fam/Sts/clf/q975\endcsname{0.513}
\expandafter\def\csname v@OLR/fam/Sts/clf/refminus\endcsname{0.037}
\expandafter\def\csname v@OLR/fam/Sts/clf/refminus/jk\endcsname{0.011--0.064}
\expandafter\def\csname v@OLR/fam/Sts/euclid/pct\endcsname{100}
\expandafter\def\csname v@OLR/fam/Sts/euclid/q025\endcsname{0.503}
\expandafter\def\csname v@OLR/fam/Sts/euclid/q975\endcsname{0.531}
\expandafter\def\csname v@OLR/fam/Sts/euclid/refminus\endcsname{0.020}
\expandafter\def\csname v@OLR/fam/Sts/euclid/refminus/jk\endcsname{$-$0.004--0.045}
\expandafter\def\csname v@OLR/fam/W/clf/minus\endcsname{$-$0.024}
\expandafter\def\csname v@OLR/fam/W/clf/minus/jk\endcsname{$-$0.040--$-$0.007}
\expandafter\def\csname v@OLR/fam/W/clf/pct\endcsname{98}
\expandafter\def\csname v@OLR/fam/W/clf/q025\endcsname{0.483}
\expandafter\def\csname v@OLR/fam/W/clf/q975\endcsname{0.529}
\expandafter\def\csname v@OLR/fam/W/euclid/pct\endcsname{86}
\expandafter\def\csname v@OLR/fam/W/euclid/q025\endcsname{0.502}
\expandafter\def\csname v@OLR/fam/W/euclid/q975\endcsname{0.538}
\expandafter\def\csname v@OLR/fam/W/icc\endcsname{0.04}
\expandafter\def\csname v@OLR/feat/clf\endcsname{0.710}
\expandafter\def\csname v@OLR/feat/clf/jk\endcsname{0.656--0.764}
\expandafter\def\csname v@OLR/icc/feat\endcsname{0.46}
\expandafter\def\csname v@OLR/icc/idref\endcsname{0.85}
\expandafter\def\csname v@OLR/icc/task\endcsname{0.03}
\expandafter\def\csname v@OLR/icc/tsf\endcsname{0.16}
\expandafter\def\csname v@OLR/icc/tslr\endcsname{0.00}
\expandafter\def\csname v@OLR/idref/clf\endcsname{0.579}
\expandafter\def\csname v@OLR/n\endcsname{42}
\expandafter\def\csname v@OLR/rho/max\endcsname{0.80}
\expandafter\def\csname v@OLR/rho/min\endcsname{0.74}
\expandafter\def\csname v@OLR/sh/a0.01/auc\endcsname{0.528}
\expandafter\def\csname v@OLR/sh/a0.01/auc/jk\endcsname{0.512--0.545}
\expandafter\def\csname v@OLR/sh/a0.01/ba/day2\endcsname{59.2}
\expandafter\def\csname v@OLR/sh/a0.01/icc\endcsname{0.03}
\expandafter\def\csname v@OLR/sh/a0.01/minus\endcsname{0.000}
\expandafter\def\csname v@OLR/sh/a0.01/minus/jk\endcsname{$-$0.006--0.006}
\expandafter\def\csname v@OLR/sh/a0.03/auc\endcsname{0.531}
\expandafter\def\csname v@OLR/sh/a0.03/auc/jk\endcsname{0.514--0.547}
\expandafter\def\csname v@OLR/sh/a0.03/ba/day2\endcsname{58.9}
\expandafter\def\csname v@OLR/sh/a0.03/icc\endcsname{0.04}
\expandafter\def\csname v@OLR/sh/a0.03/minus\endcsname{0.002}
\expandafter\def\csname v@OLR/sh/a0.03/minus/jk\endcsname{$-$0.009--0.013}
\expandafter\def\csname v@OLR/sh/a0.1/auc\endcsname{0.534}
\expandafter\def\csname v@OLR/sh/a0.1/auc/jk\endcsname{0.518--0.551}
\expandafter\def\csname v@OLR/sh/a0.1/ba/day2\endcsname{59.6}
\expandafter\def\csname v@OLR/sh/a0.1/icc\endcsname{0.05}
\expandafter\def\csname v@OLR/sh/a0.1/minus\endcsname{0.005}
\expandafter\def\csname v@OLR/sh/a0.1/minus/jk\endcsname{$-$0.010--0.021}
\expandafter\def\csname v@OLR/sh/a0.3/auc\endcsname{0.535}
\expandafter\def\csname v@OLR/sh/a0.3/auc/jk\endcsname{0.520--0.550}
\expandafter\def\csname v@OLR/sh/a0.3/ba/day2\endcsname{59.0}
\expandafter\def\csname v@OLR/sh/a0.3/icc\endcsname{0.08}
\expandafter\def\csname v@OLR/sh/a0.3/minus\endcsname{0.006}
\expandafter\def\csname v@OLR/sh/a0.3/minus/jk\endcsname{$-$0.008--0.021}
\expandafter\def\csname v@OLR/sh/a0.6/auc\endcsname{0.540}
\expandafter\def\csname v@OLR/sh/a0.6/auc/jk\endcsname{0.522--0.557}
\expandafter\def\csname v@OLR/sh/a0.6/ba/day2\endcsname{58.2}
\expandafter\def\csname v@OLR/sh/a0.6/icc\endcsname{0.12}
\expandafter\def\csname v@OLR/sh/a0.6/minus\endcsname{0.011}
\expandafter\def\csname v@OLR/sh/a0.6/minus/jk\endcsname{$-$0.005--0.027}
\expandafter\def\csname v@OLR/sh/a0.9/auc\endcsname{0.558}
\expandafter\def\csname v@OLR/sh/a0.9/auc/jk\endcsname{0.530--0.586}
\expandafter\def\csname v@OLR/sh/a0.9/ba/day2\endcsname{55.6}
\expandafter\def\csname v@OLR/sh/a0.9/icc\endcsname{0.25}
\expandafter\def\csname v@OLR/sh/a0.9/minus\endcsname{0.029}
\expandafter\def\csname v@OLR/sh/a0.9/minus/jk\endcsname{0.005--0.053}
\expandafter\def\csname v@OLR/sh/a1/auc\endcsname{0.637}
\expandafter\def\csname v@OLR/sh/a1/auc/jk\endcsname{0.595--0.679}
\expandafter\def\csname v@OLR/sh/a1/ba/day2\endcsname{53.1}
\expandafter\def\csname v@OLR/sh/a1/icc\endcsname{0.56}
\expandafter\def\csname v@OLR/sh/a1/minus\endcsname{0.108}
\expandafter\def\csname v@OLR/sh/a1/minus/jk\endcsname{0.070--0.147}
\expandafter\def\csname v@OLR/sh/ref/auc\endcsname{0.529}
\expandafter\def\csname v@OLR/sh/ref/auc/jk\endcsname{0.512--0.545}
\expandafter\def\csname v@OLR/sh/ref/ba/day2\endcsname{59.5}
\expandafter\def\csname v@OLR/sh/ref/icc\endcsname{0.03}
\expandafter\def\csname v@OLR/std/feat/dsys\endcsname{0.22}
\expandafter\def\csname v@OLR/std/feat/eer\endcsname{35.3}
\expandafter\def\csname v@OLR/std/feat/tar\endcsname{4.1}
\expandafter\def\csname v@OLR/std/gmed/dsys\endcsname{0.09}
\expandafter\def\csname v@OLR/std/gmed/eer\endcsname{43.5}
\expandafter\def\csname v@OLR/std/gmed/tar\endcsname{1.8}
\expandafter\def\csname v@OLR/std/task/dsys\endcsname{0.05}
\expandafter\def\csname v@OLR/std/task/eer\endcsname{48.1}
\expandafter\def\csname v@OLR/std/task/tar\endcsname{1.3}
\expandafter\def\csname v@OLR/std/tslr/dsys\endcsname{0.07}
\expandafter\def\csname v@OLR/std/tslr/eer\endcsname{47.1}
\expandafter\def\csname v@OLR/std/tslr/tar\endcsname{1.1}
\expandafter\def\csname v@OLR/task/clf\endcsname{0.529}
\expandafter\def\csname v@OLR/task/clf/jk\endcsname{0.512--0.545}
\expandafter\def\csname v@OLR/tr/G\endcsname{0.47}
\expandafter\def\csname v@OLR/tr/W\endcsname{0.05}
\expandafter\def\csname v@OLR/tr/task\endcsname{0.03}
\expandafter\def\csname v@OLR/trials\endcsname{8,400}
\expandafter\def\csname v@OLR/tsf/clf\endcsname{0.872}
\expandafter\def\csname v@OLR/tslr/clf\endcsname{0.535}
\expandafter\def\csname v@OLR/w/ch/feat/four\endcsname{0.623}
\expandafter\def\csname v@OLR/w/ch/feat/four/jk\endcsname{0.566--0.681}
\expandafter\def\csname v@OLR/w/ch/feat/four/pct\endcsname{62.3}
\expandafter\def\csname v@OLR/w/ch/task/four\endcsname{0.288}
\expandafter\def\csname v@OLR/w/ch/task/four/jk\endcsname{0.270--0.306}
\expandafter\def\csname v@OLR/w/ch/task/four/pct\endcsname{28.8}
\expandafter\def\csname v@OLR/w/cross/feat/clf\endcsname{0.710}
\expandafter\def\csname v@OLR/w/cross/task/clf\endcsname{0.529}
\expandafter\def\csname v@OLR/w/cross/tsf/clf\endcsname{0.872}
\expandafter\def\csname v@OLR/w/cross/tslr/clf\endcsname{0.535}
\expandafter\def\csname v@OLR/w/diff/features_clf\endcsname{0.071}
\expandafter\def\csname v@OLR/w/diff/features_clf/jk\endcsname{0.021--0.121}
\expandafter\def\csname v@OLR/w/diff/features_minus_task_within_clf\endcsname{0.250}
\expandafter\def\csname v@OLR/w/diff/features_minus_task_within_clf/jk\endcsname{0.207--0.293}
\expandafter\def\csname v@OLR/w/diff/task_clf\endcsname{0.002}
\expandafter\def\csname v@OLR/w/diff/task_clf/jk\endcsname{$-$0.017--0.020}
\expandafter\def\csname v@OLR/w/diff/tsLR_clf\endcsname{0.027}
\expandafter\def\csname v@OLR/w/diff/tsLR_clf/jk\endcsname{0.004--0.050}
\expandafter\def\csname v@OLR/w/diff/ts_features_clf\endcsname{0.125}
\expandafter\def\csname v@OLR/w/diff/ts_features_clf/jk\endcsname{0.098--0.151}
\expandafter\def\csname v@OLR/w/within/feat/clf\endcsname{0.781}
\expandafter\def\csname v@OLR/w/within/feat/clf/jk\endcsname{0.735--0.826}
\expandafter\def\csname v@OLR/w/within/task/clf\endcsname{0.530}
\expandafter\def\csname v@OLR/w/within/task/clf/jk\endcsname{0.512--0.549}
\expandafter\def\csname v@OLR/w/within/tsf/clf\endcsname{0.997}
\expandafter\def\csname v@OLR/w/within/tsf/clf/jk\endcsname{0.992--1.000}
\expandafter\def\csname v@OLR/w/within/tslr/clf\endcsname{0.561}
\expandafter\def\csname v@OLR/w/within/tslr/clf/jk\endcsname{0.537--0.586}
\expandafter\def\csname v@dev/task/same/four/pct\endcsname{32.74}
\expandafter\def\csname v@dev/task/same/four/pct/jk\endcsname{29.72--35.76}
\expandafter\def\csname v@ros/bin/range\endcsname{1.57--1.75}
\expandafter\def\csname v@ros/feat/range\endcsname{93.60--95.20}
\expandafter\def\csname v@ros/four/range\endcsname{4.35--4.59}
\expandafter\def\csname v@sh/maxdev/le0.1\endcsname{0.011}

%% file: authors.tex
\author{Hao~Xu and Anmin~Gong%
\thanks{H. Xu and A. Gong are with the Engineering University of PAP. Corresponding author: Anmin Gong (e-mail: gonganmincapf@163.com).}%
\thanks{Preprint. This manuscript has not been peer reviewed.}}

%% file: abstract.tex
\begin{abstract}
A receiver that sees only the continuous outputs of a motor EEG decoder can still try to tell whether two scored trials came from the same person. We asked why such scores are much harder to link than the band-power features they are computed from, and whether this holds across recording days. In the EEG Motor Movement/Imagery Dataset (\val{ELR/n} participants; same-person pairs from different runs), participant-macro pairing AUC was \val{ELR/feat/clf} for band power and \val{ELR/task/clf} for a regularized Fisher score. Under an analysis protocol fixed in advance, discriminants refitted to labels shuffled within each person gave \val{ELR/fam/S/clf/q025}--\val{ELR/fam/S/clf/q975} (central 95\% of 100 refits), Gaussian directions weighted by the inverse covariance gave \val{ELR/fam/W/clf/q025}--\val{ELR/fam/W/clf/q975}, and unweighted ones \val{ELR/fam/G/clf/q025}--\val{ELR/fam/G/clf/q975} (1,000 each). Four-class scores behaved the same way. Task information thus had no detectable effect of its own, and we attribute the low linkability to the covariance weighting built into the discriminant estimator. The between-person share of variance along each direction, measured in training participants, tracked held-out AUC (per-fold Spearman $\rho$ \val{ELR/rho/min}--\val{ELR/rho/max}). In a post hoc analysis, removing the weighting raised AUC from \val{ELR/sh/a0.01/auc} to \val{ELR/sh/a1/auc} and, once most of it was gone, lowered balanced accuracy from \val{ELR/sh/a0.01/ba/all}\% to \val{ELR/sh/a1/ba/all}\%. A tangent-space decoder with higher four-class accuracy (\val{CEX/ba/tslr}\% versus \val{CEX/ba/task}\%) also released outputs far less linkable than its inputs (AUC \val{CEX/tslr/clf} versus \val{CEX/tsf/clf}). Across two recording days, the AUC difference between band power and the score replicated in \val{OLR/n} OpenBMI participants (\val{OLR/d/feat-task/clf}; \val{OLR/d/feat-task/clf/jk}) and was attenuated in \val{MLR/n} M3CV participants (\val{MLR/d/feat-task/clf}; \val{MLR/d/feat-task/clf/jk}). In M3CV, band power linked days weakly (AUC \val{MLR/feat/clf}) but trials within a session strongly (\val{MLR/w/within/feat/clf}; post hoc). The scalar score kept a small four-candidate selection advantage across days in OpenBMI (\val{OLR/ch/task/four/pct}\%; chance 25\%) but not in M3CV (\val{MLR/ch/task/four/pct}\%).
\end{abstract}

%% file: intro.tex
\section{Introduction}
Consider two collections of motor-decoder outputs from which account identifiers have been removed. A receiver holds a record from the first collection and wants to find a record of the same user in the second. It does not need to name the user: a correct link already joins observations that were meant to stay apart. For an interface designer, the question is how well the receiver can make this link from the field that the decoder actually releases. High identity-classification accuracy on upstream EEG features answers only part of that question.

In an earlier analysis we compared three fields on the same matched record pairs from the EEG Motor Movement/Imagery Dataset (EEGMMIDB)~\cite{dataset}: 128 band-power features, the continuous output of a motor-task discriminant, and a Gaussian random projection with the same number of columns. Band power separated same-person from different-person pairs well, the task score much less so, and the random projection fell in between. We concluded that \emph{which} values a decoder releases matters as well as \emph{how many}. That analysis did not explain why the task score was so hard to link. It also left open whether the result holds for stronger decoders, whether it survives a change of recording day, and what standard biometric summaries would add. We take up these questions here under an analysis protocol frozen before computation.

Two explanations fit the low linkability of the task score. The score may be hard to link because it is tuned to the task, or because of how a linear discriminant is built. A Fisher or shrinkage-LDA direction multiplies a class-mean contrast by the inverse of a covariance matrix. If between-person differences dominate the high-variance directions of the features, this weighting suppresses them whatever the labels are. We separate the two explanations with three families of directions: discriminants refitted to labels shuffled within each person, Gaussian directions passed through the same inverse covariance, and unweighted Gaussian directions. We also ask whether the between-person share of variance along a direction, measured in training participants, predicts how well held-out people can be linked along it.

The original task score was also a weak decoder, and low linkage from a weak decoder says little about the decoders people deploy. We therefore add a tangent-space logistic decoder~\cite{barachant2012,barachant2013} and a common-spatial-pattern decoder~\cite{ramoser2000,blankertz2008}, fitted from the raw recordings, and compare their outputs with their own inputs.

EEGMMIDB has no second session, and we treat the runs of each volunteer as one recording session. To see whether the ordering survives a change of day, we repeat the comparison in two independent two-day cohorts, M3CV~\cite{huang2022} and OpenBMI~\cite{lee2019}, pairing a first-day trial with a second-day trial. A post hoc within-session control in the same people shows how much of the linkage depends on staying within one session.

An AUC does not say how a link would be used, so we also report equal-error rates, true-accept rates at a fixed false-accept rate, the global linkability measure $D_{\leftrightarrow}^{\mathrm{sys}}$~\cite{gomezbarrero2018}, multi-trial aggregation and an open-pool search with calibrated thresholds.

In EEGMMIDB, shuffled-label discriminants and inverse-covariance-weighted random directions were as hard to link as the task score, and unweighted random directions were not. We therefore attribute the low linkability to the weighting step of the estimator; the task labels had no detectable effect of their own. Along each direction, the share of variance lying between training participants predicted how well held-out people could be linked (a correlational result). When we removed the weighting step by step in a post hoc analysis, linkability rose and accuracy eventually fell, so along this path the more accurate scores were also the less linkable ones. A tangent-space decoder with higher utility also released outputs far less linkable than its inputs. Across days, the gap between band power and the task score replicated in OpenBMI and was attenuated in M3CV, where band power linked days only weakly although it linked trials within a session strongly. The residual linkage of scalar scores was small, but in OpenBMI it still raised four-candidate selection above chance.

Analysis definitions, cohorts, seeds and eight interpretation rules (R1--R8, Table~\ref{tab:rules}) were fixed in a protocol before any new endpoint was computed. For EEGMMIDB the protocol was written after the earlier results were known, including a known-roster observation that bears on R1 (Supplementary Section~S1), so for that cohort it is a locked analysis plan written with those results in view. Later changes, with their reasons and whether affected results had been seen, are listed in Supplementary Table~\ref{tab:dev-log}. Analyses added after the main results are marked post hoc and do not change any rule verdict.

%% file: related.tex
\section{Related Work}
\subsection{Identity in EEG across tasks, sessions and models}
EEG verification can work when recording conditions or tasks change. Mota et al.\ evaluated a deep descriptor for cross-task EEG recognition, including subjects outside descriptor training~\cite{mota}, and Buzzelli et al.\ recognized identity and imagined actions in one framework~\cite{buzzelli}. Changes of session are harder. H\"oller et al.\ report equal-error rates near zero under within-session cross-validation and above 30\% across sessions for the same features~\cite{holler2026}. In a five-year, multi-device cohort of 345 people, Fallahi et al.\ found that verification error grew with the time since enrollment~\cite{fallahi2026}. On M3CV, Chen et al.\ found that identity models trained on the first session reached a zero-shot verification AUC of only about 0.53--0.56 on the second~\cite{chen2026a}; on an in-house two-day dataset, the same group recovered cross-session identification after calibrating with a small amount of target-session data~\cite{chen2026b}. Ugail et al.\ attribute 70.2\% of the variance of spectral EEG features to subject identity in a 199-day cohort~\cite{ugail2026}, and Lin et al.\ report in a preprint that subject variance dominates the frozen representations of EEG foundation models~\cite{lin2026}. These studies concern identity in features or learned representations, whereas we study the released output of a motor decoder.

\subsection{Identity leakage from decoder outputs}
The closest study, by Padhya, measures closed-set user identification from EEG-BCI command streams~\cite{padhya2026}. On the two-day BCI Competition IV-2a data, cross-day identification accuracy was 77.24\% for 64-dimensional EEGNet features, 38.87\% for four-dimensional softmax posteriors (prior 11.11\%) and 18.16\% for two-bit commands, and the study attributes much of the command-stream fingerprint to subject-specific decoding errors. Cross-day identity leakage from decoder outputs is therefore already documented. Farooq reports that a 16-dimensional penultimate embedding of an EEGNet motor-imagery decoder trained on EEGMMIDB reached 43.1\% rank-1 re-identification accuracy among 58 candidates (chance 1.7\%)~\cite{farooq2026}. Ferlic and Ferlic study a quantized decision token built from a Fisher-discriminant and principal-component projection~\cite{ferlic2026}. On EEGMMIDB across runs, token re-identification was 0.578 (chance 0.009), and a front end that projects out an identity subspace, estimated after removing class means, lowered it to 0.486. All three studies are preprints that have not been peer reviewed.

Our setting differs from these studies. The receiver links pairs of unlabeled records instead of identifying enrolled users. The released field is the decoder's own continuous pre-decision score, whereas Padhya's main object is hard commands, with softmax posteriors as a comparison, Farooq reads an internal embedding, and Ferlic and Ferlic a quantized decision token. Above all, we test \emph{why} a discriminant score is hard to link, with shuffled-label refits and inverse-covariance-weighted random directions as controls. The mechanism we isolate belongs to the readout weighting and is present before any protection is added.

\subsection{Protecting identity in BCI data}
Several methods remove identity from BCI training data or representations while keeping the task: sample- and user-level perturbations that make identity unlearnable~\cite{meng2023,chen2025}, adversarially invariant representations~\cite{ozdenizci2020,gomasta2026} and dedicated identity-removal networks~\cite{wang2025}. In a preprint, Muhaimin and Nagarajan equalize subject-conditional Riemannian means and dispersions of the input covariances, which lowered the worst-case cross-session re-identification rate to 15.6\% on BCI Competition IV-2a and 9.9\% on OpenBMI~\cite{muhaimin2026}. Xia et al.\ review privacy risks across the BCI pipeline~\cite{xia}. These methods change the data or the model; we measure ordinary decoders without any protection.

\subsection{Unlinkability and random projections}
Protected biometric templates have a formal framework for evaluating unlinkability, including the global measure $D_{\leftrightarrow}^{\mathrm{sys}}$~\cite{gomezbarrero2018}. Cancelable biometrics and BioHashing use random transformations and projections so that templates stay matchable but revocable~\cite{ratha2001,teoh2004}. Our Gaussian directions have a different role. They are width-matched controls that show how much same-person structure an arbitrary linear readout of the same features retains. We report $D_{\leftrightarrow}^{\mathrm{sys}}$ so that our results can be compared with that literature.

%% file: methods.tex
\section{Receiver and Decisions}
Let $x$ denote the feature vector of one trial and $z=g(x)$ the output of a fixed decoder. The receiver sees one interface at a time: the features, the decoder output, or one of the control projections defined below. Fields are never concatenated. In the primary analysis the receiver may learn a generic comparison rule from a separate group of people whose study identifiers are known. At test time the rule receives two representations and returns a similarity. It receives no identifier, cue, run, day, trial time or participant-specific calibration. The evaluator uses identifiers to define truth, and cue, run and day labels to construct comparable pairs.

We measure three decisions. \emph{Same-person ranking} asks whether a same-person pair scores higher than a different-person pair; the area under the ROC curve (AUC) summarizes it without fixing a threshold~\cite{hanley}. \emph{Candidate selection} gives the receiver one anchor and several unlabeled candidates, exactly one from the same person, and asks how often the true candidate is chosen. \emph{Open-pool search} also lets the receiver decline when no candidate exceeds a calibrated threshold. A fourth reference decision, \emph{known-roster identification}, assigns a trial to one of the identities seen in training. For a fixed decoder $g$, a receiver holding $x$ can always compute $g(x)$, so the question is how much a given comparison rule loses when it sees only $z$. We measure that loss rather than a number of identity bits carried by the score.

\section{Materials and Methods}
\subsection{Cohorts}
Table~\ref{tab:cohorts} summarizes the three public cohorts. \emph{EEGMMIDB} version 1.0.0~\cite{dataset,bci2000,physionet} contains 109 volunteers recorded with BCI2000, each completing 14 runs of executed and imagined movements. The release describes no separate sessions or visit dates, so we treat all runs of a volunteer as one recording session. We analyzed four task views: executed left versus right fist (E-LR; runs 3, 7, 11; 4,927 trials), imagined left versus right fist (I-LR; runs 4, 8, 12; 4,918 trials), and four executed or imagined actions that add both fists versus both feet (4C-EX, runs 3, 5, 7, 9, 11, 13; 9,836 trials; 4C-IM, runs 4, 6, 8, 10, 12, 14; 9,838 trials). The binary tasks are subsets of the four-class tasks.

\emph{M3CV}~\cite{huang2022} contains 95 people who completed two sessions on different days, 6 to 139 days apart according to the release notes. We used the BIDS release NEMAR nm000166 v1.0.0~\cite{m3cvnemar}, reconstructed by its curators from the pre-epoched competition files; the original continuous recordings are not public. The publisher had already band-pass filtered (0.01--200 Hz), notch filtered (49--51 Hz), re-referenced to linked mastoids, removed ocular components by ICA and downsampled the data to 250 Hz. We used the executed-movement epochs: gripping with the left or right hand (D2-LR) and, for a descriptive three-class task, lifting the ankle (D2-3C). Each epoch is 4~s long and begins at the cue.

\emph{OpenBMI}~\cite{lee2019} contains 54 people who performed left- versus right-hand motor imagery in two sessions on different days, recorded at 1000~Hz from 62 EEG channels. We used the NEMAR derivative nm000338 v1.0.5~\cite{openbminemar} and, from each session, the offline training run without feedback: 50 trials per class per session. Twelve participants had been used earlier in this project to develop task decoders, but no identity or linkage measure had been computed on them. We excluded them from the primary cross-day cohort (D3-LR, 42 people) and used them only in a 54-person sensitivity analysis (D3-LR-54).

For both two-day cohorts the protocol required at least 10 trials per class on each day. All 42 (and 54) OpenBMI participants qualified. In M3CV, \val{MLR/nexcl} participants had fewer than 10 second-day trials in at least one class (two of them in both classes) and were excluded, leaving \val{MLR/n}. Their per-class trial counts ranged from \val{MLR/cnt/day1/min} to \val{MLR/cnt/day1/max} on day~1 and from \val{MLR/cnt/day2/min} to \val{MLR/cnt/day2/max} on day~2 (median \val{MLR/cnt/day2/median}).

\begin{table*}[t]\centering\footnotesize
\caption{Cohorts, task views and pairing designs. Trial counts are after task selection and inclusion. ``Within-session'' pairing for the two-day cohorts is a post hoc control.}\label{tab:cohorts}
\begin{tabular}{@{}p{2.3cm}rp{4.1cm}p{1.7cm}rp{2.6cm}p{3.1cm}@{}}\toprule
Cohort (release) & People & Task view & Trials & Ch. & Same-person pair & Different-person alternative\\\midrule
EEGMMIDB 1.0.0 & 109 & E-LR, I-LR (runs 3/7/11, 4/8/12) & 4,927; 4,918 & 64 & different runs, one session (assumed) & same first trial; run and cue of $b$\\
 & 109 & 4C-EX, 4C-IM (runs 3--13 odd, 4--14 even) & 9,836; 9,838 & 64 & different runs, one session (assumed) & same first trial; run and cue of $b$\\
M3CV (nm000166 1.0.0) & \val{MLR/n} & D2-LR (left/right hand grip) & \val{MLR/trials} & 64 & $a$ day 1, $b$ day 2 & same $a$; day-2 trial, cue of $b$\\
 & \val{MTC/n} & D2-3C (adds ankle lift) & \val{MTC/trials} & 64 & $a$ day 1, $b$ day 2 & same $a$; day-2 trial, cue of $b$\\
OpenBMI (nm000338 1.0.5) & \val{OLR/n} & D3-LR (left/right hand imagery) & \val{OLR/trials} & 62 & $a$ day 1, $b$ day 2 & same $a$; day-2 trial, cue of $b$\\
 & \val{OAL/n} & D3-LR-54 (sensitivity, adds 12) & \val{OAL/trials} & 62 & $a$ day 1, $b$ day 2 & same $a$; day-2 trial, cue of $b$\\
\bottomrule\end{tabular}\end{table*}

\subsection{Representations}
\emph{Band power.} For EEGMMIDB we reused the 128 features of the earlier analysis: a 1--40~Hz FIR filter at the native rate, the interval $[1,3)$~s after each cue, polyphase resampling of the 36 runs recorded at 128~Hz to 160~Hz, Welch spectra~\cite{welch} with 256-sample segments, and $\log_{10}$ of the mean power in 8--13 and 13--30~Hz per channel (plus $10^{-12}$). For M3CV we took samples $[250,750)$ of each 250-Hz epoch (1--3~s after the cue) from the 64 EEG channels without further filtering, because the released epochs are already filtered and are not contiguous in time. For OpenBMI we filtered the continuous 62-channel recording at 1--40~Hz (FIR), cut $[1,3)$~s after each cue and resampled to 250~Hz. Both two-day cohorts then used Welch spectra with 400-sample Hann segments and 200-sample overlap and the same two bands, giving 128 (M3CV) or 124 (OpenBMI) features.

\emph{Spatial covariance.} For the tangent-space and CSP decoders we band-pass filtered at 8--30~Hz (fourth-order zero-phase Butterworth), on continuous runs for EEGMMIDB and OpenBMI and per epoch for M3CV, took the same window, and estimated covariance matrices with the oracle approximating shrinkage estimator~\cite{chen2010}. EEGMMIDB covariances were computed from the 1,308 raw EDF files, each checked against the published checksums, and aligned to the band-power rows.

\subsection{Interfaces}
Within each fold, every quantity below was fitted on training participants only, after standardizing band power with the training mean and standard deviation. Let $C$ be the training covariance of the standardized features and $p$ their number.
\begin{itemize}
\item \emph{Band power}: all $p$ standardized features.
\item \emph{Task score}: for binary tasks, $x^\top w$ with $w=(C+\lambda I)^{-1}(\mu_1-\mu_0)$, $\lambda=10^{-3}\tr(C)/p$, and $\mu_j$ the training class means (a regularized Fisher discriminant). For multi-class tasks, the $k$ decision values of shrinkage LDA (least-squares solver, Ledoit--Wolf shrinkage~\cite{ledoit2004,blankertz2011}).
\item \emph{G family} (unweighted random directions): 1,000 directions $r\sim N(0,I)$, each with the same number of columns as the task score.
\item \emph{W family} (inverse-covariance-weighted random directions): 1,000 directions $A^{-1}r$, where $A$ is the matrix that weights the task discriminant: the regularized total covariance for binary tasks, and the pooled within-class covariance estimated by the LDA for multi-class tasks.
\item \emph{S family} (shuffled-label discriminants): the task discriminant refitted 100 times after permuting task labels within each training participant, which preserves class counts per person and removes the label--signal association.
\item \emph{Identity-supervised reference}: the first $k$ discriminant directions of an LDA trained to separate training participants. It shows how linkable a direction chosen for identity can be, although it is not an upper bound.
\item \emph{Realized random projection} (EEGMMIDB only): the single Gaussian draw of the earlier analysis, kept for continuity.
\item \emph{Tangent-space decoder} (tsLR): covariances mapped to the tangent space at their training Riemannian mean~\cite{barachant2012,barachant2013}, standardized, and classified by logistic regression ($C=1$); the interface is its decision function ($k$ columns for multinomial tasks). Its input, the standardized tangent vector, is reported as \emph{tangent features}.
\item \emph{CSP decoder} (cspLDA; EEGMMIDB binary tasks): six common spatial patterns with Ledoit--Wolf regularization and log-variance features~\cite{ramoser2000,blankertz2008}, standardized and classified by shrinkage LDA. Its input is reported as \emph{CSP features}.
\item \emph{Shuffled-label decoders} (S$_{\mathrm{ts}}$, S$_{\mathrm{csp}}$): 20 refits of each practical decoder to within-person shuffled labels.
\end{itemize}
Random families used independent generators derived from one seed by dataset, task, fold and family, so they did not alter the pairing draws of the earlier analysis.

\subsection{Pairing}
\emph{Cross-run (EEGMMIDB).} A five-fold split of participants (shuffled, seed 0) held out each person once. For each person we sampled unordered pairs of distinct trials from different runs without replacement and ordered them by recording order, giving $(a,b)$. Each positive pair received a negative pair $(a,c)$ sharing the first trial, where $c$ came from another participant in the same split and matched the run and cue of $b$: we drew the participant uniformly among those with such trials, then the trial uniformly. Training participants contributed 120 positives each and test participants 300. The fold-specific generator and its draw order were those of the earlier analysis. For E-LR and 4C-EX, which the earlier analysis paired in this way, the random projections and all training and test triplets reproduced its fingerprints exactly; I-LR and 4C-IM used the same generator and draw order but have no earlier reference.

\emph{Cross-day (M3CV, OpenBMI).} The same five-fold scheme was applied to the ascending list of included participants. In a positive pair, $a$ was a first-day trial and $b$ a second-day trial of the same person, of any cue; the negative partner $c$ was a second-day trial of another participant in the split with the cue of $b$. Decoders and standardization were fitted on both days of the training participants.

\emph{Within-session control (post hoc).} After the M3CV results were seen, we added a control that keeps the people, folds, standardization and decoder fits fixed and replaces the second-day trial with a first-day trial from the other half of the session. The learned comparator was refitted on within-session training pairs (120 per training participant; seeds 64000 for M3CV and 65000 for OpenBMI, plus the fold index). Within each person and class, the first half of the stored first-day trials supplied $a$ and the second half supplied $b$ and the negative partners. In OpenBMI the stored order is the acquisition order. In M3CV the release notes state that epoch order may not reflect the original temporal sequence, so there the control compares different trials of one session that need not be separated in time.

\subsection{Comparators and endpoint}\label{sec:comparators}
The learned comparator used the coordinate-wise absolute difference $|v_a-v_b|$, standardized on training pairs, as input to logistic regression ($C=0.3$) fitted to the training positives and negatives. A second, untrained comparator used $-\|v_a-v_b\|_2$. For a one-dimensional interface the learned comparator orders pairs exactly as the distance does, or in reverse when its fitted coefficient is positive. We used this identity for all one-dimensional members of the G, W and S families and fitted multi-column members and the practical-decoder refits explicitly. Against explicit fits for the task score and references the identity held to within $10^{-9}$. For each held-out participant $u$, AUC was computed over all positive and negative scores with $u$ at the first endpoint, and the macro AUC weights participants equally. Contrasts between interfaces were paired within participant. For a family, the $m$-th member's macro AUC combines the $m$-th member of each fold, and the task score's empirical percentile in a family of $M$ members is $(\#\{m:\mathrm{AUC}_m\le\mathrm{AUC}_{\mathrm{task}}\}+1)/(M+1)$.

\subsection{Mechanism quantities}
For every one-dimensional output we computed the one-way random-effects ICC(1)~\cite{shrout1979} over training participants' trials, with the usual $n_0$ correction for unequal group sizes. For multi-column outputs we averaged ICC over columns. Within each fold we computed Spearman's $\rho$ between training ICC and held-out macro AUC over all members of the G, W and S families together with the task score and the identity reference.

Two descriptive analyses were added after the main results were seen. \emph{Trace ratios}: on training participants we estimated the covariance of person means $B$ and the pooled within-person covariance $W_p$, with $T=B+W_p$. For a direction $w$ the between-person share is $w^\top Bw/w^\top Tw$. Its expectation ratio is $\tr(B)/\tr(T)$ for Gaussian directions and $\tr(A^{-1}BA^{-1})/\tr(A^{-1}TA^{-1})$ for inverse-weighted ones. \emph{Shrinkage path}: keeping the class-mean contrast $d=\mu_1-\mu_0$ fixed, we varied only the weighting matrix, $w(\alpha)=[(1-\alpha)C+\alpha\,\tr(C)p^{-1}I]^{-1}d$ for $\alpha\in\{0.01,0.03,0.1,0.3,0.6,0.9,1\}$. At $\alpha=1$ the direction is the unweighted class-mean difference. For the four-class task we varied the LDA shrinkage parameter over the same grid. Pairing was identical to the main analysis, and each run reproduced the main-analysis task-score AUC and accuracy before writing its output.

\subsection{Task utility}
Utility was measured on the same fits as linkage (``same-fit'' balanced accuracy, BA). The binary Fisher score was thresholded at the midpoint of the two training class means; LDA, tsLR and cspLDA used their own predictions. BA is the mean of class recalls within each test participant, averaged over participants. EEGMMIDB used all test trials. The two-day cohorts used second-day trials (primary) and all trials (secondary).

\subsection{Operating points, aggregation, open pool and choice}
Operating points were computed for band power, the task score, the realized random projection (EEGMMIDB) or the median G member, and tsLR in the two-day cohorts. We pooled the test scores of the learned comparator within each fold and computed the equal-error rate (EER), the true-accept rate at a false-accept rate of 1\% (TAR) and $D_{\leftrightarrow}^{\mathrm{sys}}$ with 100 equal-width bins~\cite{gomezbarrero2018}, weighting folds by their number of test participants. A multi-trial receiver compared means of $k\in\{1,3,5\}$ trials drawn from one run and cue (EEGMMIDB) or one day and cue (two-day cohorts), with the negative partner averaged over $k$ trials of another person in the cell of $b$, scored by distance. The two records of a positive pair came from different runs (EEGMMIDB) or days; the anchor cell was drawn at random, so day roles were not fixed, and each test participant contributed 300 draws. The $k=1$ values therefore differ in design from the main cross-day AUC.

The open pool (EEGMMIDB E-LR and 4C-EX) split each fold's training participants into a fitting group (two thirds) and a calibration group, refitted scaling, decoder and comparator on the fitting group, and set thresholds at false-accept rates of 1\% and 5\% on calibration triplets. For each test positive pair we formed a query with the true candidate and three distractors from different people, and a query with four distractors only. The detection-and-identification rate (DIR) is the fraction of queries with a true candidate in which that candidate is top-ranked and above threshold; the false-positive identification rate (FPIR) is the fraction of candidate-free queries whose best score exceeds threshold. The random control in the open pool is a new Gaussian draw per fold applied to features standardized on the fitting group, not the realized projection of the main analysis. We also report the top-1 rate of the four-candidate query without a threshold and a scenario precision $\pi\mathrm{DIR}/(\pi\mathrm{DIR}+(1-\pi)\mathrm{FPIR})$ for assumed true-candidate prevalences $\pi=0.01$ and $0.1$.

For the two-day cohorts the cross-day choice task used every first-day trial of a test person as anchor and every second-day trial as the true candidate, with distractors drawn from second-day trials of other participants in the fold with the cue of the true candidate. Two- and four-candidate success probabilities (three distinct distractor people, ties shared) were computed exactly by integrating over all eligible distractor trials (Supplementary Section~\ref{supp:choice}), using the distance comparator.

\subsection{Uncertainty}
Participant-bootstrap intervals used 10,000 resamples of participant AUCs or paired differences, with one set of weights per task shared across interfaces. A second, two-ended delete-person jackknife removed each held-out person both as anchor and as distractor, including the positive pair of any triplet that lost its distractor. Fold variances were combined with weights $(n_h/n)^2$ and a Satterthwaite $t$ critical value. Both hold fitted models and fold assignments fixed and ignore refitting on overlapping training folds, so they are approximate conditional 95\% intervals. Balanced-accuracy intervals are participant-bootstrap intervals; unless noted, AUC, difference and choice intervals in the text are from the jackknife. Jackknife intervals for AUCs and probabilities are truncated to $[0,1]$. No correction for multiple comparisons was applied: R1 and R5 are the primary endpoints and all other endpoints are secondary or descriptive.

\subsection{Pre-specified interpretation rules}
Table~\ref{tab:rules} lists the eight rules that the protocol allowed to determine the wording of conclusions, with their verdicts. All other results are reported descriptively.

\input{rules_table}

\subsection{Development subset and enrolled roster}
Two parts of the earlier analysis serve as references and were not recomputed. A 56-person development subset of EEGMMIDB (two 28-person folds) measured exact two- and four-candidate choice between an executed-movement anchor from run 3 and candidates from run 7 (execution) or run 8 (imagery), using the scalar Fisher score or band power with distances. A known-roster analysis split \emph{trials} into five stratified folds so that all 109 identities appeared in training and testing, and predicted identity from band power or from the task score with shrinkage LDA. Both use splits that differ from those of the participant-held-out analyses above.

%% file: rules_table.tex
\begin{table*}[t]\centering\footnotesize
\caption{Interpretation rules fixed in the protocol before computation, and their verdicts. AUCs use the learned comparator; intervals are two-ended delete-person jackknife intervals unless marked (bs: participant bootstrap). R1 and R5 are the primary endpoints. The protocol did not name the interface for R8, so R8 is applied to each of the three interfaces (Supplementary Table~\ref{tab:dev-log}).}\label{tab:rules}
\renewcommand{\arraystretch}{1.12}
\begin{tabular}{@{}p{0.6cm}p{3.6cm}p{5.0cm}p{7.3cm}@{}}\toprule
Rule & Question & Criterion and prescribed wording & Verdict\\\midrule
R1 & Does task information lower linkability beyond the estimator's structure? (EEGMMIDB E-LR, 4C-EX) & Task-score AUC below, inside or above the 2.5--97.5\% range of the S family. Inside: ``no added effect of task information; the low linkability is attributed to the covariance-weighted structure of the discriminant estimator'', and the paper renames task-directed scores accordingly. & E-LR: \val{ELR/R1/short} (\val{ELR/task/clf} in \val{ELR/fam/S/clf/q025}--\val{ELR/fam/S/clf/q975}). 4C-EX: \val{CEX/R1/short} (\val{CEX/task/clf} in \val{CEX/fam/S/clf/q025}--\val{CEX/fam/S/clf/q975}).\\
R2 & Does inverse-covariance weighting alone lower linkability? & 97.5th percentile of W below the 2.5th percentile of G. & E-LR: \val{ELR/R2/short} (\val{ELR/fam/W/clf/q975} $<$ \val{ELR/fam/G/clf/q025}). 4C-EX: \val{CEX/R2/short} (\val{CEX/fam/W/clf/q975} $<$ \val{CEX/fam/G/clf/q025}).\\
R3 & Does the between-person variance share predict linkability? & Spearman $\rho\ge0.5$ in all five folds: supported (correlational); median 0.2--0.5: weak. & E-LR: \val{ELR/R3/short} ($\rho$ \val{ELR/rho/min}--\val{ELR/rho/max}). 4C-EX: \val{CEX/R3/short} (\val{CEX/rho/min}--\val{CEX/rho/max}).\\
R4 & Is a higher-utility decoder's output still much harder to link than its input? & tsLR BA lower bound (bs) above the task-score BA, and tangent-features $-$ tsLR AUC lower bound $>0.05$. Interval containing 0: ``as linkable as its input''. & 4C-EX: \val{CEX/R4/short} (BA \val{CEX/ba/tslr/bs}\% vs \val{CEX/ba/task}\%; difference \val{CEX/d/tsf-tslr/clf/jk}). E-LR: \val{ELR/R4/short} (BA \val{ELR/ba/tslr/bs}\% vs \val{ELR/ba/task}\%; difference \val{ELR/d/tsf-tslr/clf/jk}). I-LR: \val{ILR/R4/short} (BA \val{ILR/ba/tslr/bs}\% vs \val{ILR/ba/task}\%; descriptive). 4C-IM: \val{CIM/R4/short} (BA \val{CIM/ba/tslr/bs}\% vs \val{CIM/ba/task}\%; descriptive).\\
R5 & Does the feature--score difference replicate across days? (primary) & Band power $-$ task score: lower bound $>0.05$ replicated; lower bound $>0$ with point $<0.172$ direction replicated, attenuated; interval containing 0 not replicated. & OpenBMI: \val{OLR/R5/short} (\val{OLR/d/feat-task/clf}; \val{OLR/d/feat-task/clf/jk}). M3CV: \val{MLR/R5/short} (\val{MLR/d/feat-task/clf}; \val{MLR/d/feat-task/clf/jk}). OpenBMI-54: \val{OAL/R5/short} (\val{OAL/d/feat-task/clf}; \val{OAL/d/feat-task/clf/jk}).\\
R6 & Are band-power cues across days of practical strength? & Band-power AUC lower bound $\le0.55$: ``cross-day same-person cues below practical strength; the EEGMMIDB cross-run result is mainly a within-session phenomenon''; narrow the paper. & M3CV: \val{MLR/R6/short} (\val{MLR/feat/clf}; \val{MLR/feat/clf/jk}). OpenBMI: \val{OLR/R6/short} (\val{OLR/feat/clf}; \val{OLR/feat/clf/jk}).\\
R7 & Does the task score have demonstrable utility? & Second-day BA interval (bs) excluding 50\%; otherwise tsLR carries usable-decoder claims. & M3CV: \val{MLR/R7/short} (\val{MLR/ba/task/day2/bs}\%). OpenBMI: \val{OLR/R7/short} (\val{OLR/ba/task/day2/bs}\%).\\
R8 & Does a selection advantage persist across days? & Four-candidate success lower bound $>0.25$. & OpenBMI: band power \val{OLR/R8/feat} (\val{OLR/ch/feat/four/jk}), task score \val{OLR/R8/task} (\val{OLR/ch/task/four/jk}), tsLR \val{OLR/R8/tslr} (\val{OLR/ch/tslr/four/jk}). M3CV: band power \val{MLR/R8/feat} (\val{MLR/ch/feat/four/jk}), task score \val{MLR/R8/task} (\val{MLR/ch/task/four/jk}), tsLR \val{MLR/R8/tslr} (\val{MLR/ch/tslr/four/jk}).\\
\bottomrule\end{tabular}\end{table*}

%% file: results.tex
\section{Results}
\subsection{Shuffled-label discriminants and inverse-weighted random directions reproduce the task score}
\begin{figure*}[t]\centering
\includegraphics[width=\textwidth]{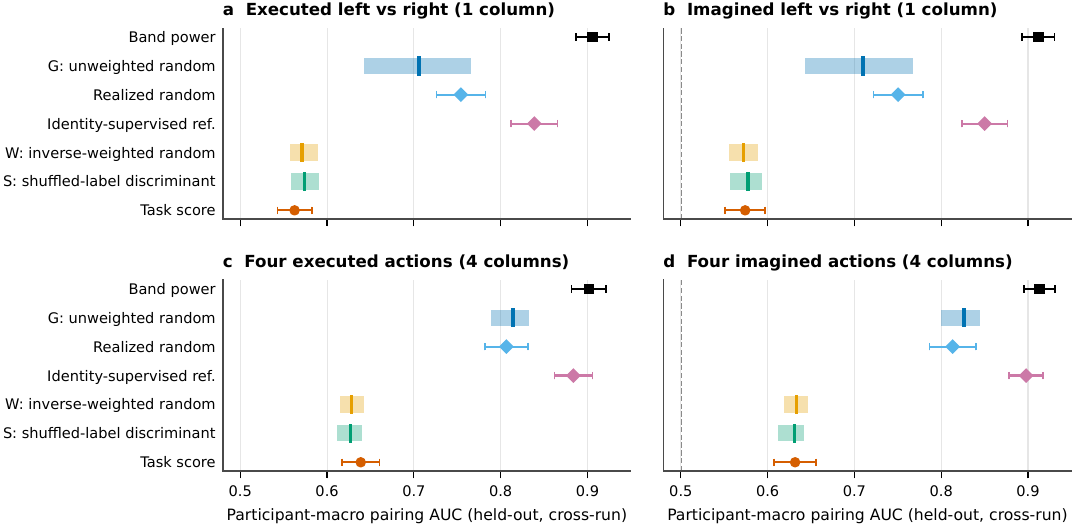}
\caption{Cross-run pairing AUC in EEGMMIDB for 109 held-out participants, learned comparator. Points with bars are single interfaces with two-ended delete-person intervals. Shaded bars are the 2.5--97.5\% range of member AUCs in each family, with the median marked: G, 1,000 unweighted Gaussian directions; W, 1,000 directions weighted by the discriminant's inverse covariance; S, 100 discriminants refitted to labels shuffled within person. Every family and the task score have one column in the binary tasks and four in the four-class tasks; band power has 128. The dashed line marks chance ranking.}\label{fig:families}\end{figure*}

Band power gave participant-macro AUCs of \val{ELR/feat/clf} for executed left/right movement and \val{CEX/feat/clf} for four executed actions; the task scores gave \val{ELR/task/clf} and \val{CEX/task/clf} (Fig.~\ref{fig:families}). Their paired differences were \val{ELR/d/feat-task/clf} (\val{ELR/d/feat-task/clf/jk}) and \val{CEX/d/feat-task/clf} (\val{CEX/d/feat-task/clf/jk}).

Refitting the discriminant to labels shuffled within each person removed its motor utility but did not raise linkability. On the same fits, BA was \val{ELR/ba/S}\% and \val{CEX/ba/S}\% for the shuffled-label discriminants (chance 50\% and 25\%), against \val{ELR/ba/task}\% and \val{CEX/ba/task}\% for the true labels. Their AUCs nevertheless spanned \val{ELR/fam/S/clf/q025}--\val{ELR/fam/S/clf/q975} (E-LR) and \val{CEX/fam/S/clf/q025}--\val{CEX/fam/S/clf/q975} (4C-EX), and the true-label scores lay at the \val{ELR/fam/S/clf/pct}th and \val{CEX/fam/S/clf/pct}th percentiles of these families. Both task scores thus fall inside the S range, which is the R1 outcome ``no added effect of task information''. For this outcome the protocol attributes the low linkability to the covariance-weighted structure of the discriminant estimator, and from here on we call these outputs \emph{covariance-weighted discriminant scores}.

Inverse covariance weighting alone produced the same result. Gaussian directions passed through the discriminant's covariance (W) gave \val{ELR/fam/W/clf/q025}--\val{ELR/fam/W/clf/q975} and \val{CEX/fam/W/clf/q025}--\val{CEX/fam/W/clf/q975}. Unweighted Gaussian directions of the same width (G) gave \val{ELR/fam/G/clf/q025}--\val{ELR/fam/G/clf/q975} and \val{CEX/fam/G/clf/q025}--\val{CEX/fam/G/clf/q975}. The W and G ranges did not overlap in either task (R2), and both task scores were below all 1,000 G members. Paired within participant, the intervals of the S-mean and W-mean differences from the task score included zero in both tasks (S mean minus task score \val{ELR/fam/S/clf/minus}, \val{ELR/fam/S/clf/minus/jk}, and \val{CEX/fam/S/clf/minus}, \val{CEX/fam/S/clf/minus/jk}; W mean minus task score \val{ELR/fam/W/clf/minus}, \val{ELR/fam/W/clf/minus/jk}, and \val{CEX/fam/W/clf/minus}, \val{CEX/fam/W/clf/minus/jk}), whereas the G mean exceeded it by \val{ELR/fam/G/clf/minus} (\val{ELR/fam/G/clf/minus/jk}) and \val{CEX/fam/G/clf/minus} (\val{CEX/fam/G/clf/minus/jk}). The single random projection of the earlier analysis (\val{ELR/rand/clf} and \val{CEX/rand/clf}) was an ordinary member of the G family. A direction chosen to separate training identities reached \val{ELR/idref/clf} and \val{CEX/idref/clf}, which is still below band power. The imagery tasks, which have no rule attached, behaved the same way: the I-LR score (\val{ILR/task/clf}) fell at the \val{ILR/fam/S/clf/pct}th percentile of its S family (\val{ILR/fam/S/clf/q025}--\val{ILR/fam/S/clf/q975}), and the 4C-IM score (\val{CIM/task/clf}) at the \val{CIM/fam/S/clf/pct}th (\val{CIM/fam/S/clf/q025}--\val{CIM/fam/S/clf/q975}). The distance comparator gave the same ordering (Supplementary Table~\ref{tab:fam}).

\subsection{The between-person variance share along a direction tracks its linkability}
\begin{figure*}[t]\centering
\includegraphics[width=\textwidth]{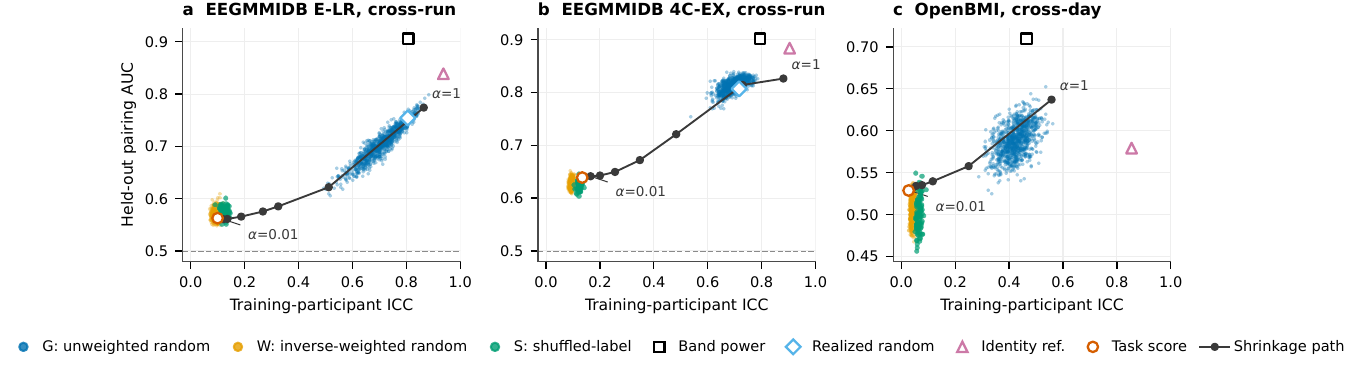}
\caption{Training-participant ICC against held-out pairing AUC for every member of the G, W and S families (one point per member, ICC averaged over folds and columns, AUC the member's participant-macro AUC). Open markers are single interfaces. M3CV is shown in Supplementary Table~\ref{tab:shrink} only. The connected markers are the post hoc shrinkage path: the same class-mean contrast weighted by $[(1-\alpha)C+\alpha\tr(C)p^{-1}I]^{-1}$ (binary) or LDA with shrinkage $\alpha$ (four-class), from $\alpha=0.01$ to $\alpha=1$ (unweighted contrast); its ICC is the median over folds. (a) EEGMMIDB E-LR, cross-run. (b) EEGMMIDB 4C-EX, cross-run. (c) OpenBMI, cross-day.}\label{fig:mechanism}\end{figure*}

In training participants the ICC of the released values was \val{ELR/icc/feat} for band power (averaged over coordinates), \val{ELR/icc/task} for the E-LR task score and \val{ELR/icc/idref} for the identity reference. The median member ICC was \val{ELR/fam/G/icc} in the G family, \val{ELR/fam/W/icc} in W and \val{ELR/fam/S/icc} in S. Across all family members together with the task score and identity reference, training ICC and held-out AUC had Spearman correlations of \val{ELR/rho/min}--\val{ELR/rho/max} per fold in E-LR and \val{CEX/rho/min}--\val{CEX/rho/max} in 4C-EX (R3: supported, correlational; Fig.~\ref{fig:mechanism}). Within the G family alone (not pre-specified; descriptive) the correlation was \val{ELR/rho/G/min}--\val{ELR/rho/G/max} for one column and \val{CEX/rho/G/min}--\val{CEX/rho/G/max} for four, where averaging over columns blurs the relation.

The expectation ratios computed post hoc on training participants agree with the measured ICCs. About four fifths of the variance of standardized band power lay between people ($\tr(B)/\tr(T)=\val{ELR/tr/G}$ for E-LR and \val{CEX/tr/G} for 4C-EX). Weighting by the inverse covariance reduced this share to \val{ELR/tr/W} and \val{CEX/tr/W}, and the task directions had \val{ELR/tr/task} and \val{CEX/tr/task}. The task score therefore sits where any inverse-weighted direction would be expected to sit, whatever contrast is weighted.

\input{results_shrinkage}

\subsection{Practical decoders}
\input{results_decoders}

\subsection{Cross-day replication}
\begin{figure*}[t]\centering
\includegraphics[width=\textwidth]{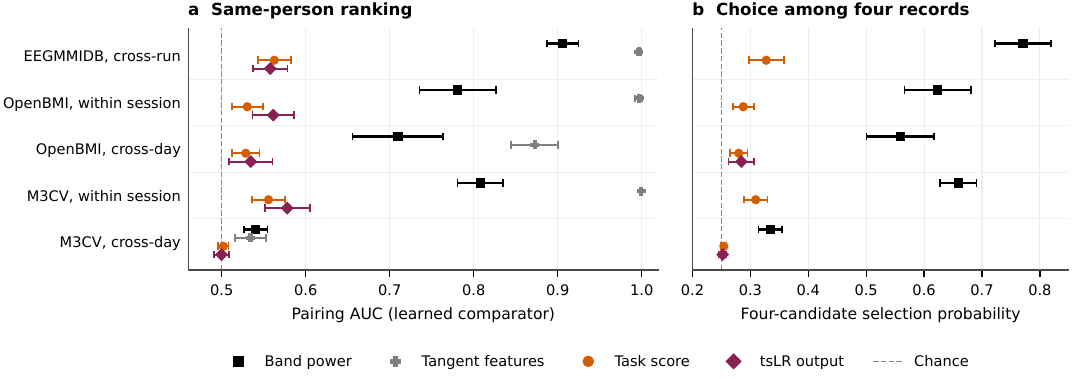}
\caption{Linkage within and across sessions. (a) Participant-macro pairing AUC (learned comparator) with two-ended delete-person intervals for band power, tangent-space features, the covariance-weighted task score and the tangent-space decoder output. EEGMMIDB pairs come from different runs, treated as one session; ``within session'' (post hoc) pairs trials from the two halves of the first day in the same people, folds and decoder fits as the cross-day analysis. (b) Exact four-candidate selection probability (distance comparator; one true candidate, three distractors from different people); the dashed line is chance. The EEGMMIDB value is from the 56-person development subset of the earlier analysis.}\label{fig:crossday}\end{figure*}

Table~\ref{tab:crossday} and Fig.~\ref{fig:crossday} summarize the two-day cohorts. In OpenBMI, band power linked first-day to second-day trials with AUC \val{OLR/feat/clf} (\val{OLR/feat/clf/jk}) and the task score with \val{OLR/task/clf} (\val{OLR/task/clf/jk}). Their difference of \val{OLR/d/feat-task/clf} (\val{OLR/d/feat-task/clf/jk}) meets the ``replicated'' criterion of R5. Including the 12 development participants gave \val{OAL/d/feat-task/clf} (\val{OAL/d/feat-task/clf/jk}). The score had demonstrable utility (second-day BA \val{OLR/ba/task/day2}\%, bootstrap interval \val{OLR/ba/task/day2/bs}\%; R7). The tangent-space decoder reached \val{OLR/ba/tslr/day2}\% while its output linked days with AUC \val{OLR/tslr/clf}, against \val{OLR/tsf/clf} for its tangent features (difference \val{OLR/d/tsf-tslr/clf}, \val{OLR/d/tsf-tslr/clf/jk}). As in EEGMMIDB, the task score lay inside the S range (\val{OLR/fam/S/clf/q025}--\val{OLR/fam/S/clf/q975}) and the W range (\val{OLR/fam/W/clf/q025}--\val{OLR/fam/W/clf/q975}), and the G range was higher (\val{OLR/fam/G/clf/q025}--\val{OLR/fam/G/clf/q975}). Unlike in EEGMMIDB, the task score sat near the top of S and W (\val{OLR/fam/S/clf/pct}th and \val{OLR/fam/W/clf/pct}th percentiles), and the paired differences show that it was slightly more linkable than both controls (S mean minus task score \val{OLR/fam/S/clf/minus}, \val{OLR/fam/S/clf/minus/jk}; W mean minus task score \val{OLR/fam/W/clf/minus}, \val{OLR/fam/W/clf/minus/jk}; OpenBMI-54 \val{OAL/fam/S/clf/minus} and \val{OAL/fam/W/clf/minus}). In OpenBMI, then, the task fit added a little linkability on top of the weighting; R1 covers EEGMMIDB only, so this result is descriptive. Training ICC and held-out AUC were correlated (descriptive; $\rho=\val{OLR/rho/min}$--\val{OLR/rho/max} per fold).

In M3CV the replication was weaker. Band power linked days with AUC \val{MLR/feat/clf} (\val{MLR/feat/clf/jk}), which triggers R6. In this cohort, same-person cues in band power fell short of practical strength across days, and the large cross-run linkage seen in EEGMMIDB should be read as mainly a within-session effect. The task score gave \val{MLR/task/clf} (\val{MLR/task/clf/jk}), and the difference of \val{MLR/d/feat-task/clf} (\val{MLR/d/feat-task/clf/jk}) meets ``direction replicated, attenuated'' under R5. Everything else in M3CV was also close to chance across days: the identity-supervised reference gave \val{MLR/idref/clf}, tangent features \val{MLR/tsf/clf} and the G family \val{MLR/fam/G/clf/q025}--\val{MLR/fam/G/clf/q975}. These values agree with the zero-shot cross-session verification AUC of about 0.53--0.56 reported for identity models on M3CV~\cite{chen2026a}. The task score kept its utility (second-day BA \val{MLR/ba/task/day2}\%, \val{MLR/ba/task/day2/bs}\%), and tsLR reached \val{MLR/ba/tslr/day2}\%. The secondary three-class task (D2-3C, adding ankle lift; descriptive) showed the same pattern: band power \val{MTC/feat/clf} (\val{MTC/feat/clf/jk}), task score \val{MTC/task/clf} (\val{MTC/task/clf/jk}), difference \val{MTC/d/feat-task/clf} (\val{MTC/d/feat-task/clf/jk}), with second-day BA \val{MTC/ba/task/day2}\% (\val{MTC/ba/task/day2/bs}\%) against a chance level of 33.3\%.

\input{results_within}

Choice across days followed the AUCs (R8). In OpenBMI the true second-day record was selected from four candidates with probability \val{OLR/ch/feat/four/pct}\% (\val{OLR/ch/feat/four/pct/jk}\%) from band power, \val{OLR/ch/task/four/pct}\% (\val{OLR/ch/task/four/pct/jk}\%) from the scalar task score and \val{OLR/ch/tslr/four/pct}\% (\val{OLR/ch/tslr/four/pct/jk}\%) from tsLR; all three lower bounds exceed the 25\% chance rate. In M3CV only band power exceeded chance (\val{MLR/ch/feat/four/pct}\%, \val{MLR/ch/feat/four/pct/jk}\%); the task score gave \val{MLR/ch/task/four/pct}\% (\val{MLR/ch/task/four/pct/jk}\%) and tsLR \val{MLR/ch/tslr/four/pct}\% (\val{MLR/ch/tslr/four/pct/jk}\%). The selection claim of the earlier analysis concerned the scalar task score; for that interface R8 is met in OpenBMI and not met in M3CV. For comparison, across EEGMMIDB runs the scalar score of the 56-person development subset selected the true later-run record with probability \val{dev/task/same/four/pct}\% (\val{dev/task/same/four/pct/jk}\%).

\input{crossday_table}

\subsection{Operating points, aggregation and open-pool search}
Standard biometric summaries agreed with the AUCs (Supplementary Table~\ref{tab:std}). In E-LR the equal-error rate was \val{ELR/std/feat/eer}\% for band power, \val{ELR/std/rand/eer}\% for the realized random projection and \val{ELR/std/task/eer}\% for the task score. $D_{\leftrightarrow}^{\mathrm{sys}}$ was \val{ELR/std/feat/dsys}, \val{ELR/std/rand/dsys} and \val{ELR/std/task/dsys}, and TAR at 1\% FAR was \val{ELR/std/feat/tar}\%, \val{ELR/std/rand/tar}\% and \val{ELR/std/task/tar}\%. Across days, $D_{\leftrightarrow}^{\mathrm{sys}}$ for band power fell to \val{OLR/std/feat/dsys} in OpenBMI and \val{MLR/std/feat/dsys} in M3CV, and the task score gave \val{OLR/std/task/dsys} and \val{MLR/std/task/dsys}.

Averaging several trials per record raised the AUC of every interface in EEGMMIDB and OpenBMI. With five trials per record, E-LR AUC rose from \val{ELR/agg/k1/feat} to \val{ELR/agg/k5/feat} for band power and from \val{ELR/agg/k1/task} to \val{ELR/agg/k5/task} for the task score, and 4C-EX task scores rose from \val{CEX/agg/k1/task} to \val{CEX/agg/k5/task}. Across days in OpenBMI, five-trial records raised band power from \val{OLR/agg/k1/feat} to \val{OLR/agg/k5/feat} and the task score from \val{OLR/agg/k1/task} to \val{OLR/agg/k5/task}. In M3CV only band power gained (\val{MLR/agg/k1/feat} to \val{MLR/agg/k5/feat}); the task score and tsLR stayed near chance (\val{MLR/agg/k5/task} and \val{MLR/agg/k5/tslr}). Because these records are scored by distance with randomly assigned day roles, their $k=1$ values differ from the main cross-day AUCs.

In the open pool, thresholds calibrated at 1\% false accepts on a separate group held their rate on test participants (observed \val{ELR/open/feat/far1/far_observed}\% and \val{ELR/open/task/far1/far_observed}\% for E-LR band power and task score). At that threshold the true candidate was detected and ranked first in \val{ELR/open/feat/far1/dir}\% of queries from band power and \val{ELR/open/task/far1/dir}\% from the task score, with false-positive identification in \val{ELR/open/feat/far1/fpir}\% and \val{ELR/open/task/far1/fpir}\% of candidate-free queries. If one query in ten contains a true candidate, these rates correspond to a link precision of \val{ELR/open/feat/far1/ppvB}\% and \val{ELR/open/task/far1/ppvB}\%; at one in a hundred, \val{ELR/open/feat/far1/ppvA}\% and \val{ELR/open/task/far1/ppvA}\%. Without a threshold, the task score ranked the true candidate first among four in \val{ELR/open/task/rank}\% of queries (band power \val{ELR/open/feat/rank}\%). The 4C-EX scores did slightly better (DIR \val{CEX/open/task/far1/dir}\%, top-1 \val{CEX/open/task/rank}\%; Supplementary Table~\ref{tab:open}).

\subsection{Utility and the enrolled-roster reference}
On the same fits used for linkage, the binary task scores reached \val{ELR/ba/task}\% (E-LR; bootstrap interval \val{ELR/ba/task/bs}\%) and \val{ILR/ba/task}\% (I-LR) balanced accuracy, and the four-class scores \val{CEX/ba/task}\% and \val{CIM/ba/task}\%. These decoders are weak, which is why we added the tangent-space decoders. In the enrolled-roster reference, identity was assigned correctly to \val{ros/feat/range}\% of held-out trials from band power, but to \val{ros/bin/range}\% from binary task scores and \val{ros/four/range}\% from four-class scores (uniform guessing 0.92\%; Supplementary Table~\ref{tab:roster}). A field that is nearly useless for naming a person in a roster of 109 can still support a modest selection advantage among four candidates.

%% file: results_shrinkage.tex
The shrinkage path (post hoc; Fig.~\ref{fig:mechanism} and Supplementary Table~\ref{tab:shrink}) kept the class contrast of the task score and removed the inverse-covariance weighting step by step. In E-LR the AUC was \val{ELR/sh/a0.01/auc} at $\alpha=0.01$, \val{ELR/sh/a0.3/auc} at 0.3, \val{ELR/sh/a0.9/auc} at 0.9 and \val{ELR/sh/a1/auc} for the unweighted contrast ($\alpha=1$), while the training ICC rose from \val{ELR/sh/a0.01/icc} to \val{ELR/sh/a1/icc} and BA fell from \val{ELR/sh/a0.01/ba/all}\% to \val{ELR/sh/a1/ba/all}\%. The unweighted contrast lay just above the G range (\val{ELR/fam/G/clf/q025}--\val{ELR/fam/G/clf/q975}). In 4C-EX, where the path varies the LDA shrinkage, the AUC rose from \val{CEX/sh/a0.01/auc} to \val{CEX/sh/a1/auc}, ending inside the G range, and BA fell from \val{CEX/sh/a0.01/ba/all}\% to \val{CEX/sh/a1/ba/all}\% (chance 25\%). The same happened across days. In OpenBMI the AUC rose from \val{OLR/sh/a0.01/auc} to \val{OLR/sh/a1/auc} (unweighted minus task score \val{OLR/sh/a1/minus}, \val{OLR/sh/a1/minus/jk}) and second-day BA fell from \val{OLR/sh/a0.01/ba/day2}\% to \val{OLR/sh/a1/ba/day2}\%; in M3CV the AUC rose from \val{MLR/sh/a0.01/auc} to \val{MLR/sh/a1/auc} (\val{MLR/sh/a1/minus}, \val{MLR/sh/a1/minus/jk}) and BA fell from \val{MLR/sh/a0.01/ba/day2}\% to \val{MLR/sh/a1/ba/day2}\%. Most of the change came near the unweighted end. Up to $\alpha=0.1$ the AUC stayed within \val{sh/maxdev/le0.1} of the task score in every setting, and BA stayed close to its value at $\alpha=0.01$ until most of the weighting had been removed.

%% file: results_decoders.tex
The tangent-space decoder was more useful than the task score in the executed tasks: BA \val{ELR/ba/tslr}\% (bootstrap interval \val{ELR/ba/tslr/bs}\%) against \val{ELR/ba/task}\% in E-LR, and \val{CEX/ba/tslr}\% (\val{CEX/ba/tslr/bs}\%) against \val{CEX/ba/task}\% in 4C-EX. Its tangent-space inputs linked runs almost perfectly (AUC \val{ELR/tsf/clf} and \val{CEX/tsf/clf}), but its outputs reached only \val{ELR/tslr/clf} and \val{CEX/tslr/clf}, with input-minus-output differences of \val{ELR/d/tsf-tslr/clf} (\val{ELR/d/tsf-tslr/clf/jk}) and \val{CEX/d/tsf-tslr/clf} (\val{CEX/d/tsf-tslr/clf/jk}). Both tasks meet R4: the output of the higher-utility decoder is still much harder to link than its input representation. In the imagery tasks the lower bound of the tsLR BA did not exceed the task-score BA (I-LR \val{ILR/ba/tslr/bs}\% against \val{ILR/ba/task}\%; 4C-IM \val{CIM/ba/tslr/bs}\% against \val{CIM/ba/task}\%), so the conditions of R4 were not met and we report these tasks descriptively. Their input-minus-output differences were \val{ILR/d/tsf-tslr/clf} (\val{ILR/d/tsf-tslr/clf/jk}) and \val{CIM/d/tsf-tslr/clf} (\val{CIM/d/tsf-tslr/clf/jk}).

The CSP decoder was fitted for the binary tasks only and has no rule attached. It reached BA \val{ELR/ba/csplda}\% (\val{ELR/ba/csplda/bs}\%) in E-LR and \val{ILR/ba/csplda}\% (\val{ILR/ba/csplda/bs}\%) in I-LR. Its six log-variance features linked runs with AUC \val{ELR/cspf/clf} and \val{ILR/cspf/clf}, and its LDA output with \val{ELR/csplda/clf} and \val{ILR/csplda/clf} (differences \val{ELR/d/cspf-csplda/clf}, \val{ELR/d/cspf-csplda/clf/jk}, and \val{ILR/d/cspf-csplda/clf}, \val{ILR/d/cspf-csplda/clf/jk}). This output was more linkable than both the task score and the tsLR output, and its training ICC in E-LR was \val{ELR/icc/csplda}, against \val{ELR/icc/task} for the task score and \val{ELR/icc/tslr} for tsLR.

We also refitted both practical decoders to within-person shuffled labels (descriptive), and the two models behaved differently. The fitted cspLDA output was less linkable than all 20 of its shuffled-label refits in both binary tasks (refits \val{ELR/fam/Scsp/clf/q025}--\val{ELR/fam/Scsp/clf/q975} in E-LR and \val{ILR/fam/Scsp/clf/q025}--\val{ILR/fam/Scsp/clf/q975} in I-LR; fitted minus refit mean \val{ELR/fam/Scsp/clf/refminus}, \val{ELR/fam/Scsp/clf/refminus/jk}, and \val{ILR/fam/Scsp/clf/refminus}, \val{ILR/fam/Scsp/clf/refminus/jk}), and distances gave the same values. For tsLR the answer depended on the comparator. With the learned comparator the fitted output was more linkable than all 20 refits in every EEGMMIDB task and in OpenBMI (fitted minus refit mean \val{ELR/fam/Sts/clf/refminus}, \val{ELR/fam/Sts/clf/refminus/jk}, in E-LR; \val{CEX/fam/Sts/clf/refminus}, \val{CEX/fam/Sts/clf/refminus/jk}, in 4C-EX; \val{OLR/fam/Sts/clf/refminus}, \val{OLR/fam/Sts/clf/refminus/jk}, in OpenBMI). On the refits, however, the learned comparator did worse than plain distance (E-LR refit mean \val{ELR/fam/Sts/clf/mean} against \val{ELR/fam/Sts/euclid/mean}). With distances the fitted-minus-refit difference was \val{ELR/fam/Sts/euclid/refminus} (\val{ELR/fam/Sts/euclid/refminus/jk}) in E-LR, \val{ILR/fam/Sts/euclid/refminus} (\val{ILR/fam/Sts/euclid/refminus/jk}) in I-LR, \val{CEX/fam/Sts/euclid/refminus} (\val{CEX/fam/Sts/euclid/refminus/jk}) in 4C-EX, \val{CIM/fam/Sts/euclid/refminus} (\val{CIM/fam/Sts/euclid/refminus/jk}) in 4C-IM and \val{OLR/fam/Sts/euclid/refminus} (\val{OLR/fam/Sts/euclid/refminus/jk}) in OpenBMI. The shuffled-label refits had near-chance utility (BA \val{ELR/ba/Sts}\% for tsLR refits and \val{ELR/ba/Scsp}\% for CSP refits in E-LR).

%% file: results_within.tex
The within-session control (post hoc; Supplementary Table~\ref{tab:within}) kept the people, folds and decoder fits of the cross-day analysis, refitted the learned comparator on within-session training pairs, and paired trials from the two halves of the first session. In OpenBMI, band power linked trials within the session with AUC \val{OLR/w/within/feat/clf} (\val{OLR/w/within/feat/clf/jk}), \val{OLR/w/diff/features_clf} (\val{OLR/w/diff/features_clf/jk}) higher than across days, and tangent features linked almost perfectly (\val{OLR/w/within/tsf/clf}; \val{OLR/w/diff/ts_features_clf} higher than across days, \val{OLR/w/diff/ts_features_clf/jk}). The task score did not change (\val{OLR/w/within/task/clf}; difference \val{OLR/w/diff/task_clf}, \val{OLR/w/diff/task_clf/jk}), and the tsLR output changed little (\val{OLR/w/within/tslr/clf}; difference \val{OLR/w/diff/tsLR_clf}, \val{OLR/w/diff/tsLR_clf/jk}). Within the session, band power exceeded the task score by \val{OLR/w/diff/features_minus_task_within_clf} (\val{OLR/w/diff/features_minus_task_within_clf/jk}).

In M3CV the same control showed strong same-person cues within a session. Band power linked trials from the two halves of the first session with AUC \val{MLR/w/within/feat/clf} (\val{MLR/w/within/feat/clf/jk}), \val{MLR/w/diff/features_clf} (\val{MLR/w/diff/features_clf/jk}) higher than across days, and tangent features linked almost perfectly (\val{MLR/w/within/tsf/clf}). Band power thus carries strong same-person cues in this cohort, and its weak cross-day linkage comes with the change of session, as the R6 reading implies. Because the release states that epoch order may not be temporal, the two halves are different trials of one session and need not be separated in time. The task score and tsLR also linked slightly better within the session (\val{MLR/w/within/task/clf}, difference \val{MLR/w/diff/task_clf}, \val{MLR/w/diff/task_clf/jk}; \val{MLR/w/within/tslr/clf}, difference \val{MLR/w/diff/tsLR_clf}, \val{MLR/w/diff/tsLR_clf/jk}). Within the session band power exceeded the task score by \val{MLR/w/diff/features_minus_task_within_clf} (\val{MLR/w/diff/features_minus_task_within_clf/jk}), about as much as in OpenBMI, and the task score picked the true record among four with probability \val{MLR/w/ch/task/four/pct}\% (\val{MLR/w/ch/task/four/pct/jk}\%).

%% file: crossday_table.tex
\begin{table*}[t]\centering\footnotesize
\caption{Linkage and utility in the two-day cohorts, with EEGMMIDB E-LR for reference. AUC uses the learned comparator, with two-ended delete-person intervals in brackets. BA is same-fit balanced accuracy on second-day trials (EEGMMIDB: all test trials; chance 50\%, three-class 33.3\%). Four-candidate success is exact (distance comparator, chance 25\%). Within-session rows are post hoc and share people, folds and decoder fits (learned comparator refitted) with the cross-day rows.}\label{tab:crossday}
\setlength{\tabcolsep}{3.2pt}
\begin{tabular}{@{}lrlllllrrlll@{}}\toprule
 & & \multicolumn{6}{c}{Pairing AUC} & \multicolumn{2}{c}{BA (\%)} & \multicolumn{2}{c}{Four-candidate (\%)}\\\cmidrule(lr){3-8}\cmidrule(lr){9-10}\cmidrule(lr){11-12}
Setting & $n$ & Band power & Task score & Difference & Tangent feat. & tsLR & Id.\ ref. & Task & tsLR & Band power & Task score\\\midrule
EEGMMIDB E-LR, cross-run & \val{ELR/n} & \val{ELR/feat/clf} & \val{ELR/task/clf} & \val{ELR/d/feat-task/clf} [\val{ELR/d/feat-task/clf/jk}] & \val{ELR/tsf/clf} & \val{ELR/tslr/clf} & \val{ELR/idref/clf} & \val{ELR/ba/task} & \val{ELR/ba/tslr} & -- & -- \\
OpenBMI, within session & \val{OLR/n} & \val{OLR/w/within/feat/clf} & \val{OLR/w/within/task/clf} & \val{OLR/w/diff/features_minus_task_within_clf} [\val{OLR/w/diff/features_minus_task_within_clf/jk}] & \val{OLR/w/within/tsf/clf} & \val{OLR/w/within/tslr/clf} & -- & -- & -- & \val{OLR/w/ch/feat/four/pct} & \val{OLR/w/ch/task/four/pct}\\
OpenBMI, cross-day & \val{OLR/n} & \val{OLR/feat/clf} & \val{OLR/task/clf} & \val{OLR/d/feat-task/clf} [\val{OLR/d/feat-task/clf/jk}] & \val{OLR/tsf/clf} & \val{OLR/tslr/clf} & \val{OLR/idref/clf} & \val{OLR/ba/task/day2} & \val{OLR/ba/tslr/day2} & \val{OLR/ch/feat/four/pct} & \val{OLR/ch/task/four/pct}\\
OpenBMI-54, cross-day & \val{OAL/n} & \val{OAL/feat/clf} & \val{OAL/task/clf} & \val{OAL/d/feat-task/clf} [\val{OAL/d/feat-task/clf/jk}] & \val{OAL/tsf/clf} & \val{OAL/tslr/clf} & \val{OAL/idref/clf} & \val{OAL/ba/task/day2} & \val{OAL/ba/tslr/day2} & \val{OAL/ch/feat/four/pct} & \val{OAL/ch/task/four/pct}\\
M3CV, within session & \val{MLR/n} & \val{MLR/w/within/feat/clf} & \val{MLR/w/within/task/clf} & \val{MLR/w/diff/features_minus_task_within_clf} [\val{MLR/w/diff/features_minus_task_within_clf/jk}] & \val{MLR/w/within/tsf/clf} & \val{MLR/w/within/tslr/clf} & -- & -- & -- & \val{MLR/w/ch/feat/four/pct} & \val{MLR/w/ch/task/four/pct}\\
M3CV, cross-day & \val{MLR/n} & \val{MLR/feat/clf} & \val{MLR/task/clf} & \val{MLR/d/feat-task/clf} [\val{MLR/d/feat-task/clf/jk}] & \val{MLR/tsf/clf} & \val{MLR/tslr/clf} & \val{MLR/idref/clf} & \val{MLR/ba/task/day2} & \val{MLR/ba/tslr/day2} & \val{MLR/ch/feat/four/pct} & \val{MLR/ch/task/four/pct}\\
M3CV three-class, cross-day & \val{MTC/n} & \val{MTC/feat/clf} & \val{MTC/task/clf} & \val{MTC/d/feat-task/clf} [\val{MTC/d/feat-task/clf/jk}] & \val{MTC/tsf/clf} & \val{MTC/tslr/clf} & \val{MTC/idref/clf} & \val{MTC/ba/task/day2} & \val{MTC/ba/tslr/day2} & -- & --\\
\bottomrule\end{tabular}\end{table*}

%% file: discussion.tex
\section{Discussion}
\subsection{Why discriminant scores are hard to link}
The task labels turned out to matter very little. Discriminants refitted to shuffled labels decode at chance (BA \val{ELR/ba/S}\% in E-LR), yet they were as hard to link as the fitted score, and so were random directions passed through the same inverse covariance (W). Removing the weighting (G) raised the AUC from \val{ELR/task/clf} to a median of \val{ELR/fam/G/clf/q50} in E-LR. Our earlier analysis had shown that the task score was harder to link than a random projection of the same width; the families show that this gap comes from the weighting.

Standardized band power is dominated by stable differences between people: in EEGMMIDB about four fifths of its variance lay between participants, in line with the identity share reported for spectral EEG features elsewhere~\cite{ugail2026}. A Fisher or LDA score multiplies a class contrast by the inverse of a covariance matrix, which scales each principal direction by the inverse of its variance. The directions along which people differ most are the high-variance ones, so they are shrunk most. Any contrast that passes through this weighting, whether a task contrast, a contrast between shuffled labels or a Gaussian vector, ends up in a subspace where only about a tenth of the variance lies between people. The weighting does not explain everything: across days in OpenBMI the task score was slightly more linkable than its S and W controls (descriptive), so a task fit can add a little linkage of its own.

The low linkage of an LDA-type score is therefore a side effect of estimation, and supervised training as such protects no one. It holds only while the person-specific directions are the high-variance ones, and a change in how the decoder is regularized can remove it. The post hoc shrinkage path shows this on a single decoder. As the weighting was removed, linkability rose in all four settings (E-LR and 4C-EX in EEGMMIDB, OpenBMI and M3CV), while task accuracy changed little as long as most of the weighting was kept and fell toward chance once it was gone. Along this path utility did not have to be traded against output linkability: the strongly weighted end was both the more accurate and the less linkable.

Practical decoders need their own audit. Shuffled-label refits of the CSP decoder were more linkable than the fitted decoder, so in that model the task fit removed some linkage. For the tangent-space decoder the refits were less linkable under the learned comparator. Under distances the fitted-minus-refit difference was at most \val{CIM/fam/Sts/euclid/refminus}, and its interval included zero in E-LR, I-LR, 4C-EX and the 42-person OpenBMI cohort, so the task fit added little linkage if any. Whether fitting adds or removes linkage thus depends on the model, and a shuffled-label refit of the same model is the control that decides it. Subject-specific decoding behaviour in command streams~\cite{padhya2026} would show up in such a comparison as linkage added by the task fit.

\subsection{What survives a change of day}
The EEGMMIDB comparisons pair runs that we treat as one recording session, and the two-day cohorts show how much a single session favours linkage. In OpenBMI, band-power linkage fell from \val{OLR/w/within/feat/clf} within a session (post hoc) to \val{OLR/feat/clf} across days. M3CV was the more striking case. Its band power linked trials within a session strongly (\val{MLR/w/within/feat/clf}) but linked days only weakly (\val{MLR/feat/clf}), much as identity models trained on the first M3CV session perform on the second~\cite{chen2026a}. What M3CV loses therefore comes with the change of session. As R6 prescribes, we treat the large EEGMMIDB cross-run AUCs as mainly a within-session effect; they overstate what a receiver could do across days in cohorts like M3CV. The gap between inputs and decoder outputs tracked how strongly the inputs linked. It was large in EEGMMIDB and OpenBMI and small in M3CV (band power minus task score \val{MLR/d/feat-task/clf}, \val{MLR/d/feat-task/clf/jk}; tangent features minus tsLR \val{MLR/d/tsf-tslr/clf}, \val{MLR/d/tsf-tslr/clf/jk}), where the inputs themselves linked days weakly. We cannot tell which property of the second session causes the loss. The intervals between sessions are long and variable, the publisher and the curators preprocessed and re-epoched the released data, and the second-day trial counts are uneven; none of these factors was varied here.

\subsection{Residual linkage and the decision at stake}
A scalar discriminant score is a weak identifier, but it still carries some identity information. Across days in OpenBMI it raised four-candidate selection from 25\% to \val{OLR/ch/task/four/pct}\%. Across EEGMMIDB runs, the corresponding development estimate was \val{dev/task/same/four/pct}\%, and five-trial averages raised its pairing AUC. In an open pool with a 1\% false-accept threshold, the same score detected the true candidate in \val{ELR/open/task/far1/dir}\% of queries; if one query in ten held a true candidate, only \val{ELR/open/task/far1/ppvB}\% of its links would be correct. Numbers like these depend on the decision, the pool and the number of trials per record, so an audit should state all three. AUC alone does not answer a question about selection or search.

\subsection{Implications for interface audits}
A width-matched random projection is an informative control for a decoder output only if it also matches the weighting of the decoder. Otherwise, as in our earlier analysis, it mixes the effect of task information with the effect of the estimator. Shuffled-label refits of the same estimator test most directly whether task training itself changes linkage. Utility, finally, must be measured on the same fits, since a weak decoder makes output privacy cheap.

\subsection{Limitations}
All three cohorts are public laboratory recordings with at most two sessions per person. In M3CV the epochs were reconstructed from competition files, their order may not be temporal, and the second session has far fewer trials of some classes than the first. OpenBMI was analyzed only in its offline training runs. For EEGMMIDB the protocol was written after the earlier results on the same people were known, and treating its runs as one session is an assumption, because the release gives no visit dates. The trace ratios, the shrinkage path and the within-session control were added after the main results were seen and are descriptive. The families condition on the fitted covariance of each fold, and the intervals are conditional on the fitted models and folds. Rules R1--R3 concern linear discriminants on band power and R4 concerns one covariance-based decoder, tangent-space logistic regression, so the CSP results are descriptive. We did not test deep decoders, whose internal embeddings can identify users~\cite{farooq2026}. Our receivers compare two records with a generic comparator; receivers with enrollment data, side information or adaptively chosen queries would need separate experiments. Finally, we measured linkage, not the inference of health or other attributes from linked records.

\section{Conclusion}
Covariance-weighted discriminant scores of motor EEG were much harder to link across runs than the band power they were computed from. Discriminants refitted to shuffled labels and random directions with the same inverse-covariance weighting were just as hard to link, and unweighted random directions were not. Task information had no detectable effect of its own, and we attribute the low linkability to the covariance weighting of the discriminant estimator. A tangent-space decoder with higher utility also released outputs far less linkable than its inputs. Across days the ordering replicated in OpenBMI and was attenuated in M3CV, where band power linked days only weakly although it linked trials within a session strongly. Audits of decoder outputs should compare them with weighting-matched and shuffled-label controls, measure utility on the same fits, and state the decision, pool and recording interval to which a linkage figure applies.

\section*{Research ethics}
This secondary analysis used pseudonymous public research records, with no contact with participants and no new data collection. The original M3CV study was approved by the Medical Ethics Committee, Health Science Center, Shenzhen University (No.~2019053), and participants gave written informed consent, as stated in its data release~\cite{m3cvnemar}. The original OpenBMI study was approved by the Korea University Institutional Review Board (1040548-KUIRB-16-159-A-2), and participants gave written informed consent~\cite{lee2019}. Identity comparisons used study codes only. We made no attempt to establish anyone's real identity, and only group-level results left the analysis environment.

\section*{Data, code and reproducibility}
The recordings are public: EEGMMIDB~\cite{dataset} under the Open Data Commons Attribution License v1.0, M3CV~\cite{m3cvnemar} under CC BY 4.0, and OpenBMI through its GigaDB record (CC0 1.0)~\cite{openbmigigadb} and the NEMAR derivative used here, which NEMAR lists under GPL-3.0~\cite{openbminemar}. The source files of this paper contain the group-level values behind every number, table and figure, with the scripts that regenerate the tables and figures and check their consistency. The scripts that compute these values from the public recordings, the frozen protocol and the deviation log are available from the authors. No per-participant results, fitted models or identity templates are distributed.

%% file: supplement.tex
\onecolumn
\section*{Supplementary material}
\setcounter{table}{0}\renewcommand{\thetable}{S\arabic{table}}\renewcommand{\theHtable}{S\arabic{table}}
\setcounter{figure}{0}\renewcommand{\thefigure}{S\arabic{figure}}\renewcommand{\theHfigure}{S\arabic{figure}}

\subsection*{S1. Protocol status and deviations}
The analysis protocol (version 1) was frozen, with its SHA-256 digest recorded, before any new endpoint was computed. Before freezing, the EEGMMIDB cross-run results of the earlier analysis (including its per-fold AUCs) were known, as was the published near-chance cross-session verification on M3CV~\cite{chen2026a}. Also known was an earlier known-roster observation in 4C-EX: an LDA refitted to shuffled task labels identified held-out trials about as often as the true-label LDA (4.25\% versus 4.35\%). R1 was therefore written with that result in view. For M3CV only the release notes, dataset description, participant table, manifest (file names and sizes) and the event and recording sidecars (events.tsv, events.json, eeg.json) of one participant's left-hand task in both sessions had been read; no EEG samples had been read. For the 42 OpenBMI participants only file names and sizes had been read.

Table~\ref{tab:dev-log} lists the changes that affect the analysis or how it is reported. Some runs were stopped by memory limits or a host restart and were restarted from the beginning, and one duplicate run was stopped before it wrote any output. No output of an interrupted or duplicate run was used: every reported value comes from one complete run with unchanged definitions, seeds and folds. The full deviation log, which also records these computing events and a change of download tool, is available from the authors.

\begin{table}[h!]\centering\footnotesize
\caption{Changes to the frozen protocol. Timing states whether results affected by the change had been seen when the change was made.}\label{tab:dev-log}
\renewcommand{\arraystretch}{1.1}
\begin{tabular}{@{}>{\raggedright\arraybackslash}p{2.3cm}>{\raggedright\arraybackslash}p{7.5cm}>{\raggedright\arraybackslash}p{3.3cm}>{\raggedright\arraybackslash}p{2.8cm}@{}}\toprule
Type & Change & Reason & Timing\\\midrule
Added output & Three descriptive outputs not listed in the protocol: the unthresholded four-candidate top-1 rate in the open pool; the identity reference and tangent-feature differences in the two-day cohorts; Spearman $\rho$ within the G family alone. & Comparison with cross-day selection and with the EEGMMIDB outputs. & Before results; $\rho$ within G logged after the run\\
Implementation detail & Points the protocol left open. One-dimensional family members were scored with the learned comparator through the coefficient-sign identity (Section~\ref{sec:comparators}); the identity was checked on 200 synthetic cases, and explicit fits of the task score and references agreed with it to $10^{-9}$. Seeds of the random families were derived from (dataset, task, fold, family) indices. & Computing cost; the protocol named the seed factors only. & Before results\\
Omission & The protocol listed tsLR among the interfaces for operating points. These were not computed for EEGMMIDB and are reported for the two-day cohorts only. & Found during internal checking. & After other results were seen\\
Rule application & R8 did not name an interface; it was applied to band power, the task score and tsLR separately. & Ambiguous rule text. & After results\\
Rule application & R6 was judged separately for each cohort. & The rule is stated per dataset. & After results\\
Post hoc analysis & Within-session control in both two-day cohorts. The M3CV halves are described as different trials of one session, because the release states that epoch order may not be temporal. & To separate weak band-power cues from cross-day attenuation after R6 was triggered in M3CV. & After cross-day results; the M3CV description was fixed before its within-session results\\
Post hoc analysis & Expectation ratios of the between-person variance share (trace ratios). & Analytic reference for R2 and R3. & After results\\
Post hoc analysis & Shrinkage path; grid, columns and reported quantities fixed in the log before it was run. A test run of the code then showed fold-0 values for OpenBMI before the full run; nothing was changed after it. & Direct test of the weighting explanation. & After main results; before any results of this analysis\\
\bottomrule\end{tabular}\end{table}

\clearpage
\subsection*{S2. Participant-held-out pairing in EEGMMIDB}
\begin{table}[h!]\centering\footnotesize
\caption{Cross-run pairing of held-out participants in EEGMMIDB (109 people). AUC with participant-bootstrap (bs) and two-ended delete-person (jk) intervals, for the learned and distance comparators. Differences are paired within participant; intervals on differences are not obtained by subtracting marginal intervals.}\label{tab:allauc}
\begin{tabular}{@{}llllllll@{}}\toprule
Task & Interface & Learned & bs & jk & Distance & jk\\\midrule
\input{supp_tables/allauc.tex} 
\bottomrule\end{tabular}\end{table}

\clearpage
\subsection*{S3. Families of directions}
\begin{table}[h!]\centering\footnotesize
\caption{Family ranges (2.5--97.5\% of member macro AUCs) and the empirical percentile of the reference interface in each family, for the learned and distance comparators, with the paired difference between the family mean and the reference (learned comparator, jk interval) and the median training ICC of members. The reference is the task score for G, W and S, and the corresponding fitted decoder for its shuffled-label refits.}\label{tab:fam}
\begin{tabular}{@{}llllllllll@{}}\toprule
Cohort/task & Family & Reference & Learned range & Pct. & Mean $-$ ref. [jk] & Distance range & Pct. & ICC\\\midrule
\input{supp_tables/fam.tex} 
\bottomrule\end{tabular}\end{table}

\begin{table}[h!]\centering\footnotesize
\caption{Training-participant ICC of single interfaces, expectation ratios of the between-person variance share (post hoc), and per-fold Spearman correlation between training ICC and held-out AUC over all family members, the task score and the identity reference.}\label{tab:icc}
\begin{tabular}{@{}lllllllllll@{}}\toprule
 & \multicolumn{6}{c}{Training ICC} & \multicolumn{3}{c}{Between-person share} & \\\cmidrule(lr){2-7}\cmidrule(lr){8-10}
Cohort/task & Band power & Random & Id.\ ref. & Task & Tangent & tsLR & G & W & Task & $\rho$ (folds)\\\midrule
\input{supp_tables/icc.tex} 
\bottomrule\end{tabular}\end{table}

\begin{table}[h!]\centering\footnotesize
\caption{Shrinkage path (post hoc). Binary tasks: the class-mean contrast weighted by $[(1-\alpha)C+\alpha\tr(C)p^{-1}I]^{-1}$; 4C-EX: LDA with shrinkage $\alpha$. ICC is the median over folds; AUC uses the learned comparator; the difference to the task score is paired within participant (jk intervals). BA is same-fit balanced accuracy (\%; two-day cohorts: second-day trials).}\label{tab:shrink}
\begin{tabular}{@{}llllll@{}}\toprule
Cohort/task & $\alpha$ & ICC & AUC [jk] & AUC $-$ task score [jk] & BA\\\midrule
\input{supp_tables/shrink.tex} 
\bottomrule\end{tabular}\end{table}

\clearpage
\subsection*{S4. Operating points, aggregation and open pool}
\begin{table}[h!]\centering\footnotesize
\caption{Operating points of the learned comparator (test scores pooled within fold, folds weighted by test participants) and pairing AUC of a distance receiver that averages $k$ trials per record.}\label{tab:std}
\begin{tabular}{@{}llllllll@{}}\toprule
Cohort/task & Interface & EER (\%) & TAR at 1\% FAR (\%) & $D_{\leftrightarrow}^{\mathrm{sys}}$ & AUC, $k=1$ & $k=3$ & $k=5$\\\midrule
\input{supp_tables/std.tex} 
\bottomrule\end{tabular}\end{table}

\begin{table}[h!]\centering\footnotesize
\caption{Open-pool search in EEGMMIDB. Thresholds set at the nominal false-accept rate on a separate calibration group; observed FAR and TAR on test pairs; The random control is a new Gaussian draw per fold, not the realized projection of Tables~\ref{tab:allauc} and~\ref{tab:std}. DIR on queries with one true and three distractor candidates (bootstrap interval); FPIR on queries with four distractors; scenario precision for assumed prevalences of true-candidate queries $\pi=0.01$ and $0.1$; top-1 rate among four candidates without a threshold. All values in \%.}\label{tab:open}
\begin{tabular}{@{}llllllllll@{}}\toprule
Task & Interface & FAR & Obs.\ FAR & TAR & DIR [bs] & FPIR & Prec.\ ($\pi$=0.01) & Prec.\ ($\pi$=0.1) & Top-1 of 4 [bs]\\\midrule
\input{supp_tables/open.tex} 
\bottomrule\end{tabular}\end{table}

\clearpage
\subsection*{S5. Two-day cohorts}
\begin{table}[h!]\centering\footnotesize
\caption{Cross-day choice (distance comparator, exact; jk intervals) and same-fit balanced accuracy (\%; second-day trials with bootstrap interval, and all trials). The independent-anchor AUC draws the negative pair's anchor independently within the same person.}\label{tab:crossdetail}
\begin{tabular}{@{}lllllll@{}}\toprule
Cohort & Interface & Independent-anchor AUC & Two candidates & Four candidates & BA day 2 & BA all\\\midrule
\input{supp_tables/crossdetail.tex} 
\bottomrule\end{tabular}\end{table}

\begin{table}[h!]\centering\footnotesize
\caption{Within-session control (post hoc). Same people, folds and decoder fits as the cross-day analysis, with the learned comparator refitted on within-session training pairs; pairs join trials from the two halves of the first session. AUC uses the learned comparator; four-candidate choice uses distances. In M3CV the halves are different trials of one session, not necessarily separated in time.}\label{tab:within}
\begin{tabular}{@{}llllll@{}}\toprule
Cohort & Interface & Within-session AUC [jk] & Cross-day AUC & Within $-$ cross [jk] & Four candidates, within [jk]\\\midrule
\input{supp_tables/within.tex} 
\bottomrule\end{tabular}\end{table}

\subsection*{S6. Exact conditional candidate selection}\label{supp:choice}
For genuine candidate score $t=s(a,b)$ at fixed anchor $a$, let $L_j=\Pr[s(a,c_j)<t]$ and $E_j=\Pr[s(a,c_j)=t]$ for distractor person $j$, with the probability uniform over that person's eligible trials. Draw an unordered set $J$ of three of the other $M$ people in the fold uniformly without replacement. With random selection among tied maxima, the genuine record's probability of winning is
\begin{equation}
 P_4(a,b)=\binom{M}{3}^{-1}\sum_{|J|=3}\int_0^1\prod_{j\in J}(L_j+uE_j)\,du .
\end{equation}
A term with $k$ tied distractors receives weight $\int_0^1u^k\,du=1/(k+1)$. The subset sum is a third elementary symmetric polynomial and the integrand is cubic in $u$, so Simpson's rule integrates it exactly up to rounding. Two-candidate choice averages $L_j+E_j/2$ instead. Means are taken over all eligible $(a,b)$ of a participant and then over participants. The implementation agreed with brute-force enumeration to $4\times10^{-16}$ on 30 synthetic cases.

\subsection*{S7. Development subset and enrolled roster of the earlier analysis}
Tables~\ref{tab:dev} and~\ref{tab:roster} reproduce the group-level results of the earlier analysis that the main text cites: four-candidate choice in its 56-person development subset and known-roster identification in all 109 people.
\begin{table}[h!]\centering\footnotesize
\caption{Development measurements (56-person EEGMMIDB subset, two 28-person folds). Each cell: estimate and conditional two-ended delete-person interval. The anchor is always an executed-movement trial from run 3.}\label{tab:dev}
\begin{tabular}{@{}llllll@{}}\toprule Candidate run & Interface & Two candidates & Independent-draw AUC & Two candidates $-$ AUC & Four candidates\\\midrule
\input{choice_rows.tex} 
\bottomrule\end{tabular}\end{table}

\begin{table}[h!]\centering\footnotesize
\caption{Five-fold known-roster trial identification and out-of-fold task decoding, 109 people. Each row compares identity predictions on the same trials. Differences are percentage points (participant-cluster bootstrap intervals). BA is participant-macro task balanced accuracy in this trial-split analysis. E/I denote execution/imagery; LR left vs right fist, BF both fists vs both feet, 4C both action sets.}\label{tab:roster}
\begin{tabular}{@{}lrrrrrr@{}}\toprule Task & Trials & Feature ID correct & Score ID correct & Feature/score rate (\%) & Paired difference [95\%] & Task BA (\%)\\\midrule
\input{roster_rows.tex} 
\bottomrule\end{tabular}\end{table}

\clearpage
\subsection*{S8. Checks and provenance}
\emph{Reproduction check.} Before any new endpoint, the EEGMMIDB pipeline was rerun and, for E-LR and 4C-EX, reproduced the random-projection and triplet fingerprints of the earlier analysis in every fold, and its macro AUCs and jackknife intervals exactly. \emph{Data checks.} All 1,308 EEGMMIDB EDF files matched the published checksums. All 3,994 downloaded M3CV files matched the release manifest, and all 570 motor-task recordings passed the extraction checks. All 108 OpenBMI session files matched the manifest before extraction. Each cohort had a single channel layout. \emph{Numerical checks.} The AUC routine matched a reference implementation with ties; ICC(1) matched a slow implementation with unequal groups and recovered a known variance component; $D_{\leftrightarrow}^{\mathrm{sys}}$ was 0 for identical and 1 for separated distributions; EER and TAR matched Gaussian closed forms; exact choice matched enumeration; cross-day pairs satisfied all structural invariants. Six of these checks were also shown to fail when a deliberate error was introduced. \emph{Software.} Python 3.12.3, NumPy 2.5.3, SciPy 1.18.1, scikit-learn 1.9.1, pyRiemann 0.12, MNE 1.13.2. \emph{Seeds.} Folds: seed 0. EEGMMIDB pairing: fold-specific generators of the earlier analysis. Cross-day pairing: 61000, 62000 and 63000 plus the fold index for D2-LR, D2-3C and D3-LR (D3-LR-54 also uses 63000). Multi-trial aggregation: 7000 plus the fold index. Open pool: 8000 plus the fold index. Within-session pairing: 64000 (M3CV) and 65000 (OpenBMI) plus the fold index. Families: SeedSequence 20261210. Bootstrap: 2026121602 (EEGMMIDB), 2026121001 (M3CV) and 2026121002 (OpenBMI).

%% file: supp_tables/allauc.tex
E-LR & Band power & \val{ELR/feat/clf} & \val{ELR/feat/clf/bs} & \val{ELR/feat/clf/jk} & \val{ELR/feat/euclid} & \val{ELR/feat/euclid/jk} \\
 & Realized random projection & \val{ELR/rand/clf} & \val{ELR/rand/clf/bs} & \val{ELR/rand/clf/jk} & \val{ELR/rand/euclid} & \val{ELR/rand/euclid/jk} \\
 & Identity-supervised reference & \val{ELR/idref/clf} & \val{ELR/idref/clf/bs} & \val{ELR/idref/clf/jk} & \val{ELR/idref/euclid} & \val{ELR/idref/euclid/jk} \\
 & Covariance-weighted task score & \val{ELR/task/clf} & \val{ELR/task/clf/bs} & \val{ELR/task/clf/jk} & \val{ELR/task/euclid} & \val{ELR/task/euclid/jk} \\
 & Tangent features & \val{ELR/tsf/clf} & \val{ELR/tsf/clf/bs} & \val{ELR/tsf/clf/jk} & \val{ELR/tsf/euclid} & \val{ELR/tsf/euclid/jk} \\
 & tsLR output & \val{ELR/tslr/clf} & \val{ELR/tslr/clf/bs} & \val{ELR/tslr/clf/jk} & \val{ELR/tslr/euclid} & \val{ELR/tslr/euclid/jk} \\
 & CSP features & \val{ELR/cspf/clf} & \val{ELR/cspf/clf/bs} & \val{ELR/cspf/clf/jk} & \val{ELR/cspf/euclid} & \val{ELR/cspf/euclid/jk} \\
 & cspLDA output & \val{ELR/csplda/clf} & \val{ELR/csplda/clf/bs} & \val{ELR/csplda/clf/jk} & \val{ELR/csplda/euclid} & \val{ELR/csplda/euclid/jk} \\
 & Band power $-$ task score & \val{ELR/d/feat-task/clf} & \val{ELR/d/feat-task/clf/bs} & \val{ELR/d/feat-task/clf/jk} & \val{ELR/d/feat-task/euclid} & \val{ELR/d/feat-task/euclid/jk} \\
 & Tangent features $-$ tsLR & \val{ELR/d/tsf-tslr/clf} & \val{ELR/d/tsf-tslr/clf/bs} & \val{ELR/d/tsf-tslr/clf/jk} & \val{ELR/d/tsf-tslr/euclid} & \val{ELR/d/tsf-tslr/euclid/jk} \\
 & CSP features $-$ cspLDA & \val{ELR/d/cspf-csplda/clf} & \val{ELR/d/cspf-csplda/clf/bs} & \val{ELR/d/cspf-csplda/clf/jk} & \val{ELR/d/cspf-csplda/euclid} & \val{ELR/d/cspf-csplda/euclid/jk} \\
\addlinespace
I-LR & Band power & \val{ILR/feat/clf} & \val{ILR/feat/clf/bs} & \val{ILR/feat/clf/jk} & \val{ILR/feat/euclid} & \val{ILR/feat/euclid/jk} \\
 & Realized random projection & \val{ILR/rand/clf} & \val{ILR/rand/clf/bs} & \val{ILR/rand/clf/jk} & \val{ILR/rand/euclid} & \val{ILR/rand/euclid/jk} \\
 & Identity-supervised reference & \val{ILR/idref/clf} & \val{ILR/idref/clf/bs} & \val{ILR/idref/clf/jk} & \val{ILR/idref/euclid} & \val{ILR/idref/euclid/jk} \\
 & Covariance-weighted task score & \val{ILR/task/clf} & \val{ILR/task/clf/bs} & \val{ILR/task/clf/jk} & \val{ILR/task/euclid} & \val{ILR/task/euclid/jk} \\
 & Tangent features & \val{ILR/tsf/clf} & \val{ILR/tsf/clf/bs} & \val{ILR/tsf/clf/jk} & \val{ILR/tsf/euclid} & \val{ILR/tsf/euclid/jk} \\
 & tsLR output & \val{ILR/tslr/clf} & \val{ILR/tslr/clf/bs} & \val{ILR/tslr/clf/jk} & \val{ILR/tslr/euclid} & \val{ILR/tslr/euclid/jk} \\
 & CSP features & \val{ILR/cspf/clf} & \val{ILR/cspf/clf/bs} & \val{ILR/cspf/clf/jk} & \val{ILR/cspf/euclid} & \val{ILR/cspf/euclid/jk} \\
 & cspLDA output & \val{ILR/csplda/clf} & \val{ILR/csplda/clf/bs} & \val{ILR/csplda/clf/jk} & \val{ILR/csplda/euclid} & \val{ILR/csplda/euclid/jk} \\
 & Band power $-$ task score & \val{ILR/d/feat-task/clf} & \val{ILR/d/feat-task/clf/bs} & \val{ILR/d/feat-task/clf/jk} & \val{ILR/d/feat-task/euclid} & \val{ILR/d/feat-task/euclid/jk} \\
 & Tangent features $-$ tsLR & \val{ILR/d/tsf-tslr/clf} & \val{ILR/d/tsf-tslr/clf/bs} & \val{ILR/d/tsf-tslr/clf/jk} & \val{ILR/d/tsf-tslr/euclid} & \val{ILR/d/tsf-tslr/euclid/jk} \\
 & CSP features $-$ cspLDA & \val{ILR/d/cspf-csplda/clf} & \val{ILR/d/cspf-csplda/clf/bs} & \val{ILR/d/cspf-csplda/clf/jk} & \val{ILR/d/cspf-csplda/euclid} & \val{ILR/d/cspf-csplda/euclid/jk} \\
\addlinespace
4C-EX & Band power & \val{CEX/feat/clf} & \val{CEX/feat/clf/bs} & \val{CEX/feat/clf/jk} & \val{CEX/feat/euclid} & \val{CEX/feat/euclid/jk} \\
 & Realized random projection & \val{CEX/rand/clf} & \val{CEX/rand/clf/bs} & \val{CEX/rand/clf/jk} & \val{CEX/rand/euclid} & \val{CEX/rand/euclid/jk} \\
 & Identity-supervised reference & \val{CEX/idref/clf} & \val{CEX/idref/clf/bs} & \val{CEX/idref/clf/jk} & \val{CEX/idref/euclid} & \val{CEX/idref/euclid/jk} \\
 & Covariance-weighted task score & \val{CEX/task/clf} & \val{CEX/task/clf/bs} & \val{CEX/task/clf/jk} & \val{CEX/task/euclid} & \val{CEX/task/euclid/jk} \\
 & Tangent features & \val{CEX/tsf/clf} & \val{CEX/tsf/clf/bs} & \val{CEX/tsf/clf/jk} & \val{CEX/tsf/euclid} & \val{CEX/tsf/euclid/jk} \\
 & tsLR output & \val{CEX/tslr/clf} & \val{CEX/tslr/clf/bs} & \val{CEX/tslr/clf/jk} & \val{CEX/tslr/euclid} & \val{CEX/tslr/euclid/jk} \\
 & Band power $-$ task score & \val{CEX/d/feat-task/clf} & \val{CEX/d/feat-task/clf/bs} & \val{CEX/d/feat-task/clf/jk} & \val{CEX/d/feat-task/euclid} & \val{CEX/d/feat-task/euclid/jk} \\
 & Tangent features $-$ tsLR & \val{CEX/d/tsf-tslr/clf} & \val{CEX/d/tsf-tslr/clf/bs} & \val{CEX/d/tsf-tslr/clf/jk} & \val{CEX/d/tsf-tslr/euclid} & \val{CEX/d/tsf-tslr/euclid/jk} \\
\addlinespace
4C-IM & Band power & \val{CIM/feat/clf} & \val{CIM/feat/clf/bs} & \val{CIM/feat/clf/jk} & \val{CIM/feat/euclid} & \val{CIM/feat/euclid/jk} \\
 & Realized random projection & \val{CIM/rand/clf} & \val{CIM/rand/clf/bs} & \val{CIM/rand/clf/jk} & \val{CIM/rand/euclid} & \val{CIM/rand/euclid/jk} \\
 & Identity-supervised reference & \val{CIM/idref/clf} & \val{CIM/idref/clf/bs} & \val{CIM/idref/clf/jk} & \val{CIM/idref/euclid} & \val{CIM/idref/euclid/jk} \\
 & Covariance-weighted task score & \val{CIM/task/clf} & \val{CIM/task/clf/bs} & \val{CIM/task/clf/jk} & \val{CIM/task/euclid} & \val{CIM/task/euclid/jk} \\
 & Tangent features & \val{CIM/tsf/clf} & \val{CIM/tsf/clf/bs} & \val{CIM/tsf/clf/jk} & \val{CIM/tsf/euclid} & \val{CIM/tsf/euclid/jk} \\
 & tsLR output & \val{CIM/tslr/clf} & \val{CIM/tslr/clf/bs} & \val{CIM/tslr/clf/jk} & \val{CIM/tslr/euclid} & \val{CIM/tslr/euclid/jk} \\
 & Band power $-$ task score & \val{CIM/d/feat-task/clf} & \val{CIM/d/feat-task/clf/bs} & \val{CIM/d/feat-task/clf/jk} & \val{CIM/d/feat-task/euclid} & \val{CIM/d/feat-task/euclid/jk} \\
 & Tangent features $-$ tsLR & \val{CIM/d/tsf-tslr/clf} & \val{CIM/d/tsf-tslr/clf/bs} & \val{CIM/d/tsf-tslr/clf/jk} & \val{CIM/d/tsf-tslr/euclid} & \val{CIM/d/tsf-tslr/euclid/jk} \\

%% file: supp_tables/fam.tex
E-LR & G (1,000) & task & \val{ELR/fam/G/clf/q025}--\val{ELR/fam/G/clf/q975} & \val{ELR/fam/G/clf/pct} & \val{ELR/fam/G/clf/minus} [\val{ELR/fam/G/clf/minus/jk}] & \val{ELR/fam/G/euclid/q025}--\val{ELR/fam/G/euclid/q975} & \val{ELR/fam/G/euclid/pct} & \val{ELR/fam/G/icc} \\
 & W (1,000) & task & \val{ELR/fam/W/clf/q025}--\val{ELR/fam/W/clf/q975} & \val{ELR/fam/W/clf/pct} & \val{ELR/fam/W/clf/minus} [\val{ELR/fam/W/clf/minus/jk}] & \val{ELR/fam/W/euclid/q025}--\val{ELR/fam/W/euclid/q975} & \val{ELR/fam/W/euclid/pct} & \val{ELR/fam/W/icc} \\
 & S (100) & task & \val{ELR/fam/S/clf/q025}--\val{ELR/fam/S/clf/q975} & \val{ELR/fam/S/clf/pct} & \val{ELR/fam/S/clf/minus} [\val{ELR/fam/S/clf/minus/jk}] & \val{ELR/fam/S/euclid/q025}--\val{ELR/fam/S/euclid/q975} & \val{ELR/fam/S/euclid/pct} & \val{ELR/fam/S/icc} \\
 & S$_{\mathrm{ts}}$ (20) & tsLR & \val{ELR/fam/Sts/clf/q025}--\val{ELR/fam/Sts/clf/q975} & \val{ELR/fam/Sts/clf/pct} & \val{ELR/fam/Sts/clf/minus} [\val{ELR/fam/Sts/clf/minus/jk}] & \val{ELR/fam/Sts/euclid/q025}--\val{ELR/fam/Sts/euclid/q975} & \val{ELR/fam/Sts/euclid/pct} & -- \\
 & S$_{\mathrm{csp}}$ (20) & cspLDA & \val{ELR/fam/Scsp/clf/q025}--\val{ELR/fam/Scsp/clf/q975} & \val{ELR/fam/Scsp/clf/pct} & \val{ELR/fam/Scsp/clf/minus} [\val{ELR/fam/Scsp/clf/minus/jk}] & \val{ELR/fam/Scsp/euclid/q025}--\val{ELR/fam/Scsp/euclid/q975} & \val{ELR/fam/Scsp/euclid/pct} & -- \\
\addlinespace
I-LR & G (1,000) & task & \val{ILR/fam/G/clf/q025}--\val{ILR/fam/G/clf/q975} & \val{ILR/fam/G/clf/pct} & \val{ILR/fam/G/clf/minus} [\val{ILR/fam/G/clf/minus/jk}] & \val{ILR/fam/G/euclid/q025}--\val{ILR/fam/G/euclid/q975} & \val{ILR/fam/G/euclid/pct} & \val{ILR/fam/G/icc} \\
 & W (1,000) & task & \val{ILR/fam/W/clf/q025}--\val{ILR/fam/W/clf/q975} & \val{ILR/fam/W/clf/pct} & \val{ILR/fam/W/clf/minus} [\val{ILR/fam/W/clf/minus/jk}] & \val{ILR/fam/W/euclid/q025}--\val{ILR/fam/W/euclid/q975} & \val{ILR/fam/W/euclid/pct} & \val{ILR/fam/W/icc} \\
 & S (100) & task & \val{ILR/fam/S/clf/q025}--\val{ILR/fam/S/clf/q975} & \val{ILR/fam/S/clf/pct} & \val{ILR/fam/S/clf/minus} [\val{ILR/fam/S/clf/minus/jk}] & \val{ILR/fam/S/euclid/q025}--\val{ILR/fam/S/euclid/q975} & \val{ILR/fam/S/euclid/pct} & \val{ILR/fam/S/icc} \\
 & S$_{\mathrm{ts}}$ (20) & tsLR & \val{ILR/fam/Sts/clf/q025}--\val{ILR/fam/Sts/clf/q975} & \val{ILR/fam/Sts/clf/pct} & \val{ILR/fam/Sts/clf/minus} [\val{ILR/fam/Sts/clf/minus/jk}] & \val{ILR/fam/Sts/euclid/q025}--\val{ILR/fam/Sts/euclid/q975} & \val{ILR/fam/Sts/euclid/pct} & -- \\
 & S$_{\mathrm{csp}}$ (20) & cspLDA & \val{ILR/fam/Scsp/clf/q025}--\val{ILR/fam/Scsp/clf/q975} & \val{ILR/fam/Scsp/clf/pct} & \val{ILR/fam/Scsp/clf/minus} [\val{ILR/fam/Scsp/clf/minus/jk}] & \val{ILR/fam/Scsp/euclid/q025}--\val{ILR/fam/Scsp/euclid/q975} & \val{ILR/fam/Scsp/euclid/pct} & -- \\
\addlinespace
4C-EX & G (1,000) & task & \val{CEX/fam/G/clf/q025}--\val{CEX/fam/G/clf/q975} & \val{CEX/fam/G/clf/pct} & \val{CEX/fam/G/clf/minus} [\val{CEX/fam/G/clf/minus/jk}] & \val{CEX/fam/G/euclid/q025}--\val{CEX/fam/G/euclid/q975} & \val{CEX/fam/G/euclid/pct} & \val{CEX/fam/G/icc} \\
 & W (1,000) & task & \val{CEX/fam/W/clf/q025}--\val{CEX/fam/W/clf/q975} & \val{CEX/fam/W/clf/pct} & \val{CEX/fam/W/clf/minus} [\val{CEX/fam/W/clf/minus/jk}] & \val{CEX/fam/W/euclid/q025}--\val{CEX/fam/W/euclid/q975} & \val{CEX/fam/W/euclid/pct} & \val{CEX/fam/W/icc} \\
 & S (100) & task & \val{CEX/fam/S/clf/q025}--\val{CEX/fam/S/clf/q975} & \val{CEX/fam/S/clf/pct} & \val{CEX/fam/S/clf/minus} [\val{CEX/fam/S/clf/minus/jk}] & \val{CEX/fam/S/euclid/q025}--\val{CEX/fam/S/euclid/q975} & \val{CEX/fam/S/euclid/pct} & \val{CEX/fam/S/icc} \\
 & S$_{\mathrm{ts}}$ (20) & tsLR & \val{CEX/fam/Sts/clf/q025}--\val{CEX/fam/Sts/clf/q975} & \val{CEX/fam/Sts/clf/pct} & \val{CEX/fam/Sts/clf/minus} [\val{CEX/fam/Sts/clf/minus/jk}] & \val{CEX/fam/Sts/euclid/q025}--\val{CEX/fam/Sts/euclid/q975} & \val{CEX/fam/Sts/euclid/pct} & -- \\
\addlinespace
4C-IM & G (1,000) & task & \val{CIM/fam/G/clf/q025}--\val{CIM/fam/G/clf/q975} & \val{CIM/fam/G/clf/pct} & \val{CIM/fam/G/clf/minus} [\val{CIM/fam/G/clf/minus/jk}] & \val{CIM/fam/G/euclid/q025}--\val{CIM/fam/G/euclid/q975} & \val{CIM/fam/G/euclid/pct} & \val{CIM/fam/G/icc} \\
 & W (1,000) & task & \val{CIM/fam/W/clf/q025}--\val{CIM/fam/W/clf/q975} & \val{CIM/fam/W/clf/pct} & \val{CIM/fam/W/clf/minus} [\val{CIM/fam/W/clf/minus/jk}] & \val{CIM/fam/W/euclid/q025}--\val{CIM/fam/W/euclid/q975} & \val{CIM/fam/W/euclid/pct} & \val{CIM/fam/W/icc} \\
 & S (100) & task & \val{CIM/fam/S/clf/q025}--\val{CIM/fam/S/clf/q975} & \val{CIM/fam/S/clf/pct} & \val{CIM/fam/S/clf/minus} [\val{CIM/fam/S/clf/minus/jk}] & \val{CIM/fam/S/euclid/q025}--\val{CIM/fam/S/euclid/q975} & \val{CIM/fam/S/euclid/pct} & \val{CIM/fam/S/icc} \\
 & S$_{\mathrm{ts}}$ (20) & tsLR & \val{CIM/fam/Sts/clf/q025}--\val{CIM/fam/Sts/clf/q975} & \val{CIM/fam/Sts/clf/pct} & \val{CIM/fam/Sts/clf/minus} [\val{CIM/fam/Sts/clf/minus/jk}] & \val{CIM/fam/Sts/euclid/q025}--\val{CIM/fam/Sts/euclid/q975} & \val{CIM/fam/Sts/euclid/pct} & -- \\
\addlinespace
OpenBMI & G (1,000) & task & \val{OLR/fam/G/clf/q025}--\val{OLR/fam/G/clf/q975} & \val{OLR/fam/G/clf/pct} & \val{OLR/fam/G/clf/minus} [\val{OLR/fam/G/clf/minus/jk}] & \val{OLR/fam/G/euclid/q025}--\val{OLR/fam/G/euclid/q975} & \val{OLR/fam/G/euclid/pct} & \val{OLR/fam/G/icc} \\
 & W (1,000) & task & \val{OLR/fam/W/clf/q025}--\val{OLR/fam/W/clf/q975} & \val{OLR/fam/W/clf/pct} & \val{OLR/fam/W/clf/minus} [\val{OLR/fam/W/clf/minus/jk}] & \val{OLR/fam/W/euclid/q025}--\val{OLR/fam/W/euclid/q975} & \val{OLR/fam/W/euclid/pct} & \val{OLR/fam/W/icc} \\
 & S (100) & task & \val{OLR/fam/S/clf/q025}--\val{OLR/fam/S/clf/q975} & \val{OLR/fam/S/clf/pct} & \val{OLR/fam/S/clf/minus} [\val{OLR/fam/S/clf/minus/jk}] & \val{OLR/fam/S/euclid/q025}--\val{OLR/fam/S/euclid/q975} & \val{OLR/fam/S/euclid/pct} & \val{OLR/fam/S/icc} \\
 & S$_{\mathrm{ts}}$ (20) & tsLR & \val{OLR/fam/Sts/clf/q025}--\val{OLR/fam/Sts/clf/q975} & \val{OLR/fam/Sts/clf/pct} & \val{OLR/fam/Sts/clf/minus} [\val{OLR/fam/Sts/clf/minus/jk}] & \val{OLR/fam/Sts/euclid/q025}--\val{OLR/fam/Sts/euclid/q975} & \val{OLR/fam/Sts/euclid/pct} & -- \\
\addlinespace
OpenBMI-54 & G (1,000) & task & \val{OAL/fam/G/clf/q025}--\val{OAL/fam/G/clf/q975} & \val{OAL/fam/G/clf/pct} & \val{OAL/fam/G/clf/minus} [\val{OAL/fam/G/clf/minus/jk}] & \val{OAL/fam/G/euclid/q025}--\val{OAL/fam/G/euclid/q975} & \val{OAL/fam/G/euclid/pct} & \val{OAL/fam/G/icc} \\
 & W (1,000) & task & \val{OAL/fam/W/clf/q025}--\val{OAL/fam/W/clf/q975} & \val{OAL/fam/W/clf/pct} & \val{OAL/fam/W/clf/minus} [\val{OAL/fam/W/clf/minus/jk}] & \val{OAL/fam/W/euclid/q025}--\val{OAL/fam/W/euclid/q975} & \val{OAL/fam/W/euclid/pct} & \val{OAL/fam/W/icc} \\
 & S (100) & task & \val{OAL/fam/S/clf/q025}--\val{OAL/fam/S/clf/q975} & \val{OAL/fam/S/clf/pct} & \val{OAL/fam/S/clf/minus} [\val{OAL/fam/S/clf/minus/jk}] & \val{OAL/fam/S/euclid/q025}--\val{OAL/fam/S/euclid/q975} & \val{OAL/fam/S/euclid/pct} & \val{OAL/fam/S/icc} \\
 & S$_{\mathrm{ts}}$ (20) & tsLR & \val{OAL/fam/Sts/clf/q025}--\val{OAL/fam/Sts/clf/q975} & \val{OAL/fam/Sts/clf/pct} & \val{OAL/fam/Sts/clf/minus} [\val{OAL/fam/Sts/clf/minus/jk}] & \val{OAL/fam/Sts/euclid/q025}--\val{OAL/fam/Sts/euclid/q975} & \val{OAL/fam/Sts/euclid/pct} & -- \\
\addlinespace
M3CV & G (1,000) & task & \val{MLR/fam/G/clf/q025}--\val{MLR/fam/G/clf/q975} & \val{MLR/fam/G/clf/pct} & \val{MLR/fam/G/clf/minus} [\val{MLR/fam/G/clf/minus/jk}] & \val{MLR/fam/G/euclid/q025}--\val{MLR/fam/G/euclid/q975} & \val{MLR/fam/G/euclid/pct} & \val{MLR/fam/G/icc} \\
 & W (1,000) & task & \val{MLR/fam/W/clf/q025}--\val{MLR/fam/W/clf/q975} & \val{MLR/fam/W/clf/pct} & \val{MLR/fam/W/clf/minus} [\val{MLR/fam/W/clf/minus/jk}] & \val{MLR/fam/W/euclid/q025}--\val{MLR/fam/W/euclid/q975} & \val{MLR/fam/W/euclid/pct} & \val{MLR/fam/W/icc} \\
 & S (100) & task & \val{MLR/fam/S/clf/q025}--\val{MLR/fam/S/clf/q975} & \val{MLR/fam/S/clf/pct} & \val{MLR/fam/S/clf/minus} [\val{MLR/fam/S/clf/minus/jk}] & \val{MLR/fam/S/euclid/q025}--\val{MLR/fam/S/euclid/q975} & \val{MLR/fam/S/euclid/pct} & \val{MLR/fam/S/icc} \\
 & S$_{\mathrm{ts}}$ (20) & tsLR & \val{MLR/fam/Sts/clf/q025}--\val{MLR/fam/Sts/clf/q975} & \val{MLR/fam/Sts/clf/pct} & \val{MLR/fam/Sts/clf/minus} [\val{MLR/fam/Sts/clf/minus/jk}] & \val{MLR/fam/Sts/euclid/q025}--\val{MLR/fam/Sts/euclid/q975} & \val{MLR/fam/Sts/euclid/pct} & -- \\
\addlinespace
M3CV 3-class & G (1,000) & task & \val{MTC/fam/G/clf/q025}--\val{MTC/fam/G/clf/q975} & \val{MTC/fam/G/clf/pct} & \val{MTC/fam/G/clf/minus} [\val{MTC/fam/G/clf/minus/jk}] & \val{MTC/fam/G/euclid/q025}--\val{MTC/fam/G/euclid/q975} & \val{MTC/fam/G/euclid/pct} & \val{MTC/fam/G/icc} \\
 & W (1,000) & task & \val{MTC/fam/W/clf/q025}--\val{MTC/fam/W/clf/q975} & \val{MTC/fam/W/clf/pct} & \val{MTC/fam/W/clf/minus} [\val{MTC/fam/W/clf/minus/jk}] & \val{MTC/fam/W/euclid/q025}--\val{MTC/fam/W/euclid/q975} & \val{MTC/fam/W/euclid/pct} & \val{MTC/fam/W/icc} \\
 & S (100) & task & \val{MTC/fam/S/clf/q025}--\val{MTC/fam/S/clf/q975} & \val{MTC/fam/S/clf/pct} & \val{MTC/fam/S/clf/minus} [\val{MTC/fam/S/clf/minus/jk}] & \val{MTC/fam/S/euclid/q025}--\val{MTC/fam/S/euclid/q975} & \val{MTC/fam/S/euclid/pct} & \val{MTC/fam/S/icc} \\
 & S$_{\mathrm{ts}}$ (20) & tsLR & \val{MTC/fam/Sts/clf/q025}--\val{MTC/fam/Sts/clf/q975} & \val{MTC/fam/Sts/clf/pct} & \val{MTC/fam/Sts/clf/minus} [\val{MTC/fam/Sts/clf/minus/jk}] & \val{MTC/fam/Sts/euclid/q025}--\val{MTC/fam/Sts/euclid/q975} & \val{MTC/fam/Sts/euclid/pct} & -- \\

%% file: supp_tables/icc.tex
E-LR & \val{ELR/icc/feat} & \val{ELR/icc/rand} & \val{ELR/icc/idref} & \val{ELR/icc/task} & \val{ELR/icc/tsf} & \val{ELR/icc/tslr} & \val{ELR/tr/G} & \val{ELR/tr/W} & \val{ELR/tr/task} & \val{ELR/rho/min}--\val{ELR/rho/max} \\
I-LR & \val{ILR/icc/feat} & \val{ILR/icc/rand} & \val{ILR/icc/idref} & \val{ILR/icc/task} & \val{ILR/icc/tsf} & \val{ILR/icc/tslr} & \val{ILR/tr/G} & \val{ILR/tr/W} & \val{ILR/tr/task} & \val{ILR/rho/min}--\val{ILR/rho/max} \\
4C-EX & \val{CEX/icc/feat} & \val{CEX/icc/rand} & \val{CEX/icc/idref} & \val{CEX/icc/task} & \val{CEX/icc/tsf} & \val{CEX/icc/tslr} & \val{CEX/tr/G} & \val{CEX/tr/W} & \val{CEX/tr/task} & \val{CEX/rho/min}--\val{CEX/rho/max} \\
4C-IM & \val{CIM/icc/feat} & \val{CIM/icc/rand} & \val{CIM/icc/idref} & \val{CIM/icc/task} & \val{CIM/icc/tsf} & \val{CIM/icc/tslr} & \val{CIM/tr/G} & \val{CIM/tr/W} & \val{CIM/tr/task} & \val{CIM/rho/min}--\val{CIM/rho/max} \\
OpenBMI & \val{OLR/icc/feat} & -- & \val{OLR/icc/idref} & \val{OLR/icc/task} & \val{OLR/icc/tsf} & \val{OLR/icc/tslr} & \val{OLR/tr/G} & \val{OLR/tr/W} & \val{OLR/tr/task} & \val{OLR/rho/min}--\val{OLR/rho/max} \\
M3CV & \val{MLR/icc/feat} & -- & \val{MLR/icc/idref} & \val{MLR/icc/task} & \val{MLR/icc/tsf} & \val{MLR/icc/tslr} & \val{MLR/tr/G} & \val{MLR/tr/W} & \val{MLR/tr/task} & \val{MLR/rho/min}--\val{MLR/rho/max} \\

%% file: supp_tables/shrink.tex
E-LR & 0.01 & \val{ELR/sh/a0.01/icc} & \val{ELR/sh/a0.01/auc} [\val{ELR/sh/a0.01/auc/jk}] & \val{ELR/sh/a0.01/minus} [\val{ELR/sh/a0.01/minus/jk}] & \val{ELR/sh/a0.01/ba/all} \\
 & 0.03 & \val{ELR/sh/a0.03/icc} & \val{ELR/sh/a0.03/auc} [\val{ELR/sh/a0.03/auc/jk}] & \val{ELR/sh/a0.03/minus} [\val{ELR/sh/a0.03/minus/jk}] & \val{ELR/sh/a0.03/ba/all} \\
 & 0.1 & \val{ELR/sh/a0.1/icc} & \val{ELR/sh/a0.1/auc} [\val{ELR/sh/a0.1/auc/jk}] & \val{ELR/sh/a0.1/minus} [\val{ELR/sh/a0.1/minus/jk}] & \val{ELR/sh/a0.1/ba/all} \\
 & 0.3 & \val{ELR/sh/a0.3/icc} & \val{ELR/sh/a0.3/auc} [\val{ELR/sh/a0.3/auc/jk}] & \val{ELR/sh/a0.3/minus} [\val{ELR/sh/a0.3/minus/jk}] & \val{ELR/sh/a0.3/ba/all} \\
 & 0.6 & \val{ELR/sh/a0.6/icc} & \val{ELR/sh/a0.6/auc} [\val{ELR/sh/a0.6/auc/jk}] & \val{ELR/sh/a0.6/minus} [\val{ELR/sh/a0.6/minus/jk}] & \val{ELR/sh/a0.6/ba/all} \\
 & 0.9 & \val{ELR/sh/a0.9/icc} & \val{ELR/sh/a0.9/auc} [\val{ELR/sh/a0.9/auc/jk}] & \val{ELR/sh/a0.9/minus} [\val{ELR/sh/a0.9/minus/jk}] & \val{ELR/sh/a0.9/ba/all} \\
 & 1 & \val{ELR/sh/a1/icc} & \val{ELR/sh/a1/auc} [\val{ELR/sh/a1/auc/jk}] & \val{ELR/sh/a1/minus} [\val{ELR/sh/a1/minus/jk}] & \val{ELR/sh/a1/ba/all} \\
 & task score & \val{ELR/sh/ref/icc} & \val{ELR/sh/ref/auc} [\val{ELR/sh/ref/auc/jk}] & -- & \val{ELR/sh/ref/ba/all} \\
\addlinespace
4C-EX & 0.01 & \val{CEX/sh/a0.01/icc} & \val{CEX/sh/a0.01/auc} [\val{CEX/sh/a0.01/auc/jk}] & \val{CEX/sh/a0.01/minus} [\val{CEX/sh/a0.01/minus/jk}] & \val{CEX/sh/a0.01/ba/all} \\
 & 0.03 & \val{CEX/sh/a0.03/icc} & \val{CEX/sh/a0.03/auc} [\val{CEX/sh/a0.03/auc/jk}] & \val{CEX/sh/a0.03/minus} [\val{CEX/sh/a0.03/minus/jk}] & \val{CEX/sh/a0.03/ba/all} \\
 & 0.1 & \val{CEX/sh/a0.1/icc} & \val{CEX/sh/a0.1/auc} [\val{CEX/sh/a0.1/auc/jk}] & \val{CEX/sh/a0.1/minus} [\val{CEX/sh/a0.1/minus/jk}] & \val{CEX/sh/a0.1/ba/all} \\
 & 0.3 & \val{CEX/sh/a0.3/icc} & \val{CEX/sh/a0.3/auc} [\val{CEX/sh/a0.3/auc/jk}] & \val{CEX/sh/a0.3/minus} [\val{CEX/sh/a0.3/minus/jk}] & \val{CEX/sh/a0.3/ba/all} \\
 & 0.6 & \val{CEX/sh/a0.6/icc} & \val{CEX/sh/a0.6/auc} [\val{CEX/sh/a0.6/auc/jk}] & \val{CEX/sh/a0.6/minus} [\val{CEX/sh/a0.6/minus/jk}] & \val{CEX/sh/a0.6/ba/all} \\
 & 0.9 & \val{CEX/sh/a0.9/icc} & \val{CEX/sh/a0.9/auc} [\val{CEX/sh/a0.9/auc/jk}] & \val{CEX/sh/a0.9/minus} [\val{CEX/sh/a0.9/minus/jk}] & \val{CEX/sh/a0.9/ba/all} \\
 & 1 & \val{CEX/sh/a1/icc} & \val{CEX/sh/a1/auc} [\val{CEX/sh/a1/auc/jk}] & \val{CEX/sh/a1/minus} [\val{CEX/sh/a1/minus/jk}] & \val{CEX/sh/a1/ba/all} \\
 & task score & \val{CEX/sh/ref/icc} & \val{CEX/sh/ref/auc} [\val{CEX/sh/ref/auc/jk}] & -- & \val{CEX/sh/ref/ba/all} \\
\addlinespace
OpenBMI & 0.01 & \val{OLR/sh/a0.01/icc} & \val{OLR/sh/a0.01/auc} [\val{OLR/sh/a0.01/auc/jk}] & \val{OLR/sh/a0.01/minus} [\val{OLR/sh/a0.01/minus/jk}] & \val{OLR/sh/a0.01/ba/day2} \\
 & 0.03 & \val{OLR/sh/a0.03/icc} & \val{OLR/sh/a0.03/auc} [\val{OLR/sh/a0.03/auc/jk}] & \val{OLR/sh/a0.03/minus} [\val{OLR/sh/a0.03/minus/jk}] & \val{OLR/sh/a0.03/ba/day2} \\
 & 0.1 & \val{OLR/sh/a0.1/icc} & \val{OLR/sh/a0.1/auc} [\val{OLR/sh/a0.1/auc/jk}] & \val{OLR/sh/a0.1/minus} [\val{OLR/sh/a0.1/minus/jk}] & \val{OLR/sh/a0.1/ba/day2} \\
 & 0.3 & \val{OLR/sh/a0.3/icc} & \val{OLR/sh/a0.3/auc} [\val{OLR/sh/a0.3/auc/jk}] & \val{OLR/sh/a0.3/minus} [\val{OLR/sh/a0.3/minus/jk}] & \val{OLR/sh/a0.3/ba/day2} \\
 & 0.6 & \val{OLR/sh/a0.6/icc} & \val{OLR/sh/a0.6/auc} [\val{OLR/sh/a0.6/auc/jk}] & \val{OLR/sh/a0.6/minus} [\val{OLR/sh/a0.6/minus/jk}] & \val{OLR/sh/a0.6/ba/day2} \\
 & 0.9 & \val{OLR/sh/a0.9/icc} & \val{OLR/sh/a0.9/auc} [\val{OLR/sh/a0.9/auc/jk}] & \val{OLR/sh/a0.9/minus} [\val{OLR/sh/a0.9/minus/jk}] & \val{OLR/sh/a0.9/ba/day2} \\
 & 1 & \val{OLR/sh/a1/icc} & \val{OLR/sh/a1/auc} [\val{OLR/sh/a1/auc/jk}] & \val{OLR/sh/a1/minus} [\val{OLR/sh/a1/minus/jk}] & \val{OLR/sh/a1/ba/day2} \\
 & task score & \val{OLR/sh/ref/icc} & \val{OLR/sh/ref/auc} [\val{OLR/sh/ref/auc/jk}] & -- & \val{OLR/sh/ref/ba/day2} \\
\addlinespace
M3CV & 0.01 & \val{MLR/sh/a0.01/icc} & \val{MLR/sh/a0.01/auc} [\val{MLR/sh/a0.01/auc/jk}] & \val{MLR/sh/a0.01/minus} [\val{MLR/sh/a0.01/minus/jk}] & \val{MLR/sh/a0.01/ba/day2} \\
 & 0.03 & \val{MLR/sh/a0.03/icc} & \val{MLR/sh/a0.03/auc} [\val{MLR/sh/a0.03/auc/jk}] & \val{MLR/sh/a0.03/minus} [\val{MLR/sh/a0.03/minus/jk}] & \val{MLR/sh/a0.03/ba/day2} \\
 & 0.1 & \val{MLR/sh/a0.1/icc} & \val{MLR/sh/a0.1/auc} [\val{MLR/sh/a0.1/auc/jk}] & \val{MLR/sh/a0.1/minus} [\val{MLR/sh/a0.1/minus/jk}] & \val{MLR/sh/a0.1/ba/day2} \\
 & 0.3 & \val{MLR/sh/a0.3/icc} & \val{MLR/sh/a0.3/auc} [\val{MLR/sh/a0.3/auc/jk}] & \val{MLR/sh/a0.3/minus} [\val{MLR/sh/a0.3/minus/jk}] & \val{MLR/sh/a0.3/ba/day2} \\
 & 0.6 & \val{MLR/sh/a0.6/icc} & \val{MLR/sh/a0.6/auc} [\val{MLR/sh/a0.6/auc/jk}] & \val{MLR/sh/a0.6/minus} [\val{MLR/sh/a0.6/minus/jk}] & \val{MLR/sh/a0.6/ba/day2} \\
 & 0.9 & \val{MLR/sh/a0.9/icc} & \val{MLR/sh/a0.9/auc} [\val{MLR/sh/a0.9/auc/jk}] & \val{MLR/sh/a0.9/minus} [\val{MLR/sh/a0.9/minus/jk}] & \val{MLR/sh/a0.9/ba/day2} \\
 & 1 & \val{MLR/sh/a1/icc} & \val{MLR/sh/a1/auc} [\val{MLR/sh/a1/auc/jk}] & \val{MLR/sh/a1/minus} [\val{MLR/sh/a1/minus/jk}] & \val{MLR/sh/a1/ba/day2} \\
 & task score & \val{MLR/sh/ref/icc} & \val{MLR/sh/ref/auc} [\val{MLR/sh/ref/auc/jk}] & -- & \val{MLR/sh/ref/ba/day2} \\

%% file: supp_tables/std.tex
E-LR & Band power & \val{ELR/std/feat/eer} & \val{ELR/std/feat/tar} & \val{ELR/std/feat/dsys} & \val{ELR/agg/k1/feat} & \val{ELR/agg/k3/feat} & \val{ELR/agg/k5/feat} \\
 & Realized random & \val{ELR/std/rand/eer} & \val{ELR/std/rand/tar} & \val{ELR/std/rand/dsys} & \val{ELR/agg/k1/rand} & \val{ELR/agg/k3/rand} & \val{ELR/agg/k5/rand} \\
 & Median G member & \val{ELR/std/gmed/eer} & \val{ELR/std/gmed/tar} & \val{ELR/std/gmed/dsys} & -- & -- & -- \\
 & Task score & \val{ELR/std/task/eer} & \val{ELR/std/task/tar} & \val{ELR/std/task/dsys} & \val{ELR/agg/k1/task} & \val{ELR/agg/k3/task} & \val{ELR/agg/k5/task} \\
\addlinespace
I-LR & Band power & \val{ILR/std/feat/eer} & \val{ILR/std/feat/tar} & \val{ILR/std/feat/dsys} & -- & -- & -- \\
 & Realized random & \val{ILR/std/rand/eer} & \val{ILR/std/rand/tar} & \val{ILR/std/rand/dsys} & -- & -- & -- \\
 & Median G member & \val{ILR/std/gmed/eer} & \val{ILR/std/gmed/tar} & \val{ILR/std/gmed/dsys} & -- & -- & -- \\
 & Task score & \val{ILR/std/task/eer} & \val{ILR/std/task/tar} & \val{ILR/std/task/dsys} & -- & -- & -- \\
\addlinespace
4C-EX & Band power & \val{CEX/std/feat/eer} & \val{CEX/std/feat/tar} & \val{CEX/std/feat/dsys} & \val{CEX/agg/k1/feat} & \val{CEX/agg/k3/feat} & \val{CEX/agg/k5/feat} \\
 & Realized random & \val{CEX/std/rand/eer} & \val{CEX/std/rand/tar} & \val{CEX/std/rand/dsys} & \val{CEX/agg/k1/rand} & \val{CEX/agg/k3/rand} & \val{CEX/agg/k5/rand} \\
 & Median G member & \val{CEX/std/gmed/eer} & \val{CEX/std/gmed/tar} & \val{CEX/std/gmed/dsys} & -- & -- & -- \\
 & Task score & \val{CEX/std/task/eer} & \val{CEX/std/task/tar} & \val{CEX/std/task/dsys} & \val{CEX/agg/k1/task} & \val{CEX/agg/k3/task} & \val{CEX/agg/k5/task} \\
\addlinespace
4C-IM & Band power & \val{CIM/std/feat/eer} & \val{CIM/std/feat/tar} & \val{CIM/std/feat/dsys} & -- & -- & -- \\
 & Realized random & \val{CIM/std/rand/eer} & \val{CIM/std/rand/tar} & \val{CIM/std/rand/dsys} & -- & -- & -- \\
 & Median G member & \val{CIM/std/gmed/eer} & \val{CIM/std/gmed/tar} & \val{CIM/std/gmed/dsys} & -- & -- & -- \\
 & Task score & \val{CIM/std/task/eer} & \val{CIM/std/task/tar} & \val{CIM/std/task/dsys} & -- & -- & -- \\
\addlinespace
OpenBMI & Band power & \val{OLR/std/feat/eer} & \val{OLR/std/feat/tar} & \val{OLR/std/feat/dsys} & \val{OLR/agg/k1/feat} & \val{OLR/agg/k3/feat} & \val{OLR/agg/k5/feat} \\
 & Median G member & \val{OLR/std/gmed/eer} & \val{OLR/std/gmed/tar} & \val{OLR/std/gmed/dsys} & -- & -- & -- \\
 & Task score & \val{OLR/std/task/eer} & \val{OLR/std/task/tar} & \val{OLR/std/task/dsys} & \val{OLR/agg/k1/task} & \val{OLR/agg/k3/task} & \val{OLR/agg/k5/task} \\
 & tsLR output & \val{OLR/std/tslr/eer} & \val{OLR/std/tslr/tar} & \val{OLR/std/tslr/dsys} & \val{OLR/agg/k1/tslr} & \val{OLR/agg/k3/tslr} & \val{OLR/agg/k5/tslr} \\
\addlinespace
OpenBMI-54 & Band power & \val{OAL/std/feat/eer} & \val{OAL/std/feat/tar} & \val{OAL/std/feat/dsys} & \val{OAL/agg/k1/feat} & \val{OAL/agg/k3/feat} & \val{OAL/agg/k5/feat} \\
 & Median G member & \val{OAL/std/gmed/eer} & \val{OAL/std/gmed/tar} & \val{OAL/std/gmed/dsys} & -- & -- & -- \\
 & Task score & \val{OAL/std/task/eer} & \val{OAL/std/task/tar} & \val{OAL/std/task/dsys} & \val{OAL/agg/k1/task} & \val{OAL/agg/k3/task} & \val{OAL/agg/k5/task} \\
 & tsLR output & \val{OAL/std/tslr/eer} & \val{OAL/std/tslr/tar} & \val{OAL/std/tslr/dsys} & \val{OAL/agg/k1/tslr} & \val{OAL/agg/k3/tslr} & \val{OAL/agg/k5/tslr} \\
\addlinespace
M3CV & Band power & \val{MLR/std/feat/eer} & \val{MLR/std/feat/tar} & \val{MLR/std/feat/dsys} & \val{MLR/agg/k1/feat} & \val{MLR/agg/k3/feat} & \val{MLR/agg/k5/feat} \\
 & Median G member & \val{MLR/std/gmed/eer} & \val{MLR/std/gmed/tar} & \val{MLR/std/gmed/dsys} & -- & -- & -- \\
 & Task score & \val{MLR/std/task/eer} & \val{MLR/std/task/tar} & \val{MLR/std/task/dsys} & \val{MLR/agg/k1/task} & \val{MLR/agg/k3/task} & \val{MLR/agg/k5/task} \\
 & tsLR output & \val{MLR/std/tslr/eer} & \val{MLR/std/tslr/tar} & \val{MLR/std/tslr/dsys} & \val{MLR/agg/k1/tslr} & \val{MLR/agg/k3/tslr} & \val{MLR/agg/k5/tslr} \\

%% file: supp_tables/open.tex
E-LR & Band power & 1 & \val{ELR/open/feat/far1/far_observed} & \val{ELR/open/feat/far1/tar} & \val{ELR/open/feat/far1/dir} [\val{ELR/open/feat/far1/dir/bs}] & \val{ELR/open/feat/far1/fpir} & \val{ELR/open/feat/far1/ppvA} & \val{ELR/open/feat/far1/ppvB} & \val{ELR/open/feat/rank} [\val{ELR/open/feat/rank/bs}] \\
 &  & 5 & \val{ELR/open/feat/far5/far_observed} & \val{ELR/open/feat/far5/tar} & \val{ELR/open/feat/far5/dir} [\val{ELR/open/feat/far5/dir/bs}] & \val{ELR/open/feat/far5/fpir} & \val{ELR/open/feat/far5/ppvA} & \val{ELR/open/feat/far5/ppvB} &  \\
 & Random (new draw per fold) & 1 & \val{ELR/open/rand/far1/far_observed} & \val{ELR/open/rand/far1/tar} & \val{ELR/open/rand/far1/dir} [\val{ELR/open/rand/far1/dir/bs}] & \val{ELR/open/rand/far1/fpir} & \val{ELR/open/rand/far1/ppvA} & \val{ELR/open/rand/far1/ppvB} & \val{ELR/open/rand/rank} [\val{ELR/open/rand/rank/bs}] \\
 &  & 5 & \val{ELR/open/rand/far5/far_observed} & \val{ELR/open/rand/far5/tar} & \val{ELR/open/rand/far5/dir} [\val{ELR/open/rand/far5/dir/bs}] & \val{ELR/open/rand/far5/fpir} & \val{ELR/open/rand/far5/ppvA} & \val{ELR/open/rand/far5/ppvB} &  \\
 & Task score & 1 & \val{ELR/open/task/far1/far_observed} & \val{ELR/open/task/far1/tar} & \val{ELR/open/task/far1/dir} [\val{ELR/open/task/far1/dir/bs}] & \val{ELR/open/task/far1/fpir} & \val{ELR/open/task/far1/ppvA} & \val{ELR/open/task/far1/ppvB} & \val{ELR/open/task/rank} [\val{ELR/open/task/rank/bs}] \\
 &  & 5 & \val{ELR/open/task/far5/far_observed} & \val{ELR/open/task/far5/tar} & \val{ELR/open/task/far5/dir} [\val{ELR/open/task/far5/dir/bs}] & \val{ELR/open/task/far5/fpir} & \val{ELR/open/task/far5/ppvA} & \val{ELR/open/task/far5/ppvB} &  \\
\addlinespace
4C-EX & Band power & 1 & \val{CEX/open/feat/far1/far_observed} & \val{CEX/open/feat/far1/tar} & \val{CEX/open/feat/far1/dir} [\val{CEX/open/feat/far1/dir/bs}] & \val{CEX/open/feat/far1/fpir} & \val{CEX/open/feat/far1/ppvA} & \val{CEX/open/feat/far1/ppvB} & \val{CEX/open/feat/rank} [\val{CEX/open/feat/rank/bs}] \\
 &  & 5 & \val{CEX/open/feat/far5/far_observed} & \val{CEX/open/feat/far5/tar} & \val{CEX/open/feat/far5/dir} [\val{CEX/open/feat/far5/dir/bs}] & \val{CEX/open/feat/far5/fpir} & \val{CEX/open/feat/far5/ppvA} & \val{CEX/open/feat/far5/ppvB} &  \\
 & Random (new draw per fold) & 1 & \val{CEX/open/rand/far1/far_observed} & \val{CEX/open/rand/far1/tar} & \val{CEX/open/rand/far1/dir} [\val{CEX/open/rand/far1/dir/bs}] & \val{CEX/open/rand/far1/fpir} & \val{CEX/open/rand/far1/ppvA} & \val{CEX/open/rand/far1/ppvB} & \val{CEX/open/rand/rank} [\val{CEX/open/rand/rank/bs}] \\
 &  & 5 & \val{CEX/open/rand/far5/far_observed} & \val{CEX/open/rand/far5/tar} & \val{CEX/open/rand/far5/dir} [\val{CEX/open/rand/far5/dir/bs}] & \val{CEX/open/rand/far5/fpir} & \val{CEX/open/rand/far5/ppvA} & \val{CEX/open/rand/far5/ppvB} &  \\
 & Task score & 1 & \val{CEX/open/task/far1/far_observed} & \val{CEX/open/task/far1/tar} & \val{CEX/open/task/far1/dir} [\val{CEX/open/task/far1/dir/bs}] & \val{CEX/open/task/far1/fpir} & \val{CEX/open/task/far1/ppvA} & \val{CEX/open/task/far1/ppvB} & \val{CEX/open/task/rank} [\val{CEX/open/task/rank/bs}] \\
 &  & 5 & \val{CEX/open/task/far5/far_observed} & \val{CEX/open/task/far5/tar} & \val{CEX/open/task/far5/dir} [\val{CEX/open/task/far5/dir/bs}] & \val{CEX/open/task/far5/fpir} & \val{CEX/open/task/far5/ppvA} & \val{CEX/open/task/far5/ppvB} &  \\

%% file: supp_tables/crossdetail.tex
OpenBMI & Band power & \val{OLR/ch/feat/auc} [\val{OLR/ch/feat/auc/jk}] & \val{OLR/ch/feat/two} [\val{OLR/ch/feat/two/jk}] & \val{OLR/ch/feat/four} [\val{OLR/ch/feat/four/jk}] & -- & -- \\
 & Task score & \val{OLR/ch/task/auc} [\val{OLR/ch/task/auc/jk}] & \val{OLR/ch/task/two} [\val{OLR/ch/task/two/jk}] & \val{OLR/ch/task/four} [\val{OLR/ch/task/four/jk}] & \val{OLR/ba/task/day2} [\val{OLR/ba/task/day2/bs}] & \val{OLR/ba/task/all} \\
 & tsLR output & \val{OLR/ch/tslr/auc} [\val{OLR/ch/tslr/auc/jk}] & \val{OLR/ch/tslr/two} [\val{OLR/ch/tslr/two/jk}] & \val{OLR/ch/tslr/four} [\val{OLR/ch/tslr/four/jk}] & \val{OLR/ba/tslr/day2} [\val{OLR/ba/tslr/day2/bs}] & \val{OLR/ba/tslr/all} \\
 & Shuffled-label task score (S) &  &  &  & \val{OLR/ba/S/day2} & \val{OLR/ba/S/all} \\
 & Shuffled-label tsLR (S$_{\mathrm{ts}}$) &  &  &  & \val{OLR/ba/Sts/day2} & \val{OLR/ba/Sts/all} \\
\addlinespace
OpenBMI-54 & Band power & \val{OAL/ch/feat/auc} [\val{OAL/ch/feat/auc/jk}] & \val{OAL/ch/feat/two} [\val{OAL/ch/feat/two/jk}] & \val{OAL/ch/feat/four} [\val{OAL/ch/feat/four/jk}] & -- & -- \\
 & Task score & \val{OAL/ch/task/auc} [\val{OAL/ch/task/auc/jk}] & \val{OAL/ch/task/two} [\val{OAL/ch/task/two/jk}] & \val{OAL/ch/task/four} [\val{OAL/ch/task/four/jk}] & \val{OAL/ba/task/day2} [\val{OAL/ba/task/day2/bs}] & \val{OAL/ba/task/all} \\
 & tsLR output & \val{OAL/ch/tslr/auc} [\val{OAL/ch/tslr/auc/jk}] & \val{OAL/ch/tslr/two} [\val{OAL/ch/tslr/two/jk}] & \val{OAL/ch/tslr/four} [\val{OAL/ch/tslr/four/jk}] & \val{OAL/ba/tslr/day2} [\val{OAL/ba/tslr/day2/bs}] & \val{OAL/ba/tslr/all} \\
 & Shuffled-label task score (S) &  &  &  & \val{OAL/ba/S/day2} & \val{OAL/ba/S/all} \\
 & Shuffled-label tsLR (S$_{\mathrm{ts}}$) &  &  &  & \val{OAL/ba/Sts/day2} & \val{OAL/ba/Sts/all} \\
\addlinespace
M3CV & Band power & \val{MLR/ch/feat/auc} [\val{MLR/ch/feat/auc/jk}] & \val{MLR/ch/feat/two} [\val{MLR/ch/feat/two/jk}] & \val{MLR/ch/feat/four} [\val{MLR/ch/feat/four/jk}] & -- & -- \\
 & Task score & \val{MLR/ch/task/auc} [\val{MLR/ch/task/auc/jk}] & \val{MLR/ch/task/two} [\val{MLR/ch/task/two/jk}] & \val{MLR/ch/task/four} [\val{MLR/ch/task/four/jk}] & \val{MLR/ba/task/day2} [\val{MLR/ba/task/day2/bs}] & \val{MLR/ba/task/all} \\
 & tsLR output & \val{MLR/ch/tslr/auc} [\val{MLR/ch/tslr/auc/jk}] & \val{MLR/ch/tslr/two} [\val{MLR/ch/tslr/two/jk}] & \val{MLR/ch/tslr/four} [\val{MLR/ch/tslr/four/jk}] & \val{MLR/ba/tslr/day2} [\val{MLR/ba/tslr/day2/bs}] & \val{MLR/ba/tslr/all} \\
 & Shuffled-label task score (S) &  &  &  & \val{MLR/ba/S/day2} & \val{MLR/ba/S/all} \\
 & Shuffled-label tsLR (S$_{\mathrm{ts}}$) &  &  &  & \val{MLR/ba/Sts/day2} & \val{MLR/ba/Sts/all} \\

%% file: supp_tables/within.tex
OpenBMI & Band power & \val{OLR/w/within/feat/clf} [\val{OLR/w/within/feat/clf/jk}] & \val{OLR/w/cross/feat/clf} & \val{OLR/w/diff/features_clf} [\val{OLR/w/diff/features_clf/jk}] & \val{OLR/w/ch/feat/four} [\val{OLR/w/ch/feat/four/jk}] \\
 & Task score & \val{OLR/w/within/task/clf} [\val{OLR/w/within/task/clf/jk}] & \val{OLR/w/cross/task/clf} & \val{OLR/w/diff/task_clf} [\val{OLR/w/diff/task_clf/jk}] & \val{OLR/w/ch/task/four} [\val{OLR/w/ch/task/four/jk}] \\
 & Tangent features & \val{OLR/w/within/tsf/clf} [\val{OLR/w/within/tsf/clf/jk}] & \val{OLR/w/cross/tsf/clf} & \val{OLR/w/diff/ts_features_clf} [\val{OLR/w/diff/ts_features_clf/jk}] & -- \\
 & tsLR output & \val{OLR/w/within/tslr/clf} [\val{OLR/w/within/tslr/clf/jk}] & \val{OLR/w/cross/tslr/clf} & \val{OLR/w/diff/tsLR_clf} [\val{OLR/w/diff/tsLR_clf/jk}] & -- \\
\addlinespace
M3CV & Band power & \val{MLR/w/within/feat/clf} [\val{MLR/w/within/feat/clf/jk}] & \val{MLR/w/cross/feat/clf} & \val{MLR/w/diff/features_clf} [\val{MLR/w/diff/features_clf/jk}] & \val{MLR/w/ch/feat/four} [\val{MLR/w/ch/feat/four/jk}] \\
 & Task score & \val{MLR/w/within/task/clf} [\val{MLR/w/within/task/clf/jk}] & \val{MLR/w/cross/task/clf} & \val{MLR/w/diff/task_clf} [\val{MLR/w/diff/task_clf/jk}] & \val{MLR/w/ch/task/four} [\val{MLR/w/ch/task/four/jk}] \\
 & Tangent features & \val{MLR/w/within/tsf/clf} [\val{MLR/w/within/tsf/clf/jk}] & \val{MLR/w/cross/tsf/clf} & \val{MLR/w/diff/ts_features_clf} [\val{MLR/w/diff/ts_features_clf/jk}] & -- \\
 & tsLR output & \val{MLR/w/within/tslr/clf} [\val{MLR/w/within/tslr/clf/jk}] & \val{MLR/w/cross/tslr/clf} & \val{MLR/w/diff/tsLR_clf} [\val{MLR/w/diff/tsLR_clf/jk}] & -- \\

%% file: choice_rows.tex
Execution & Band power & 0.8935 [0.8644, 0.9226] & 0.8889 [0.8587, 0.9191] & 0.0046 [0.0019, 0.0074] & 0.7709 [0.7229, 0.8188] \\
Execution & Task score & 0.5783 [0.5486, 0.6079] & 0.5740 [0.5459, 0.6022] & 0.0042 [0.0011, 0.0074] & 0.3274 [0.2972, 0.3576] \\
Imagery & Band power & 0.8838 [0.8536, 0.9139] & 0.8798 [0.8491, 0.9105] & 0.0040 [0.0014, 0.0066] & 0.7498 [0.6995, 0.8001] \\
Imagery & Task score & 0.5749 [0.5416, 0.6083] & 0.5723 [0.5400, 0.6045] & 0.0027 [$-$0.0014, 0.0067] & 0.3249 [0.2909, 0.3588] \\

%% file: roster_rows.tex
E-LR & 4,927 & 4,618 & 80 & 93.73/1.62 & 92.10 [90.17, 93.90] & 54.18 \\
I-LR & 4,918 & 4,653 & 86 & 94.61/1.75 & 92.86 [90.87, 94.62] & 52.40 \\
E-BF & 4,909 & 4,595 & 77 & 93.60/1.57 & 92.03 [89.94, 93.89] & 62.29 \\
I-BF & 4,920 & 4,651 & 78 & 94.53/1.59 & 92.95 [90.86, 94.81] & 57.99 \\
4C-EX & 9,836 & 9,262 & 428 & 94.16/4.35 & 89.81 [87.94, 91.60] & 32.79 \\
4C-IM & 9,838 & 9,366 & 452 & 95.20/4.59 & 90.61 [88.47, 92.55] & 29.78 \\